\documentclass[11pt]{article}

\usepackage{amsmath,amssymb,amsthm,mathtools}
\mathtoolsset{showonlyrefs}
\usepackage[margin=2.4cm]{geometry}
\usepackage{setspace}
\usepackage{booktabs}
\usepackage{array}
\usepackage{enumitem}
\usepackage{tikz}
\usepackage{pgfplots}
\pgfplotsset{compat=1.17}
\usepackage{rotating}
\usepackage{float}
\usepackage{natbib}
\usepackage{hyperref}
\usepackage[T1]{fontenc}
\usepackage[utf8]{inputenc}
\usepackage{lmodern}
\usepackage{placeins}
\usepackage{bm}

\numberwithin{equation}{section}
\hypersetup{
  pdftitle={
  },
  colorlinks=true, linkcolor=blue, citecolor=blue, urlcolor=blue}
\bibpunct{(}{)}{;}{a}{,}{,}
\theoremstyle{plain}
\newtheorem{proposition}{Proposition}
\newtheorem{lemma}{Lemma}
\newtheorem{corollary}{Corollary}
\newtheoremstyle{examplestyle}{6pt}{6pt}{\normalfont}{}{\bfseries}{.}{0.5em}{}
\theoremstyle{examplestyle}
\newtheorem{example}{Example}
\usepackage{etoolbox}
\AtEndEnvironment{example}{\qed}
\makeatletter
\AtBeginEnvironment{table}{\setlength{\belowcaptionskip}{5pt}}
\long\def\@makecaption#1#2{%
  \vskip\abovecaptionskip
  \sbox\@tempboxa{#1: #2\strut}%
  \ifdim \wd\@tempboxa >\hsize
    #1: #2\strut\par
  \else
    \global \@minipagefalse
    \hb@xt@\hsize{\hfil\box\@tempboxa\hfil}%
  \fi
  \vskip\belowcaptionskip}
\makeatother
\theoremstyle{definition}
\newtheorem{definition}{Definition}
\newtheorem{assumption}{Assumption}
\theoremstyle{remark}

\newcommand{\G}{\mathcal G}
\newcommand{\GF}{\mathcal G^{F}}
\newcommand{\GFin}[1]{\mathcal G^{F,\mathrm{in}}_{#1}}
\newcommand{\GFout}[1]{\mathcal G^{F,\mathrm{out}}_{#1}}
\newcommand{\qedb}{{\unskip\nobreak\hfil\penalty50\hskip2em\hbox{}\nobreak\hfil$\blacksquare$\parfillskip=0pt\finalhyphendemerits=0\par}}
\newcommand{\ctry}[1]{\ensuremath{\mathsf{#1}}}
\newcommand{\Pd}{\mathcal E}
\newcommand{\Vd}{\mathcal V}
\newcommand{\Fp}{\mathcal F}
\newcommand{\chat}{\hat c}
\newcommand{\qv}{\mathbf q}
\newcommand{\tv}{\bm\tau}

\begin{document}

\title{\textbf{Most Dangerous, Most Vulnerable:\\ Network Position and Tariff Spillovers\\ in Multimarket Oligopoly}%
\thanks{Financial support from grant PID2023-147817NB-I00 by MCIN/AEI/10.13039/501100011033 and ``ERDF A way of making Europe'', and from the Basque Government (Department of Education) under the Consolidated Research Group IT2061-26, is gratefully acknowledged.
}}
\author{Norma Olaizola\thanks{Department of Economic Analysis,
University of the Basque Country UPV/EHU;
norma.olaizola@ehu.es}}
\date{December 2026}
\maketitle

\begin{abstract}
\setstretch{1.0}
\noindent Recent tariff escalations have shown that the effects of a tariff
spread well beyond the countries directly involved. We study how network
position determines the harm a country's tariffs cause abroad and its exposure
to foreign tariffs, in a multimarket Cournot model where firms with convex
costs reallocate sales across markets after a tariff. From a country-level
welfare spillover matrix we derive two measures: dangerousness, the net harm
that a country's marginal tariff imposes on the rest of the world, and
vulnerability, the net loss that a country suffers from foreign tariffs. Both
separate direct trade exposure from the effects of sales reallocation.
Countries with equal import and export volumes can differ in both measures.
Network position can even reverse the expected effects of a tariff: when costs
are convex enough, the importing hub of a market-centred star with enough
countries benefits the exporting countries it taxes, as their firms redirect
sales home, and in both the market- and the firm-centred star a marginal
tariff can raise world welfare. In 1,800 randomly generated networks, the
largest importer is the most dangerous country in at most 37\% of cases,
whereas the largest exporter is the most vulnerable in 47--75\%. In the
configurations studied, the main rankings largely persist at Nash equilibria
verified against all unilateral tariff deviations. Because the matrix depends
only on which firms sell in which markets and on one cost parameter, it is a
simple tool for assessing exposure, retaliation and trade agreements beyond
bilateral trade volumes.
\end{abstract}

{\setstretch{1.0}
\noindent\textbf{Keywords:} tariffs; trade networks; multimarket oligopoly;
Cournot competition; welfare spillovers; strategic trade
policy.

\smallskip
\noindent\textbf{JEL classification:} F12; F13; L13; D85; C72.\par}

\bigskip

\section{Introduction}
\label{sec:intro}

The tariff escalation between the United States and China that began in
2018, and the tariff increases of 2025,\footnote{By September 2025 the
average tariff rate set by law on imports into the United States, weighted by
import values, had reached 27\%, the highest level since at least the late
1930s, although the tariff revenue actually collected, as a share of the value
of imports, was about half as high \citep{gopinath2026incidence}.}
have shown that tariff
disputes are rarely bilateral. The 2018 tariffs were passed almost fully
into the import prices paid in the United States
\citep{amiti2019impact,fajgelbaum2020return}, and many countries outside
the dispute expanded their exports of the taxed products to the rest of the
world \citep{fajgelbaum2024global}. Governments
assessing their exposure to such a dispute, or deciding whether and against
whom to retaliate, therefore need to know more than how much they trade with
the parties involved. When a country taxes imports from a
foreign firm, the firm reallocates sales towards other destinations, its
competitors in those destinations respond, and the shock travels through the
web of markets in which firms meet. This paper asks which countries can
inflict the greatest welfare losses on others through their tariffs, which
countries are most exposed to other countries' tariffs, and whether these are
the same countries. Its central message is that trade volumes and the number of
trading partners are not enough to answer these questions: countries with the
same imports and exports can cause and suffer different welfare losses,
depending on their position in the network.

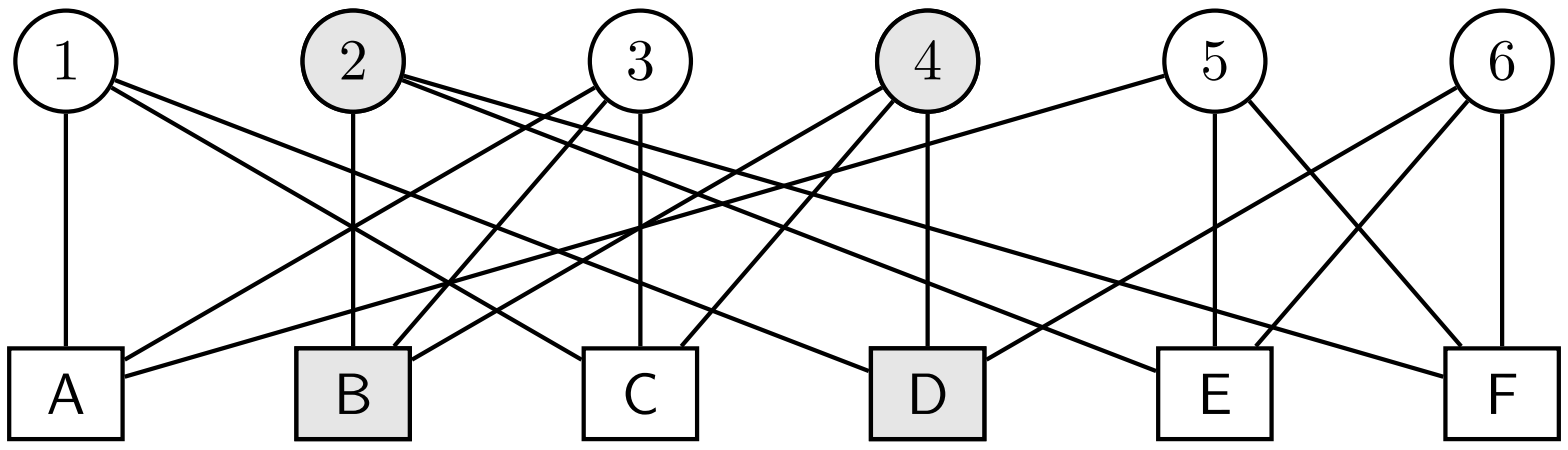
\begin{figure}[htbp]
\centering
\begin{tikzpicture}[scale=1]
\foreach \i/\l in {0/A,1/B,2/C,3/D,4/E,5/F}{
  \node[circle,draw,thick,minimum size=0.65cm] (f\l) at (1.9*\i,2.2) {\pgfmathparse{int(\i+1)}$\pgfmathresult$};
  \node[rectangle,draw,thick,minimum width=0.75cm,minimum height=0.6cm] (m\l) at (1.9*\i,0) {\ctry{\l}};}
\foreach \a/\b in {A/A,B/B,C/C,D/D,E/E,F/F,A/C,A/D,B/E,B/F,C/A,C/B,D/B,D/C,E/A,E/F,F/D,F/E}{
  \draw[thick] (f\a)--(m\b);}
\node[rectangle,draw,thick,fill=gray!20,minimum width=0.75cm,minimum height=0.6cm] at (mB) {\ctry{B}};
\node[rectangle,draw,thick,fill=gray!20,minimum width=0.75cm,minimum height=0.6cm] at (mD) {\ctry{D}};
\node[circle,draw,thick,fill=gray!20,minimum size=0.65cm] at (fB) {$2$};
\node[circle,draw,thick,fill=gray!20,minimum size=0.65cm] at (fD) {$4$};
\end{tikzpicture}
\caption{A regular network with six countries. Circles are firms and squares
are markets; each firm is based in the market directly below it (firm 1 in $\ctry{A}$,
firm 2 in $\ctry{B}$, and so on), and a line joins a firm to each market in which it
sells. Countries $\ctry{B}$ and $\ctry{D}$ are shaded.}
\label{fig:regular}
\end{figure}

A simple example makes the point. Consider the network of six countries in
Figure~\ref{fig:regular}, each hosting one firm and one market, in which every
country has two foreign suppliers and two export destinations. At free trade, all six countries import
and export the same quantities. Two of them, $\ctry{B}$ and $\ctry{D}$, also have the same
number of distinct trading partners, and a marginal tariff has the same effect
on world welfare whichever of the two imposes it. Yet a marginal tariff imposed
by $\ctry{B}$ inflicts $7.3\%$ more harm on the rest of the world than one imposed by
$\ctry{D}$,\footnote{\label{fn:baseline}The figures are computed in
Example~\ref{ex:regular} (Section~\ref{sec:general}) with the baseline
parameterization used throughout the paper: inverse demand
$P_k=10-Q_{Mk}$ in every market $k$ and cost $Q_{Fi}^2$ for every firm $i$,
where $Q_{Mk}$ denotes total sales in market $k$ and $Q_{Fi}$ the total output
of firm $i$.} and $\ctry{B}$ is also $7.3\%$ more vulnerable to foreign tariffs. The two
countries differ in who trades with whom and, consequently, in where firms
redirect their sales after a tariff and whose sales they displace.

We study this mechanism in a tractable multimarket Cournot environment in the
spirit of \citet{bimpikis2019network}, extended to tariffs as in
\citet{ochoa2026tariff}. The feasible firm--market links form a bipartite
network. Demand is linear and costs are quadratic in a firm's total output,
which ties together a firm's sales in different markets and generates the
reallocation described above. A country-level welfare spillover matrix
translates these adjustments into effects on each country's welfare. A
country's \emph{dangerousness} is the net welfare loss that its marginal tariff
imposes on the rest of the world, a row property of the matrix; its
\emph{vulnerability} is the net loss it suffers when all other countries raise
their tariffs, a column property. Each measure splits into direct trade
exposure, given by import or export volumes, and a network component that
captures the reallocation of sales. Total dangerousness always equals total
vulnerability, and the two coincide country by country exactly when each
country's row and column sums are equal. This is the case in networks in
which all countries occupy equivalent positions and, more generally, in
regular networks, in which every market has the same number of suppliers and
every firm sells in the same number of markets. The network of
Figure~\ref{fig:regular} is regular, which is why $\ctry{B}$ exceeds $\ctry{D}$ by the
same $7.3\%$ in both measures.

A second contrast shows why welfare, rather than the amount of adjustment,
must be measured. With five countries and the same parameters, a
tariff moves about three times as much output in the complete network, where
every firm sells in every market, as in the circle, where each firm exports to
a single neighbour. Yet a country's tariff does more external harm in the
circle. In the complete network the taxed exporters have many alternative
outlets, and only about $40\%$ of the direct burden of the tariff survives the
reallocation of sales; in the circle each taxed exporter has a single
alternative outlet, its home market, and $99.5\%$ survives.\footnote{This example compares the complete network and the circle with
five countries, at the baseline parameterization of
footnote~\ref{fn:baseline}. The amount of adjustment is the total change in
output over all firm--market links, $3.02$ in the complete network and $1.00$
in the circle, and the surviving share is the external harm divided by the
volume of taxed imports (Section~\ref{sec:measures}); both are reported in
Table~\ref{tab:local5}.} With
five or more countries, a country's tariff does more harm abroad in the circle
than in the complete network whenever costs are strictly convex.

Reallocation can even change the sign of a spillover. In a market-centred
star, in which a single country imports from every firm, the hub is the only
country able to tax and is not exposed at all. When it taxes the
foreign firms, they redirect sales to their home markets, where the gain in
their consumers' surplus can more than offset the loss in their profits: with
more than three countries and sufficiently convex costs, the hub's tariff
raises the welfare of the very countries it taxes.

Other networks distribute the two roles differently. In a firm-centred star, where a single firm supplies every
foreign market and is the only exporter, its home country is the most
vulnerable and has no imports on which to levy a tariff. In a core--periphery network, in which two multinational exporters
meet in every market, the two core countries are, in all the cases we compute,
both the most dangerous and the most vulnerable, and almost all of the harm that each causes is borne by the
other. Along a line, where each firm sells at home and in the next country, every
position is different: in our computations, the most dangerous country lies
just past the middle of the line, in the direction in which goods flow, and
the most vulnerable just before it.

These contrasts are not confined to stylized networks. In 1,800 randomly drawn
networks with six to ten countries, the largest importer is the most dangerous
country in at most 37\% of them, and in dense networks in only about
3\%, less often than if the most dangerous country were picked at random among
the importers: a market with
many suppliers imports more, but each supplier that it taxes has many
alternative outlets, so reallocation offsets much of the direct burden. Export
volume is a better guide to vulnerability, identifying the most vulnerable
country in about half to three quarters of the networks, so exposure to
foreign tariffs is largely, but not only, a matter of direct trade.

The same framework clarifies the effect of a marginal tariff on world welfare,
starting from free trade. Under Cournot competition, output is too low at free
trade, so the reallocation induced by a tariff can raise or lower world
welfare. A marginal tariff always lowers it when all firm--market sales are
equal at free trade, as in the complete network
and the circle, but it raises it in both
stars once costs are convex enough. As a country's dangerousness is the
effect of its tariff on its own welfare minus the effect on world welfare, the
country that harms others most need not be the one whose own welfare
rises most with protection.

Our contribution is a country-level framework for analyzing the welfare
incidence of tariffs in multimarket oligopoly networks. A welfare spillover
matrix identifies who causes and who bears the losses generated by tariffs,
and separates direct trade exposure from the effects of firms' reallocation of
sales across markets. The framework yields general conditions under which
dangerousness and vulnerability coincide, closed-form results for benchmark
networks and numerical results for line and random networks, which show how
network position can overturn what trade volumes alone would suggest about who gains and who loses from tariffs. The matrix needs only two inputs, the network of firm--market
links and the ratio of cost convexity to the slope of demand, so it is easy to
compute and to extend. We complement these local measures with strategic counterparts
computed at Nash equilibria of the tariff game, verified against all
unilateral tariff deviations, including deviations that stop trade on some links;
in the configurations studied, the main rankings largely persist.

For trade policy, these results imply that bilateral trade volumes can
misstate a country's exposure to a dispute, that the most exposed country may
lack the means to retaliate, and that the countries whose restraint matters
most to others need not be those with the strongest incentive to protect.

The paper proceeds as follows. Section~\ref{sec:related}
reviews the related literature. Section~\ref{sec:model}
presents the model and the tariff game, and Section~\ref{sec:topologies}
describes the six benchmark networks. Section~\ref{sec:measures} defines the
welfare spillover matrix and the local and strategic measures of
dangerousness and vulnerability, and establishes their general properties.
Section~\ref{sec:analytical} derives closed-form results for the network
without cost linkages, the complete network, the circle and the two stars.
Section~\ref{sec:rankings} compares country rankings across networks and
proposes a typology of positions, Section~\ref{sec:line} studies line
networks, Section~\ref{sec:random} turns to random networks, and
Section~\ref{sec:robustness} examines the robustness of the findings to the
degree of cost convexity. Section~\ref{sec:discussion}
discusses what makes a country dangerous or vulnerable, the implications for
trade policy and the limitations of the analysis, and Section~\ref{sec:conclusion}
concludes. All proofs are collected in Appendix~\ref{app:proofs}.
Appendix~\ref{app:numerics} describes the numerical procedures, including the
exact verification of the Nash equilibria, and Appendix~\ref{app:tables}
reports additional tables. The paper is self-contained: it restates every
element of the model that it uses.

\section{Related Literature}
\label{sec:related}

This paper relates to four strands of work. The first is the recent empirical
work on tariff escalation. \citet{amiti2019impact} and
\citet{fajgelbaum2020return} measure the effects of the 2018 United States
tariffs on prices and welfare, and \citet{fajgelbaum2024global} show that the
trade war between the United States and China reallocated exports towards
third countries, many of which gained; \citet{flaaen2020production} show that
successive United States duties on washing machines from South Korea and from
China shifted production to other exporting countries. Tariff shocks thus reach countries that are
not party to the dispute. Quantitative models point
in the same direction. In an estimated three-region model of the euro area,
China and the United States, \citet{audzei2022model} find that the damage
caused by tariffs depends on each region's import and export links;
\citet{ding2022china} quantify the welfare effects of the tariff escalation
between China and the United States and show that regional trade agreements
offset part of them; and \citet{kreuter2023impact} show that the losses that
import tariffs cause in the imposing country depend on the centrality of the
taxed industries in the production network. These models quantify particular
episodes, countries or sectors. We provide a complementary theoretical
account, based on strategic interaction among oligopolistic exporters, of how
the structure of firm--market links shapes this spread and determines, for
every country, who gains and who loses.

The second strand is the theory of oligopolistic trade and strategic trade
policy
\citep{brander1981intra,brander1983reciprocal,brander1984trade,dixit1984international,brander1985export,eaton1986optimal},
together with the work on the gap between national and global incentives to
protect \citep{bagwell1999economic,ossa2014trade}. Within this literature, the
closest mechanism to ours is that of \citet{bown2007trade}, in which
increasing marginal costs link an exporter's sales across destinations, so
that a tariff in one market deflects trade towards others. Firm-level
evidence supports such cost linkages: \citet{ahn2017capacity} find evidence
of increasing marginal costs among exporters, and \citet{almunia2021venting}
show that Spanish manufacturing firms whose domestic sales fell more during
the Great Recession increased their exports more. We embed this
mechanism in an arbitrary network of firms and markets and ask which network
positions amplify it and which absorb it.

The third strand studies firms that compete in several markets.
\citet{bulow1985multimarket} show how cost linkages make a firm's decisions in
one market depend on conditions in others, and
\citet{bernheim1990multimarket} show how contact across markets can sustain
collusion; we abstract from collusion and focus on the cost channel.
\citet{bimpikis2019network} characterize Cournot competition when firms and
markets form a general bipartite network, and \citet{ochoa2026tariff}
introduce tariffs into this framework. In such networks the cost linkages
form chains along which a tariff shock can travel far from the market where
it originates. \citet{ochoa2026tariff} study how a tariff on a
single link propagates through equilibrium quantities and characterize
equilibrium tariffs; we use the same model to ask which countries cause, and which bear,
the welfare costs of tariffs, and how this depends on their position in the
network.

The fourth strand is the economics of networks and key players
\citep{ballester2006key,acemoglu2012network,jackson2015games,galeotti2020targeting}.
Our measures can be read as key-player indices for trade policy: they single
out the positions whose policy most affects others and those most affected by
others' policy. Within the trade-network literature, \citet{pin2025network}
studies country-specific tariffs on a directed acyclic trade network. In our model,
by contrast, the network is a fixed bipartite structure of firm participation, and
tariffs act through the strategic quantity responses of oligopolistic firms.

\section{The Model}
\label{sec:model}

Our unit of analysis is the country. There are $n\ge2$ countries, and each of
them plays two roles: it is a market in which firms sell a homogeneous good,
and it is the home of a single firm. There are therefore as many markets and
as many firms as countries, and we index all three by $k\in\{1,\dots,n\}$:
firm $k$ and market $k$ belong to country $k$. Which firms can reach which
markets is described by a bipartite network
$\G\subseteq\{1,\dots,n\}\times\{1,\dots,n\}$, in which the link
$(i,k)\in\G$ means that firm $i$ can supply market $k$; whether it actually
sells there is determined in equilibrium. The network is
undirected: a link joins a firm and a market, and the order of its indices only
indicates that the first one refers to the firm and the second one to the
market. Every firm can sell at home, so $(k,k)\in\G$ for all $k$. A link
$(i,k)$ with $i\neq k$ is \emph{foreign}, and $\GF$ denotes the set of foreign
links. Two subsets of $\GF$ describe a country's direct trade relations. Country
$k$'s \emph{imports} are the foreign links of its market,
$\GFin{k}=\{(i,k)\in\GF\}$, through which foreign firms sell in market $k$;
they are the only links that country $k$ can tax. Its \emph{exports} are the
foreign links of its firm, $\GFout{k}=\{(k,\ell)\in\GF\}$, through which
firm $k$ sells in foreign markets; they are the channel through which other
countries' tariffs reach it directly.\footnote{The labels ``in'' and ``out''
refer to the direction of trade between countries; the links of $\G$
themselves have no direction.} We write $g=|\G|$ for the number of links.

For each link $(i,k)\in\G$, firm $i$ sells $q_{ik}\ge0$ in market $k$, so that total sales in market $k$
are $Q_{Mk}=\sum_{i:(i,k)\in\G}q_{ik}$ and the total output of firm $i$ is
$Q_{Fi}=\sum_{k:(i,k)\in\G}q_{ik}$. We assume that all markets have the same
linear inverse demand function, $P_k=\alpha-\beta Q_{Mk}$ for every market $k$,
and that all firms have the same quadratic cost function, $cQ_{Fi}^2$ for every
firm $i$, with $\alpha,\beta>0$ and $c\ge0$. The ratio $\chat=c/\beta$ measures the
strength of the cost linkage between a firm's markets relative to the slope of
demand; the case $c=0$, in which there is no such linkage, serves only as a
benchmark. As all markets and all firms have the same parameters, any
difference between countries comes only from their position in the network. Country $k$ may levy a
per-unit tax $\tau_{ik}$, which we call a tariff, on each of its imports
$(i,k)\in\GFin{k}$; domestic links are not taxed. The revenue from a tariff accrues to the importing country. Fixing an order of the
$g$ links, we collect quantities and tariffs in the vectors
$\qv\in\mathbb R^g_+$ and $\tv\in\mathbb R^g$, with $\tau_{kk}=0$ on domestic
links. The profit of firm $i$ is
\begin{equation}
\pi_i(\qv,\tv)=\sum_{k:(i,k)\in\G}\bigl(P_k-\tau_{ik}\bigr)q_{ik}-cQ_{Fi}^2 .
\label{eq:profit}
\end{equation}
When $c>0$, costs are strictly convex in a firm's total output, so the markets
that a firm serves are tied together by its marginal cost. If a tariff cuts its sales in one
destination, its marginal cost falls and it sells more in the others, where
its rivals adjust in turn; an import subsidy works in the opposite direction.
This channel propagates the effects of a bilateral tariff beyond the market
in which it is imposed.

We make two assumptions about the policy instruments available to each
country. First, we allow import taxes to
be negative, that is, we allow import subsidies. This is only a matter of
analytical convenience and does not affect the results. The local measures we
construct are derivatives at free trade, where a marginal import subsidy has
the same effects as a marginal tariff, with the opposite sign. In the tariff
game introduced below, all the best-response and Nash tariffs that we report
are strictly positive, so the results would be the same if import taxes were
required to be non-negative. Second, a country cannot tax or subsidize the
sales of its own firm, at home or abroad, so its only instrument is the border
measure at stake in tariff disputes: a tax on the foreign firms that sell in
its market.\footnote{Production and export subsidies are
instruments different from a tariff. As output is too low under Cournot
competition, a government would subsidize production even in the absence of
trade, and free trade would no longer be a natural benchmark. Export subsidies,
in turn, are largely prohibited under the rules of the World Trade
Organization \citep[Article~3]{wto1994scm}, and their strategic use has been
studied extensively \citep{brander1985export}.}

\subsection{Cournot equilibrium}
\label{sec:cournot}

Firms choose their quantities simultaneously. A quantity vector is
an equilibrium if, for every link $(i,k)\in\G$, the Kuhn--Tucker conditions of
firm $i$ hold:
\[
\alpha-\beta Q_{Mk}-\beta q_{ik}-\tau_{ik}-2cQ_{Fi}\le0,
\qquad q_{ik}\ge0,
\qquad q_{ik}\bigl(\alpha-\beta Q_{Mk}-\beta q_{ik}-\tau_{ik}-2cQ_{Fi}\bigr)=0.
\]
The left-hand side of the first condition is firm $i$'s marginal profit on link
$(i,k)$: marginal revenue net of the tariff,
$\alpha-\beta Q_{Mk}-\beta q_{ik}-\tau_{ik}$, minus marginal cost, $2cQ_{Fi}$.
A link is \emph{active} if it carries a positive equilibrium quantity and
\emph{inactive} otherwise, and the set of active links is the \emph{active
set}. On an active link the first-order condition holds with equality; on an
inactive one, marginal revenue net of the tariff does not exceed marginal
cost.

The marginal profits of all links can be written compactly with the
\emph{interaction matrix} $D$, which records how strongly two links interact,
through demand when they share a market and through costs when they share a
firm:
\begin{equation}
D_{(i,k),(j,\ell)}=
\begin{cases}
2(\beta+c) & (i,k)=(j,\ell) \quad\text{(same firm, same market)},\\
2c & i=j,\ k\neq\ell \quad\text{(same firm)},\\
\beta & i\neq j,\ k=\ell \quad\text{(same market)},\\
0 & \text{otherwise}.
\end{cases}
\label{eq:D}
\end{equation}
Let $\bm\alpha\in\mathbb R^g$ be the vector with every entry equal to $\alpha$.
The marginal profit of firm $i$ on link $(i,k)$ is the entry $(i,k)$ of
$\bm\alpha-\tv-D\qv$, so the Kuhn--Tucker conditions of all firms read
\[
\qv\ge\mathbf 0,\qquad D\qv\ge\bm\alpha-\tv,\qquad
\qv^\top\bigl(D\qv-\bm\alpha+\tv\bigr)=0.
\]

\begin{lemma}\label{lem:pd}
$D$ is symmetric and positive definite. For every $\tv$ the Cournot game has a
unique equilibrium $\qv^*(\tv)$, which maximizes
$(\bm\alpha-\tv)^\top\qv-\tfrac12\qv^\top D\qv$ over all $\qv\ge0$. If
$\mathcal A=\mathcal A(\tv)$ is its active set, then $\qv^*_{\mathcal A}(\tv)=D_{\mathcal A}^{-1}(\bm\alpha-\tv)_{\mathcal A}$
and $q^*_{ik}(\tv)=0$ for $(i,k)\notin\mathcal A$, where $D_{\mathcal A}$ is the
submatrix of $D$ formed by the rows and columns of the links in $\mathcal A$,
and $\qv_{\mathcal A}$ and $(\bm\alpha-\tv)_{\mathcal A}$ are the corresponding
subvectors. In particular, if all equilibrium quantities are positive,
$\qv^*(\tv)=D^{-1}(\bm\alpha-\tv)$.
\end{lemma}

We refer to $\tv=\mathbf 0$ as \emph{free trade}. Uniqueness does not imply
that every link is active at free trade. We assume that it is.

\begin{assumption}\label{ass:interior}
The free-trade equilibrium is interior, that is, all links are active:
$\qv^*(\mathbf 0)=D^{-1}\bm\alpha\gg\mathbf 0$, where $\gg$ means that every
entry is strictly positive.
\end{assumption}

Under Assumption~\ref{ass:interior}, the active set is constant near free
trade, and raising the tariff on link $(i,k)$ moves the whole quantity vector
by $\partial\qv^*/\partial\tau_{ik}=-D^{-1}\mathbf e_{(i,k)}$, where
$\mathbf e_{(i,k)}\in\mathbb R^g$ has a single non-zero entry, equal to one,
at link $(i,k)$. The corresponding column of $D^{-1}$ thus traces the shock
from the taxed link to the links that share a firm or a market with it, and
from these to the rest of the network.

Assumption~\ref{ass:interior} is satisfied in all the networks and parameter
configurations that we study in the following sections. For the local measures, which are derivatives at free trade, it entails no
loss of generality: it is enough to restrict attention to the links that are active
at free trade, provided that on every inactive link marginal revenue is
strictly below marginal cost. Small tariff changes then leave the active set
$\mathcal A$ unchanged, inactive links carry no output before or after a
marginal tariff, and, by Lemma~\ref{lem:pd}, quantities on the active links
are $D_{\mathcal A}^{-1}(\bm\alpha-\tv)_{\mathcal A}$, so the local measures
can be computed on the network of active links, with $D_{\mathcal A}$ in place
of $D$. Only in the borderline case in which an inactive link is exactly at the
margin of becoming active would they have to be defined as one-sided
derivatives. This observation does not justify deleting inactive links from
the tariff game: finite deviations, including subsidies, may switch on links
that are inactive at free trade, just as large tariffs may switch active links
off. The strategic analysis therefore keeps the original network $\G$, and in
every configuration we study all its links are active at free trade; the
verification of Appendix~\ref{app:numerics} allows the active set to change in
both directions.

\subsection{Welfare and the tariff game}

The welfare of country $r$ adds three components: the surplus of consumers in
its market, $\tfrac12\beta Q_{Mr}^2$ under linear demand, the profit of its firm, and the revenue from the taxes it levies
on its imports,
\begin{equation}
W_r(\qv,\tv)=\tfrac12\beta Q_{Mr}^2+\pi_r+\sum_{(i,r)\in\GFin{r}}\tau_{ir}q_{ir}.
\label{eq:Wr}
\end{equation}
A tariff payment is a transfer from a firm to a foreign treasury, so it cancels
when welfare is summed over countries, and world welfare $W=\sum_rW_r$ depends
on tariffs only through quantities. We write $W_r^*(\tv)=W_r(\qv^*(\tv),\tv)$
and $W^*(\tv)=\sum_rW^*_r(\tv)$ for equilibrium welfare.

A marginal tariff on a foreign link $(i,k)$ reaches country $r$ through two
channels. Holding quantities fixed, it transfers $q_{ik}$ per unit of tariff
from firm $i$, and hence from country $i$, to the treasury of country $k$;
this is the \emph{direct} effect. It also reallocates all equilibrium quantities, and country $r$ values
this reallocation through the derivatives of its welfare with respect to
quantities; this is the \emph{indirect} effect. Formally,
\begin{equation}
\frac{dW_r^*}{d\tau_{ik}}
=\underbrace{q_{ik}\bigl(\mathbb 1[r=k]-\mathbb 1[r=i]\bigr)}_{\text{direct}}
\;-\;\underbrace{(\nabla_{\qv}W_r)^\top D^{-1}\mathbf e_{(i,k)}}_{\text{indirect}},
\label{eq:dW}
\end{equation}
at any tariff profile $\tv$ at which all links are active, where all terms are
evaluated at $\qv^*(\tv)$, $\mathbb 1[\cdot]$ equals one if
the condition in brackets holds and zero otherwise, and
$\nabla_{\qv}W_r\in\mathbb R^g$ is the gradient of $W_r(\qv,\tv)$ in
\eqref{eq:Wr} with respect to $\qv$, with tariffs held fixed.

When tariffs are chosen rather than given, they become the strategies of a
game. Let $\tv_k\in\mathbb R^{|\GFin{k}|}$ collect the taxes that country $k$
levies on its foreign suppliers. In the \emph{tariff game}, every country with
$\GFin{k}\neq\varnothing$ chooses $\tv_k$ simultaneously, with no sign
restriction and possibly different rates for different suppliers, and obtains
$W_k^*(\tv_k,\tv_{-k})$, which is well defined for every profile because the
Cournot equilibrium is unique.

\begin{lemma}\label{lem:concave}
Fix $\tv_{-k}$ and consider the set of $\tv_k$ for which all equilibrium
quantities are strictly positive, which is open and convex, and assume that it
is non-empty. On this set, $W_k^*$ is a
strictly concave quadratic function of $\tv_k$.
\end{lemma}

Within this region, a country's welfare therefore has at most one maximizer,
which solves the country's first-order conditions. Whether it is a best
response over all tariffs, including those that change the set of active links, must be
checked separately.

\section{Benchmark Networks}
\label{sec:topologies}

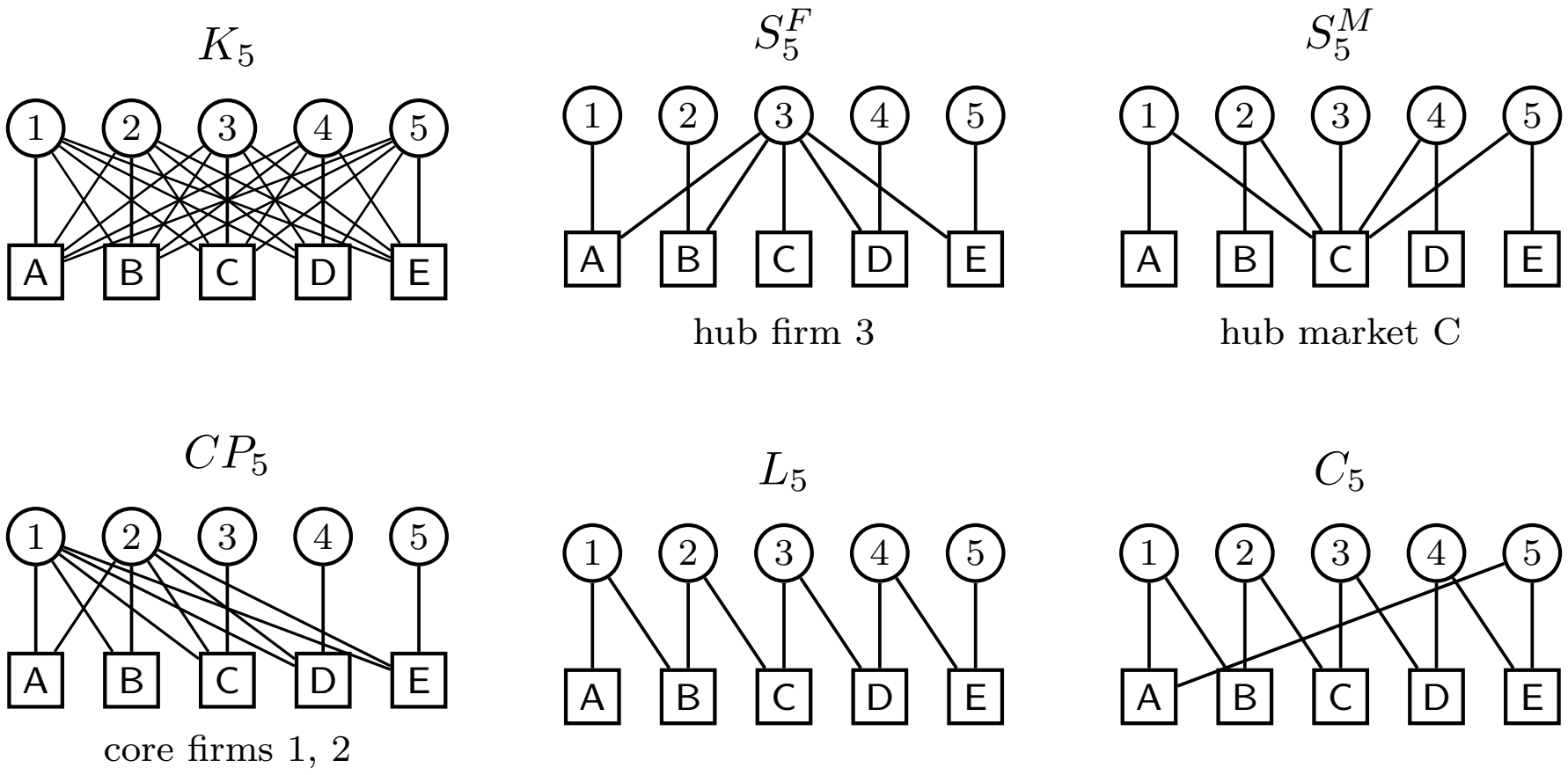
\begin{figure}[htbp]
\centering
\newcommand{\topo}[3]{%
\begin{tikzpicture}[scale=0.72,every node/.style={font=\scriptsize}]
\node[font=\small\bfseries] at (2,2.35) {#1};
\foreach \i/\l in {0/A,1/B,2/C,3/D,4/E}{
  \node[circle,draw,thick,inner sep=1.2pt,minimum size=0.42cm] (f\i) at (\i,1.5) {\pgfmathparse{int(\i+1)}\pgfmathresult};
  \node[rectangle,draw,thick,inner sep=1.5pt,minimum size=0.4cm] (m\i) at (\i,0) {\textsf{\l}};
  \draw[line width=0.7pt] (f\i)--(m\i);}
#2
\node at (2,-0.75) {#3};
\end{tikzpicture}}
\topo{$K_5$}{\foreach \i in {0,...,4}{\foreach \j in {0,...,4}{\ifnum\i=\j\else\draw[line width=0.5pt] (f\i)--(m\j);\fi}}}{}
\hspace{6mm}
\topo{$S^F_5$}{\foreach \j in {0,1,3,4}{\draw[line width=0.7pt] (f2)--(m\j);}}{hub firm 3}
\hspace{6mm}
\topo{$S^M_5$}{\foreach \i in {0,1,3,4}{\draw[line width=0.7pt] (f\i)--(m2);}}{hub market C}

\vspace{4mm}
\topo{$CP_5$}{\foreach \i in {0,1}{\foreach \j in {0,...,4}{\ifnum\i=\j\else\draw[line width=0.6pt] (f\i)--(m\j);\fi}}}{core firms 1, 2}
\hspace{6mm}
\topo{$L_5$}{\foreach \i/\j in {0/1,1/2,2/3,3/4}{\draw[line width=0.7pt] (f\i)--(m\j);}}{}
\hspace{6mm}
\topo{$C_5$}{\foreach \i/\j in {0/1,1/2,2/3,3/4}{\draw[line width=0.7pt] (f\i)--(m\j);}\draw[line width=0.7pt] (f4)--(m0);}{}
\caption{Benchmark participation networks for $n=5$. Circles are firms,
squares are markets; each firm is based in the market directly below it:
firm 1 in $\ctry{A}$, firm 2 in $\ctry{B}$, and so on.}
\label{fig:topologies}
\end{figure}

We study six benchmark networks (Figure~\ref{fig:topologies}). In the
examples, countries are labelled $\ctry{A},\ctry{B},\ctry{C},\dots$, so that firm 1 and market 1
belong to country $\ctry{A}$, firm 2 and market 2 to country $\ctry{B}$, and so on.

\begin{itemize}[leftmargin=*]
\item \emph{Complete} $K_n$: every firm sells in every market.
\item \emph{Firm-centred star} $S^F_n$ ($n\ge3$): a hub firm sells in all markets; every
other firm sells only at home. The hub country imports nothing; each peripheral country imports only from the hub firm
and does not export.
\item \emph{Market-centred star} $S^M_n$ ($n\ge3$): every firm sells at home and in a hub
market. The hub country imports from all others; peripheral countries import nothing and the hub's firm does not
export.
\item \emph{Core--periphery} $CP_n$ ($n\ge3$): two core firms sell in all markets; every other firm sells only at home. Each core country imports only
from the other core firm; each peripheral country imports from both core firms
and does not export.
\item \emph{Line} $L_n$: countries are arranged in a fixed order, from $1$ to
$n$; firm $i$ sells in its home market and in market $i+1$ for $i<n$, and
firm $n$ sells only at home, so that trade flows from lower- to
higher-numbered countries. Country $1$ (the upstream end) imports
nothing; country $n$ (the downstream end) does not export.
\item \emph{Circle} $C_n$: as $L_n$, but firm $n$ also sells in market $1$, so
that every country imports from one neighbour and exports to the other.
\end{itemize}
We use $K_n$ and $C_n$ as symmetric references, in which all countries
occupy equivalent positions. The other four networks are asymmetric. The two
stars capture a single dominant exporter ($S^F_n$) and a large importing hub
($S^M_n$), a natural candidate for a dangerous country; the core--periphery
network captures a small group of multinational exporters that meets in every
market; and the line captures a chain of trade, in which every position is
different and goods flow in one direction. Besides these six networks, we use
the six-country network of Figure~\ref{fig:regular}, in which every country
has two foreign suppliers and two export destinations, to show that equal
trade volumes do not imply equal exposure. Unless stated otherwise, we
use the baseline parameterization $\alpha=10$ and $\beta=c=1$ (so $\chat=1$), with $n=5$ in
the main text and $n=3$ in Appendix~\ref{app:tables}. Five is the smallest
size at which the line has three interior countries; three, the smallest at
which all six networks are defined, shows how the results change in very small
networks.

\section{Measuring Dangerousness and Vulnerability}
\label{sec:measures}

\subsection{The welfare spillover matrix}

We consider country-level policy shocks. Let $\mathbf h_k\in\{0,1\}^g$ be the
vector with a one in the position of each link $(i,k)\in\GFin{k}$ and zeros
elsewhere. Starting from free trade, country $k$ raises a common tariff
$\varepsilon_k$ on all its imports, keeping all other tariffs at zero, which
is the tariff vector $\tv=\varepsilon_k\mathbf h_k$. For every
pair of countries $k,r$, define
\begin{equation}
m_{kr}=\left.\frac{dW_r^*(\varepsilon_k\mathbf h_k)}{d\varepsilon_k}\right|_{\varepsilon_k=0}
=\sum_{(i,k)\in\GFin{k}}\left.\frac{dW_r^*}{d\tau_{ik}}\right|_{\tv=\mathbf 0}.
\label{eq:m}
\end{equation}
The $n\times n$ matrix $M=[m_{kr}]$, with rows indexed by the imposing country
and columns by the affected country, is the \emph{welfare spillover matrix}.
Its diagonal records the marginal effect of each importing country's own
protection on its own welfare. Its off-diagonal entries record the spillovers: $m_{kr}<0$ means that
$k$'s tariff lowers $r$'s welfare. Its row sums give the marginal effect on
world welfare, $\mathcal W_k:=\sum_rm_{kr}=dW^*/d\varepsilon_k$, which we call
the \emph{world-welfare effect} of $k$'s tariff. Countries with
$\GFin{k}=\varnothing$ (\emph{non-importing} countries) have no tariff instrument:
$\mathbf h_k=\mathbf 0$ and their row of $M$ is zero.

We use a common tariff on all imports because the question is about countries,
not links: it is the instrument that a country controls as a whole, and it
treats all its foreign suppliers alike. The spillovers $m_{kr}$, and the
measures built from them, are therefore responses to this uniform
country-level tariff change; other patterns of tariff changes would lead to
other spillover measures. In the tariff
game, by contrast, countries may set supplier-specific tariffs.

To express $M$ in terms of the primitives, let $H\in\mathbb R^{g\times n}$ be
the matrix with columns $\mathbf h_1,\dots,\mathbf h_n$, and let
$B=[\nabla_{\qv}W_1\cdots\nabla_{\qv}W_n]\in\mathbb R^{g\times n}$ be the
matrix of welfare gradients evaluated at free trade,
$(\qv^*(\mathbf 0),\mathbf 0)$. Let $I_k=\sum_{(i,k)\in\GFin{k}}q^*_{ik}(\mathbf 0)$
be country $k$'s import volume at free trade, and let $T\in\mathbb R^{n\times n}$
be the matrix of direct effects, with $T_{kk}=I_k$, $T_{kr}=-q^*_{rk}(\mathbf 0)$
if $(r,k)\in\GF$, the exports of $r$ to $k$, and $T_{kr}=0$ otherwise.

\begin{proposition}\label{prop:matrix}
Under Assumption~\ref{ass:interior},
\begin{equation}
M=T-H^\top D^{-1}B .
\label{eq:matrix}
\end{equation}
\end{proposition}

The representation separates four elements of the model: the trade
structure and the direct effects of tariffs ($T$), the countries' policy
instruments ($H$), the strategic propagation of quantity changes through the
network ($D^{-1}$), and the countries' valuation of quantity changes ($B$).

\subsection{Local measures}

\begin{definition}\label{def:measures}
The \emph{dangerousness} of country $k$ is the net welfare loss that a
marginal increase in its common tariff causes to the other countries, and the
\emph{vulnerability} of country $r$ is the net welfare loss that a marginal
increase in the common tariffs of all the other countries causes to $r$ (in
both cases, a negative value indicates a net gain):
$\Pd_k=-\sum_{r\neq k}m_{kr}$ and $\Vd_r=-\sum_{k\neq r}m_{kr}$, where
$m_{kr}$ is given by \eqref{eq:m}. In vector form,
$\bm\Pd=\operatorname{diag}(M)-M\mathbf 1$ and
$\bm\Vd=\operatorname{diag}(M)-M^\top\mathbf 1$, where $\operatorname{diag}(M)$
is the vector of diagonal entries of $M$.
\end{definition}

Both measures are \emph{net}: a loss inflicted on one country can be offset by
a gain of another, so a positive $\Pd_k$ means that $k$'s tariff lowers the
\emph{aggregate} welfare of the other countries, not that every other country
loses; the same applies to $\Vd_r$. To separate genuinely harmless countries
from countries whose effects cancel out, we also use the \emph{gross} measures
$\Pd^+_k=\sum_{r\neq k}\max\{0,-m_{kr}\}$ and
$\Vd^+_r=\sum_{k\neq r}\max\{0,-m_{kr}\}$. Non-importing countries have
$\Pd_k=\Pd^+_k=0$. The gross measures differ from the net ones only when some
spillovers are positive, so we do not report them in the tables and discuss
them only where they differ.

We also use three complementary measures. The first is the \emph{worst-partner vulnerability}
$\Vd^{\max}_r=\max_{k\neq r,\ \GFin{k}\neq\varnothing}(-m_{kr})$, the largest loss
caused by a single country with a tariff instrument, with the convention
$\Vd^{\max}_r=0$ when no country other than $r$ has a tariff instrument (as
happens for the hub of $S^M_n$). $\Vd^{\max}_r$ is signed: a negative value means that
every such country benefits $r$ with its tariff. The second consists of two
normalizations of dangerousness for importing countries, the \emph{harm ratio}
$\Pd_k/I_k$ and the harm per taxed supplier $\Pd_k/|\GFin{k}|$, which are
undefined for non-importing countries. Finally, we express vulnerability
relative to free-trade welfare as $100\,\Vd_r/W^*_r(\mathbf 0)$, the marginal loss from
a unit increase in foreign tariffs as a percentage of the country's
free-trade welfare.

Let $X_r=\sum_{(r,\ell)\in\GFout{r}}q^*_{r\ell}(\mathbf 0)$ be country $r$'s export
volume at free trade and $R=H^\top D^{-1}B$ the network term in \eqref{eq:matrix}
(Proposition~\ref{prop:matrix}).

\begin{corollary}\label{cor:decomp}
Under Assumption~\ref{ass:interior},
\begin{equation}
\Pd_k=\underbrace{I_k}_{\Pd_k^{\mathrm{dir}}}+\underbrace{\sum_{r\neq k}R_{kr}}_{\Pd_k^{\mathrm{ind}}},
\qquad
\Vd_r=\underbrace{X_r}_{\Vd_r^{\mathrm{dir}}}+\underbrace{\sum_{k\neq r}R_{kr}}_{\Vd_r^{\mathrm{ind}}}.
\label{eq:decomp}
\end{equation}
\end{corollary}

The first term is direct trade exposure; the second collects all
effects that operate through the reallocation of quantities in the network.
A country with large imports is
therefore dangerous only if the network does not offset its direct burden, and
a country with large exports is vulnerable only if the reallocation that
foreign tariffs induce does not compensate it. The harm ratio $\Pd_k/I_k$ measures how much of the direct burden on foreign
exporters survives the network's reallocation; as tariff revenue rises at
rate $I_k$ at free trade, it is also the external harm per unit of revenue
raised. It exceeds one when reallocation adds to the direct burden instead of
offsetting it, as for the core countries of the core--periphery network
(Section~\ref{sec:rankings}).

\begin{corollary}\label{cor:balance}
Under Assumption~\ref{ass:interior}, $\sum_k\Pd_k=\sum_r\Vd_r$.
\end{corollary}

Aggregate net external losses generated by countries' tariffs thus
coincide with aggregate net exposure to foreign tariffs.

The row sums of $M$, that is, the world-welfare effects $\mathcal W_k$, have a
simple expression.

\begin{proposition}\label{prop:world}
Under Assumption~\ref{ass:interior},
$\mathcal W_k=-\alpha\beta\,\mathbf 1^\top D^{-2}\mathbf h_k$ for every $k$. If
all free-trade link quantities are equal to a common value $q^0$, then
$\mathcal W_k=-\beta(q^0)^2\lvert\GFin{k}\rvert/\alpha<0$ for every country with
a tariff instrument.
\end{proposition}

All free-trade link quantities are equal, for instance, when every market has
$d_M$ suppliers and every firm sells in $d_F$ markets (domestic links
included); then $q^0=\alpha/[\beta(d_M+1)+2cd_F]$. As $D^{-2}$ is positive
definite but may have negative entries,
the first part does not rule out a positive world-welfare effect; the second
part shows that such an effect requires heterogeneous link quantities. The
second part covers $K_n$, $C_n$ and the network of Figure~\ref{fig:regular}; in
the two stars, whose link quantities differ, the sign can be reversed.

Dangerousness can also be read from the diagonal of $M$. The effect of a
country's marginal tariff on its own welfare, $m_{kk}$, has two parts: the
change in world welfare, $\mathcal W_k$, and the welfare that the country
takes from the others, which is its dangerousness.

\begin{corollary}\label{cor:harmgain}
Under Assumption~\ref{ass:interior}, $\Pd_k=m_{kk}-\mathcal W_k$ for every $k$.
Hence, among countries with the same world-welfare effect $\mathcal W_k$, the
rankings by $\Pd_k$ and by $m_{kk}$ coincide.
\end{corollary}

The country that harms others most is thus the one whose own welfare rises
most with its own marginal tariff, unless differences in world-welfare effects
reverse the order. A tariff
that lowers world welfare ($\mathcal W_k<0$) harms others
by more than the imposing country's own welfare rises; one that raises it
($\mathcal W_k>0$) yields an own gain that is only partly taken from others. When all free-trade link quantities are equal, $\mathcal W_k$ depends only on
the number of foreign suppliers of $k$ (Proposition~\ref{prop:world}), so the
corollary applies to all countries with the same number of suppliers.

Finally, as a purely mechanical benchmark, we report the \emph{propagation
footprint} $\Fp_k=\sum_{(j,\ell)\in\G}\lvert(D^{-1}\mathbf h_k)_{j\ell}\rvert$, the total
absolute quantity adjustment caused by $k$'s tariff (zero for non-importing
countries). It is the country-level analogue of the link-level propagation
centrality of \citet{ochoa2026tariff}. The footprint need not rank countries
as dangerousness does. It measures the aggregate magnitude of equilibrium
quantity adjustments without accounting for their welfare consequences, which
depend on both the direction of each quantity change and its valuation by the
affected countries (the matrix $B$ in \eqref{eq:matrix}). Moreover, dangerousness includes the
direct effects of tariffs on trade flows, which are absent from the
footprint.

\subsection{Scale, symmetry and the coincidence of the two measures}
\label{sec:general}

Before turning to specific networks, we establish three general properties of
the measures: their behaviour under changes of scale, their invariance to the
symmetries of the network, and the condition under which they coincide.

\begin{proposition}\label{prop:scale}
\begin{enumerate}[label=(\roman*),nosep,topsep=2pt,before=\setstretch{1.1}]
\item Under Assumption~\ref{ass:interior}, each spillover $m_{kr}$ is $\alpha/\beta$
times a number that depends only on $\G$ and $\chat$, and each footprint
$\Fp_k$ is $1/\beta$ times such a number.
\item Best-response and Nash tariffs are $\alpha$ times numbers that depend
only on $\G$ and $\chat$, and the welfare changes they produce are
$\alpha^2/\beta$ times such numbers.
\end{enumerate}
\end{proposition}

Hence changing $\alpha$, or multiplying $\beta$ and $c$ by the same factor,
rescales every measure by a common factor and leaves the rankings of countries
unchanged, both for the local measures and for the equilibria we compute.
Part (ii) holds even if some links are inactive at free trade. The proposition says nothing about differences in
market size across countries, which the model excludes.

A permutation $\sigma$ of countries, applied both to firms and to markets, is
a \emph{symmetry} of the network if
$(i,k)\in\G$ if and only if $(\sigma(i),\sigma(k))\in\G$. The network is
\emph{country-transitive} if for any two countries $k$ and $r$ there is a
symmetry with $\sigma(k)=r$.

\begin{proposition}\label{prop:symmetry}
Under Assumption~\ref{ass:interior}, if $\sigma$ is a symmetry of the network,
then $m_{\sigma(k)\sigma(r)}=m_{kr}$ for all $k,r$, with $m_{kr}$ given by
\eqref{eq:m}, and every local measure
takes the same value for $k$ and $\sigma(k)$. In a country-transitive network,
all countries are equally dangerous and equally vulnerable.
\end{proposition}

All countries are therefore equally dangerous and equally vulnerable in
$K_n$, where every permutation of countries is a symmetry, and in $C_n$, whose
rotations are symmetries. In $L_n$, no non-trivial permutation is a symmetry:
the upstream end is the only country that imports nothing, so every symmetry
fixes it, and moving along the chain it must then fix every other country.
Every position is therefore potentially distinct.

Country transitivity is the simplest reason for the two measures to
coincide, but not the only one. We call a network \emph{regular} if every
market has $d$ suppliers and every firm sells in $d$ markets, domestic links
included.

\begin{proposition}\label{prop:coincide}
Under Assumption~\ref{ass:interior}, $\Pd_k=\Vd_k$ for every $k$ if and only if
$M\mathbf 1=M^\top\mathbf 1$, where $M$ is the welfare spillover matrix of
\eqref{eq:m}. This condition holds, for every $c\ge0$,
\begin{enumerate}[label=(\roman*),nosep,topsep=2pt,before=\setstretch{1.1}]
\item if the network is country-transitive;
\item if the network is regular;
\item if the network is formed by disconnected country-transitive components.
\end{enumerate}
\end{proposition}

The condition $M\mathbf 1=M^\top\mathbf 1$ says that, for every country, the
marginal effect of its tariff on world welfare equals the total marginal effect
on that country of all countries' tariffs, its own included. Regular networks need not be country-transitive, so part (ii) shows that
country transitivity is sufficient but not necessary for the two measures to
coincide. Regularity, however, need not make dangerousness constant across
countries, as the following example shows.

\begin{example}\label{ex:regular}
\noindent Consider the regular network of Figure~\ref{fig:regular}, with six
countries $\ctry{A},\dots,\ctry{F}$, in which, besides its home market, the firm of $\ctry{A}$
sells in $\ctry{C}$ and $\ctry{D}$, that of $\ctry{B}$ in $\ctry{E}$ and $\ctry{F}$, that of $\ctry{C}$ in $\ctry{A}$ and $\ctry{B}$,
that of $\ctry{D}$ in $\ctry{B}$ and $\ctry{C}$, that of $\ctry{E}$ in $\ctry{A}$ and $\ctry{F}$, and that of $\ctry{F}$ in $\ctry{D}$
and $\ctry{E}$. Every market has three suppliers and every firm sells in three
markets, so the network is regular with $d=3$, but it is not
country-transitive. At $\alpha=10$ and $\beta=c=1$, every free-trade link
quantity equals $1$, so every country imports and exports two units and, by
Proposition~\ref{prop:world}, every country's tariff has the same effect on
world welfare ($\mathcal W_k=-0.200$). Yet the common value $\Pd_k=\Vd_k$ is
$1.492$ for $\ctry{B}$, $1.390$ for $\ctry{A}$ and $\ctry{D}$, and $1.344$ for $\ctry{C}$, $\ctry{E}$ and $\ctry{F}$:
$\ctry{B}$'s tariff causes about $11\%$ more external harm than those of $\ctry{C}$, $\ctry{E}$ and
$\ctry{F}$, and $7.3\%$ more than that of $\ctry{D}$, even though $\ctry{B}$ and $\ctry{D}$ each trade
with four distinct partners, against three for the other countries. The propagation footprint ranks the countries differently ($\ctry{E}$ and $\ctry{F}$
have the largest, $2.102$), so the difference does not come from the amount of
quantity adjustment but from where it takes place. Equal trade volumes, an equal
number of partners and an equal effect on world welfare are therefore not
enough to rank countries by the
harm they cause or suffer.
\end{example}

\subsection{Strategic measures}
\label{sec:strategic}

The local measures are our primary indices: they depend only on the free-trade
equilibrium and admit the decomposition \eqref{eq:decomp}. They describe,
however, the first unit of protection: they are derivatives at free trade, so
they rank countries by the slope of the spillovers, not by the size of the
welfare changes that finite tariffs produce. The two can differ, because the
spillovers are quadratic in the tariffs and because large tariffs may switch
off links. To account for the size of the tariffs
that countries actually choose, we complement the local measures with two
sets of measures based on the tariff game of Section~\ref{sec:model}, which we use as
robustness checks.

The first set considers a single country that departs from free trade. Let
$\tv^{BR}_k$ be country $k$'s best response when all other countries keep free
trade. Its own gain is
$\Delta W^{BR}_k=W_k^*(\tv^{BR}_k,\mathbf 0_{-k})-W_k^*(\mathbf 0)$, and its
\emph{unilateral dangerousness}, the harm it causes to the other countries, is
$\Pd^{BR}_k=-\sum_{r\neq k}\bigl[W_r^*(\tv^{BR}_k,\mathbf 0_{-k})-W_r^*(\mathbf 0)\bigr]$.

The second set is based on the Nash equilibrium $\tv^N$ of the tariff game,
computed below. The \emph{Nash dangerousness} of $k$,
$\Pd^N_k=\sum_{r\neq k}\bigl[W_r^*(\mathbf 0_k,\tv^N_{-k})-W_r^*(\tv^N)\bigr]$,
is the harm caused by $k$'s Nash tariffs given everybody else's; the
\emph{Nash vulnerability} of $r$,
$\Vd^N_r=W_r^*(\mathbf 0)-W_r^*(\mathbf 0_r,\tv^N_{-r})$, is the loss suffered
by $r$ if all others play Nash and $r$ does not retaliate; and
$\Delta W^N_r=W_r^*(\tv^N)-W_r^*(\mathbf 0)$ is $r$'s net gain or loss in the
tariff war. For non-importing countries, $\Pd^{BR}_k=\Pd^N_k=0$; their welfare can still
change at the Nash equilibrium through other countries' tariffs, which is what
$\Vd^N_r$ and $\Delta W^N_r$ record. The two Nash measures answer different
questions and therefore use different reference points: $\Pd^N_k$ asks how
much the other countries would gain if $k$ alone removed its tariffs at the
equilibrium, and $\Vd^N_r$ asks how much $r$ loses, relative to free trade,
from the tariffs of the others when it does not retaliate. Unlike the local
measures, their totals over all countries need not coincide, and they are compared with their
local counterparts only through the rankings they induce.

To find equilibria, we start from an \emph{interior Nash candidate}, which solves the first-order conditions of all
importing countries taken together (the \emph{stacked system}) at strictly
positive Cournot quantities. We compute the strategic measures
for 64 configurations: the six benchmark networks of
Section~\ref{sec:topologies} with $n=3$ and $n=5$, each at the five cost
levels $\chat\in\{0.25,0.5,1,2,4\}$ ($6\times2\times5=60$), plus the line network
with $n=4,6,7,8$ at $\chat=1$. In each of them, the stacked system has a
unique solution with positive quantities. We then verify that this candidate
is indeed a Nash equilibrium: Appendix~\ref{app:numerics} shows, in exact
arithmetic, that with the other countries' tariffs fixed, the candidate
uniquely maximizes each importing country's welfare over all supplier-specific
taxes, including subsidies and tariffs high enough to switch links off. We
verify the unilateral best responses to free trade in the same way. This
verification concerns these profiles; it does not
exclude other equilibria in which some links are inactive.

The symmetries of a network also apply to the strategic measures. By the
argument in the proof of Proposition~\ref{prop:symmetry}, a symmetry maps best
responses to best responses and Nash equilibria to Nash equilibria. Hence the
strategic measures take the same value for $k$ and $\sigma(k)$ whenever the
relevant best responses are unique and the Nash profile considered is invariant
under the symmetries of the network, as the unique solution of the stacked
system is. In particular, all countries of $K_n$ and $C_n$ also have the same values
of the strategic measures.

The local measures use a common tariff, whereas the tariff game allows a
country to discriminate between suppliers. Symmetries that fix a country
explain why, in our networks, countries choose not to discriminate. Let $\mathrm{Aut}_k$ be the set of
symmetries $\sigma$ with $\sigma(k)=k$. We say that $\mathrm{Aut}_k$ acts
transitively on $k$'s foreign suppliers if for any two of them, $i$ and $j$,
some $\sigma\in\mathrm{Aut}_k$ satisfies $\sigma(i)=j$.

\begin{proposition}\label{prop:uniform}
Suppose that $\mathrm{Aut}_k$ acts transitively on $k$'s foreign suppliers.
\begin{enumerate}[label=(\roman*),nosep,topsep=2pt,before=\setstretch{1.1}]
\item If the other countries' tariffs are invariant under $\mathrm{Aut}_k$, as at
free trade, and $k$ has a unique best response to them, this best response is
uniform across $k$'s foreign suppliers.
\item If the stacked interior first-order system has a unique solution, $k$'s
tariffs in it are uniform across its foreign suppliers.
\end{enumerate}
\end{proposition}

Among the six benchmark networks, the condition holds for every country of
$K_n$, for the hub of $S^M_n$ (any permutation of the peripheral countries) and
for the peripheral countries of $CP_n$ (the permutation that exchanges the two
core countries). In all other cases an importing country has a single foreign
supplier. Consequently, in every configuration we study, the best responses
from free trade and the Nash equilibria are uniform across each
country's suppliers. A uniform equilibrium of the game with discrimination
remains an equilibrium when each country is restricted to a single common
tariff, as the restriction only removes deviations. Differences between local
and strategic rankings in this paper therefore stem from the size of tariffs
and from strategic interaction, not from discrimination. In networks without
such symmetries discrimination between suppliers may be optimal, and the
common tariff of the local measures is then a restriction.

\section{Analytical Results}
\label{sec:analytical}

This section derives the local measures analytically in four cases. We start
with a benchmark without cost linkages, in which a tariff affects only the
market that imposes it, and then turn to networks with cost linkages in
which symmetry makes the spillover matrix tractable: the complete network, the
circle and the two stars. In all four cases, every link is active at free trade
for every $c\ge0$ (the free-trade quantities are given in the proofs), so
Assumption~\ref{ass:interior} holds and the statements below do not need to
invoke it. All results in this section concern the local
measures, which are evaluated at free trade. The remaining networks and the
strategic measures are studied numerically in
Sections~\ref{sec:rankings}--\ref{sec:robustness}.

\subsection{A benchmark without cost linkages}

With no cost linkages ($c=0$), nothing links a firm's sales in different markets:
$D$ splits into one block per market, and a tariff has no effect outside the
market that imposes it. This benchmark shows what within-market Cournot
competition alone delivers, and it serves as a reference for the effects of cost
linkages.

\begin{proposition}\label{prop:c0}
Let $c=0$ and let $d_k$ be the number of firms that can sell in market $k$,
including the domestic firm. Then $m_{kr}=-4\alpha/[\beta(d_k+1)^2]$ for every
foreign firm $r$ selling in $k$ and $m_{kr}=0$ for every other $r\neq k$, so
\[
\Pd_k=\frac{4\alpha}{\beta}\,\frac{d_k-1}{(d_k+1)^2},
\qquad
\Vd_r=\frac{4\alpha}{\beta}\sum_{(r,k)\in\GFout{r}}\frac{1}{(d_k+1)^2}.
\]
\end{proposition}

All cross-country spillovers are therefore non-positive. Dangerousness depends
only on the number of firms selling in the country's own market. It increases
with this number up to $d_k=3$ (two foreign suppliers) and decreases beyond:
more foreign suppliers means more countries harmed by the tariff, but each of
them sells less in a more crowded market and therefore loses less.
Vulnerability depends only on the markets to which the country's firm exports
and on the number of competitors in each of them; crowded export markets
contribute little, and a country is most vulnerable when it exports to many
markets with few competitors. Without cost linkages, therefore, a country's
position in the network matters only through the number of firms in its own
market and in its export markets; the wider structure of the network is
irrelevant. Positive spillovers, which arise in several of the networks studied
in this section and the next, are therefore a consequence of cost linkages, not
of within-market competition. In a regular network, every market has $d$ suppliers and every
firm $d-1$ foreign destinations, so $\Pd_k=\Vd_k=4\alpha(d-1)/[\beta(d+1)^2]$
for every country, in line with Proposition~\ref{prop:coincide}(ii).

\subsection{The complete network}

In the complete network every firm sells in every market, so all countries
occupy the same position and are equally dangerous and equally vulnerable
(Proposition~\ref{prop:symmetry}). The question is therefore how large the
common spillover is and how it depends on cost linkages and on the number of
countries.

\begin{proposition}\label{prop:complete}
In $K_n$, $n\ge2$, every partner loses from a country's marginal tariff, and
for any two distinct countries $k$ and $r$,
\[
m_{kr}=-\frac{\alpha}{\beta}\,
\frac{2\bigl(4\chat^2n^2+3\chat n^2+5\chat n+2n+2\bigr)}{(n+1)(2\chat n+1)(2\chat n+n+1)^2},
\qquad
\mathcal W_k=-\frac{\alpha}{\beta}\,\frac{n-1}{(2\chat n+n+1)^2}<0.
\]
Moreover, $\Pd_k=\Vd_k=-(n-1)m_{kr}$, which tends to zero at rate $1/n$ as $n$
grows.
\end{proposition}

Setting $c=0$ recovers Proposition~\ref{prop:c0} with $d_k=n$. Cost linkages
dampen the harm: with $n=5$, the spillover at $\chat=1$ is about a quarter of
its value without cost linkages, because a foreign firm that loses sales in the
taxing market lowers its marginal cost and expands in its other markets.
Dangerousness falls with the number of countries because each partner's sales
in the taxing market, and hence its loss, shrink as the market becomes more
crowded. Finally, $\mathcal W_k<0$: in the complete network, a marginal tariff
always lowers world welfare.

\subsection{The circle}

The circle is country-transitive, so all countries have the same dangerousness
and vulnerability and $\Pd_k=\Vd_k$ (Propositions~\ref{prop:symmetry}
and~\ref{prop:coincide}). We write $\Pd^{C_n}$ and $\Pd^{K_n}$ for the common
value of dangerousness (and vulnerability) in $C_n$ and $K_n$. All
free-trade link quantities of $C_n$ equal $q^0=\alpha/[\beta(3+4\chat)]$. Order the
links as $\dots,(k-1,k),(k,k),(k,k+1),(k+1,k+1),\dots$: each import link shares
a market with the next link and each domestic link shares a firm with the next
link. In this order each link interacts only with the link before it and the
link after it (the last link is followed by the first), so the only non-zero
entries of $D$ are the diagonal entries, equal to $2(\beta+c)$, and the
entries next to the diagonal, which alternate between $\beta$ and $2c$. This
simple structure, together with the fact that all rotations of the circle are
symmetries, allows us to compute $D^{-1}$ in closed form.

\begin{proposition}\label{prop:circle}
In $C_n$, $n\ge3$, $c>0$, the common value of dangerousness and
vulnerability is strictly increasing in $n$,
tends to $4\alpha/(9\beta)$ as $\chat\to0$ for every $n$, and converges to a
finite limit $\Pd^{C_\infty}$ as $n\to\infty$.
\end{proposition}

The proof derives closed forms for $m_{kk}$ and $\mathcal W_k$ in terms of
$\rho\in(0,2-\sqrt3)$, the smaller root of
$\rho^2-(4+\tfrac{3}{2\chat})\rho+1=0$.
The dependence on $n$ enters only through $\rho^n$: the effect of a
tariff decays geometrically along the circle at rate $\rho$ per country. Part
of the shock travels all the way round and returns to the taxing country,
partly offsetting the initial effect; the larger the circle, the weaker this
returning effect. As $\rho<0.27$, the circle is already close to its limit for
moderate $n$. Unlike the complete network, the circle's dangerousness increases
with its size.

The case $c=0$ gives a first comparison with the complete network. Each market
of $C_n$ has $d_k=2$, so $\Pd^{C_n}=4\alpha/(9\beta)$, whereas
$\Pd^{K_n}=4\alpha(n-1)/[\beta(n+1)^2]$. The difference,
$\Pd^{C_n}-\Pd^{K_n}=4\alpha(n-2)(n-5)/[9\beta(n+1)^2]$, is negative for
$n=3,4$, zero for $n=5$, and positive for $n\ge6$.
Strictly convex costs favour the circle: it is more dangerous than the
complete network from five countries on, and with three or four countries once
costs are convex enough.

\begin{proposition}\label{prop:kc}
\begin{enumerate}[label=(\roman*),nosep,topsep=2pt,before=\setstretch{1.1}]
\item If $n\ge5$, $\Pd^{C_n}>\Pd^{K_n}$ for every $\chat>0$.
\item If $n\in\{3,4\}$, there is a unique $\chat^*_n$ such that
$\Pd^{C_n}<\Pd^{K_n}$ for $\chat<\chat^*_n$ and $\Pd^{C_n}>\Pd^{K_n}$ for
$\chat>\chat^*_n$; $\chat^*_3\approx0.1496$ and $\chat^*_4\approx0.0496$.
\end{enumerate}
\end{proposition}

In the circle a taxed exporter can redirect sales only to its home market,
so a tariff leaves most of the direct burden on the taxed firm; in the complete
network the burden is spread over many markets. Table~\ref{tab:kc} reports
the difference for several sizes and cost levels.

\begin{table}[htbp]
\centering
\small
\caption{Difference between a country's dangerousness in the circle and in the complete network, $\Pd^{C_n}-\Pd^{K_n}$, by number of countries $n$ and cost level $\chat$ ($\alpha=10$, $\beta=1$)}
\label{tab:kc}
\begin{tabular}{rrrrrr}
\toprule
$n$ & $\chat\to0$ & $\chat=0.25$ & $\chat=1$ & $\chat=4$ & Threshold $\chat^*$\\
\midrule
3 & $-$0.556 & 0.097 & 0.153 & 0.067 & 0.150 \\
4 & $-$0.356 & 0.334 & 0.295 & 0.120 & 0.050 \\
5 & 0.000 & 0.587 & 0.417 & 0.162 & -- \\
6 & 0.363 & 0.814 & 0.521 & 0.195 & -- \\
7 & 0.694 & 1.008 & 0.609 & 0.223 & -- \\
8 & 0.988 & 1.174 & 0.682 & 0.246 & -- \\
\bottomrule
\end{tabular}

\medskip
\begin{minipage}{0.8\textwidth}\footnotesize
\textit{Notes:} A positive value means that a country's marginal tariff does
more harm abroad in the circle than in the complete network. $\chat^*$ is the unique value of $\chat$ at which the
difference changes sign (Proposition~\ref{prop:kc}); ``--'' means that the
difference is positive for every $\chat>0$.
\end{minipage}
\end{table}

\subsection{Stars}

The two stars admit closed-form spillover matrices because all peripheral
positions are equivalent.

\begin{proposition}\label{prop:firmstar}
In $S^F_n$, $n\ge3$, let $h$ be the hub country. For every $\chat>0$:
\begin{enumerate}[label=(\roman*),nosep,topsep=2pt,before=\setstretch{1.1}]
\item The hub is the most vulnerable country.
\item Every peripheral country is dangerous, $\Pd_k>0$, and the hub is the
foreign country that suffers the largest welfare loss from its marginal
tariff.
\item A peripheral tariff harms the other peripheral countries if
$\chat<n-3/2$, has no first-order effect on them if $\chat=n-3/2$, and
benefits them if $\chat>n-3/2$.
\item A peripheral tariff lowers world welfare if $\chat<1/(2n)$, has no
first-order effect on it if $\chat=1/(2n)$, and raises it if $\chat>1/(2n)$.
\end{enumerate}
\end{proposition}

The mechanism behind (iii) is the hub firm's reallocation. When country $k$
taxes the hub firm, the hub firm sells less in $k$, its marginal cost falls,
and it expands in the other peripheral markets. Consumers there gain, the local
firms lose, and which effect dominates depends on how strongly the hub firm
reallocates, that is, on $\chat$. Part (iv) shows that a marginal tariff on a
multimarket exporter can improve world welfare; we explain why at the end of
this section.

\begin{proposition}\label{prop:marketstar}
In $S^M_n$, $n\ge3$, let $h$ be the hub country, the only country with a tariff
instrument. Then:
\begin{enumerate}[label=(\roman*),nosep,topsep=2pt,before=\setstretch{1.1}]
\item The hub is not exposed: $\Vd_h=0$.
\item The hub's marginal tariff harms the peripheral countries if
$\chat(n-3)<4$, has no first-order effect on their welfare if $\chat(n-3)=4$,
and benefits them if $\chat(n-3)>4$. In particular, it always harms them when
$n=3$.
\item The hub's marginal tariff lowers world welfare if $\chat<1/(2n)$, has no
first-order effect on it if $\chat=1/(2n)$, and raises it if $\chat>1/(2n)$.
\end{enumerate}
\end{proposition}

Proposition~\ref{prop:marketstar} shows that import volume is a poor guide to
dangerousness: in the terms of Corollary~\ref{cor:decomp}, the network term
offsets the hub's large import volume, and more than offsets it when
$\chat(n-3)>4$. The hub imports from every other country, yet its foreign
suppliers can redirect sales towards their own home markets, where they face no
rival. The tariff therefore reallocates their output towards home markets
in which they are monopolists and which are underproduced at free trade. This
reallocation generates domestic welfare gains, through consumer surplus, that
offset the losses from reduced exports; when $\chat(n-3)>4$, that is, with
enough countries or sufficiently convex costs, these gains outweigh the
losses.

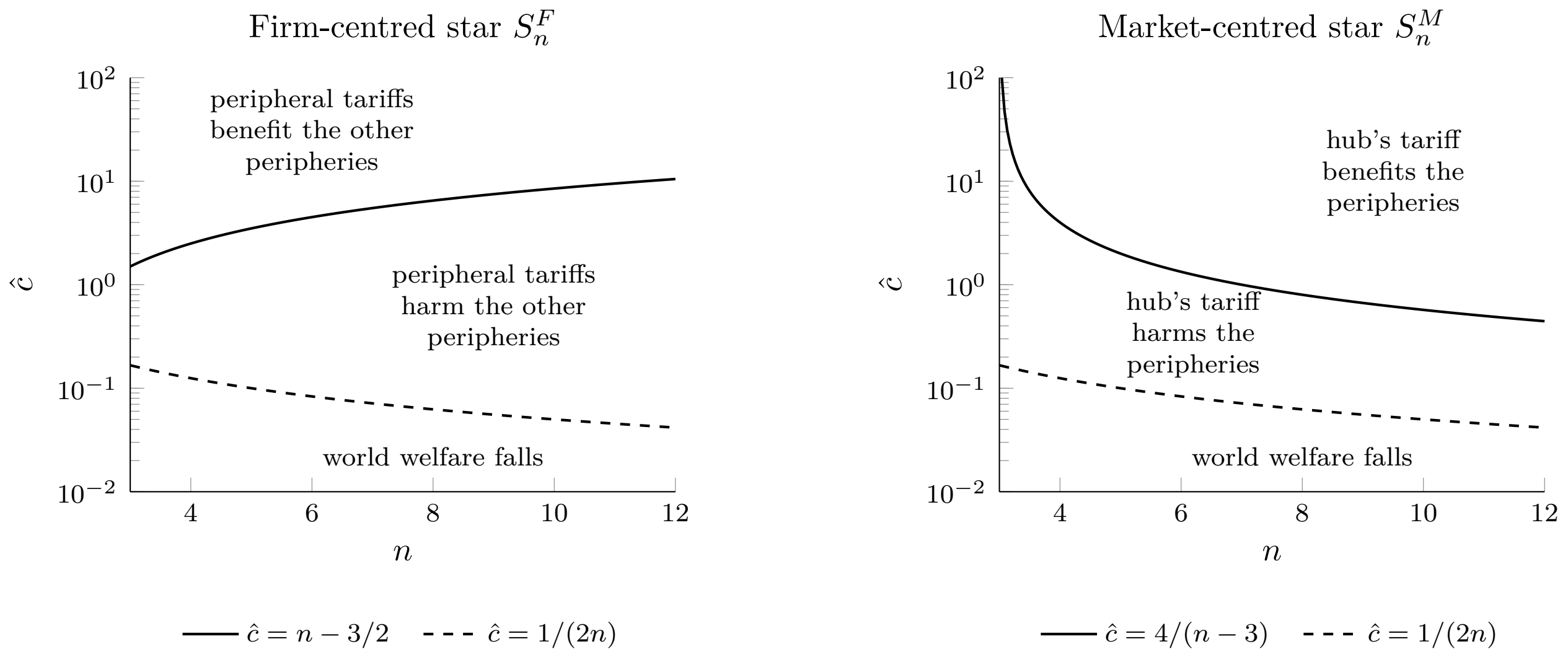
\begin{figure}[htbp]
\centering
\pgfplotsset{starplot/.style={width=7.4cm,height=6cm,xmin=3,xmax=12,
  ymin=0.01,ymax=100,xlabel={$n$},ylabel={$\chat$},
  tick label style={font=\scriptsize},label style={font=\small},
  title style={font=\small},axis lines*=left,samples=200,
  legend style={font=\scriptsize,draw=none,fill=none,at={(0.5,-0.28)},anchor=north,legend columns=2,/tikz/every even column/.append style={column sep=8pt}}}}
\begin{tikzpicture}
\begin{axis}[ymode=log,starplot,title={Firm-centred star $S^F_n$}]
\addplot[black,thick,domain=3:12] {x-1.5};
\addlegendentry{$\chat=n-3/2$}
\addplot[black,dashed,thick,domain=3:12] {1/(2*x)};
\addlegendentry{$\chat=1/(2n)$}
\node[font=\scriptsize,align=center] at (axis cs:9,0.6) {peripheral tariffs\\harm the other\\peripheries};
\node[font=\scriptsize,align=center] at (axis cs:6,30) {peripheral tariffs\\benefit the other\\peripheries};
\node[font=\scriptsize,align=center] at (axis cs:8,0.022) {world welfare falls};
\end{axis}
\end{tikzpicture}\hfill
\begin{tikzpicture}
\begin{axis}[ymode=log,starplot,title={Market-centred star $S^M_n$}]
\addplot[black,thick,domain=3.04:12] {4/(x-3)};
\addlegendentry{$\chat=4/(n-3)$}
\addplot[black,dashed,thick,domain=3:12] {1/(2*x)};
\addlegendentry{$\chat=1/(2n)$}
\node[font=\scriptsize,align=center] at (axis cs:6.2,0.33) {hub's tariff\\harms the\\peripheries};
\node[font=\scriptsize,align=center] at (axis cs:9.5,12) {hub's tariff\\benefits the\\peripheries};
\node[font=\scriptsize,align=center] at (axis cs:8,0.022) {world welfare falls};
\end{axis}
\end{tikzpicture}
\caption{Signs of the marginal spillovers in the two stars
(Propositions~\ref{prop:firmstar} and~\ref{prop:marketstar}). Solid lines
separate the cost levels $\chat=c/\beta$ at which a tariff harms the affected
peripheral countries (below) from those at which it benefits them (above): in
$S^F_n$, the peripheral countries other than the one imposing the tariff; in
$S^M_n$, all peripheral countries, as only the hub imposes tariffs.
Above the dashed line, $\chat=1/(2n)$, a marginal tariff raises world welfare;
below it, it lowers world welfare. The vertical axis is logarithmic.}
\label{fig:stars}
\end{figure}

Figure~\ref{fig:stars} summarizes Propositions~\ref{prop:firmstar}
and~\ref{prop:marketstar}. Unlike in $K_n$ and $C_n$, where all link
quantities are equal and a marginal tariff lowers world welfare
(Proposition~\ref{prop:world}), in both stars it raises world welfare once
$\chat>1/(2n)$. The expression in Proposition~\ref{prop:world}
explains the mechanism. At free trade, the gap between price and marginal
cost on a link equals $\beta$ times the quantity it carries, so an additional
unit of output is socially worth more on links that carry larger quantities. In both
stars the taxed links are small export links ($0.435$ in $S^F_5$ and $0.5$ in
$S^M_5$ at the baseline parameterization), whereas output expands mainly on
domestic links, which carry about five times as much ($2.39$ and $2.25$
for the peripheral firms' home sales). A tariff lowers total output, which reduces world welfare, but it also
moves output towards links on which it is worth more; when costs are convex
enough, reallocation is strong and the second effect dominates. The threshold
is the same in the two stars,
although their trade structures are opposite: in one a single firm exports to
every market, in the other a single country imports from every firm. We have
not found a general explanation for this coincidence; by
Proposition~\ref{prop:world} it amounts to a common sign change of
$\mathbf 1^\top D^{-2}\mathbf h_k$ in the two networks. These statements concern
marginal tariffs; they need not extend to arbitrary finite tariffs.

\section{Rankings across Topologies}
\label{sec:rankings}

\subsection{Local measures}

\begin{figure}[htbp]
\centering
\begin{tikzpicture}
\begin{axis}[width=0.72\textwidth,height=7.2cm,
  xlabel={Dangerousness $\Pd_k$},ylabel={Vulnerability $\Vd_k$},
  xmin=-0.08,xmax=1.6,ymin=-0.1,ymax=1.95,
  legend pos=outer north east,legend style={font=\footnotesize,draw=none},
  tick label style={font=\footnotesize},label style={font=\small},
  nodes near coords,point meta=explicit symbolic,
  every node near coord/.style={font=\tiny\sffamily,anchor=south west,inner sep=1pt}]
\addplot[domain=0:1.6,dashed,gray,forget plot]{x};
\addplot[only marks,mark=square*,mark options={fill=black}] coordinates {(1.004,1.004) [A]};
\addlegendentry{$K_5$}
\addplot[only marks,mark=triangle*,mark options={fill=blue},blue] coordinates {(0.393,0.081) [A] (0.000,1.248) [C]};
\addlegendentry{$S^F_5$}
\addplot[only marks,mark=diamond*,mark options={fill=red},red] coordinates {(0.000,0.075) [A] (0.300,0.000) [C]};
\addlegendentry{$S^M_5$}
\addplot[only marks,mark=pentagon*,mark options={fill=teal},teal] coordinates {(1.172,1.735) [A] (0.395,0.020) [C]};
\addlegendentry{$CP_5$}
\addplot[only marks,mark=*,mark options={fill=orange},orange] coordinates {(0.000,1.164) [A] (0.986,1.300) [B] (1.276,1.268) [C] (1.300,0.793) [D] (0.989,0.027) [E]};
\addlegendentry{$L_5$}
\addplot[only marks,mark=o,thick,violet] coordinates {(1.421,1.421) [A]};
\addlegendentry{$C_5$}
\end{axis}
\end{tikzpicture}
\caption{Dangerousness and vulnerability of every country, $n=5$
($\alpha=10$, $\beta=c=1$). Labels identify countries; countries in equivalent
positions are shown once. The dashed line is $\Pd=\Vd$, on which all countries of
country-transitive networks lie (Proposition~\ref{prop:coincide}).}
\label{fig:scatter}
\end{figure}
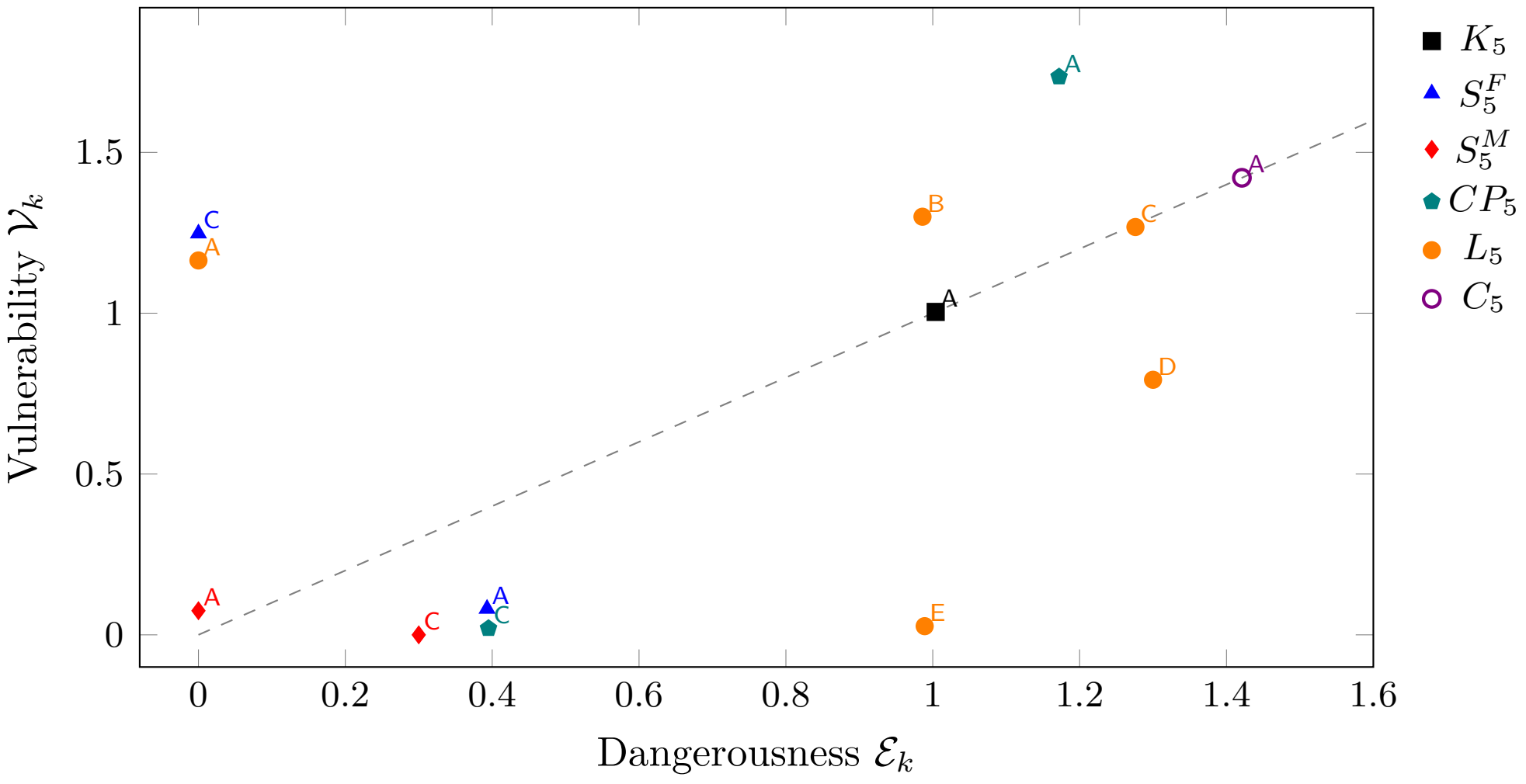

Table~\ref{tab:local5} reports the local measures for $n=5$, with countries
labelled as in Figure~\ref{fig:topologies}, and Table~\ref{tab:spill} the full
spillover matrices of $S^F_5$, $CP_5$, $L_5$ and $C_5$ (those of $K_5$ and
$S^M_5$ are described in its notes); Table~\ref{tab:local3} in
Appendix~\ref{app:tables} gives the local measures for $n=3$, and
Table~\ref{tab:supp} the harm per
taxed supplier and relative vulnerability. Figure~\ref{fig:scatter} plots every
country's dangerousness against its vulnerability. At $n=5$ and $\chat=1$ every
off-diagonal entry of $M$ is non-positive, so the gross measures coincide with
the net ones ($\Pd^+=\Pd$, $\Vd^+=\Vd$). With $n=3$ at the baseline, they
differ only in $CP_3$, where the core countries' tariffs benefit the peripheral country, as
they do at every cost level we consider. At other cost levels they also
differ in $CP_5$ for $\chat\in\{2,4\}$, where the core countries' tariffs
benefit the peripheral countries, and in the cases with positive spillovers
identified in Propositions~\ref{prop:firmstar} and~\ref{prop:marketstar}.

\begin{table}[!htbp]
\centering
\footnotesize
\setlength{\tabcolsep}{3.2pt}
\caption{Local measures at free trade, $n=5$ ($\alpha=10$, $\beta=c=1$)}
\label{tab:local5}
\begin{tabular}{llrrrrr@{\hskip 12pt}rrrr}
\toprule
& & \multicolumn{5}{c}{Dangerousness} & \multicolumn{4}{c}{Vulnerability}\\
\cmidrule(lr){3-7}\cmidrule(lr){8-11}
Net & Country & $m_{kk}$ & $\Pd_k$ & $\mathcal W_k$ & $\Pd_k/I_k$ & $\Fp_k$ & $\Vd_r$ & $\Vd^{\max}_r$ & $\Vd^{\mathrm{dir}}_r$ & $\Vd^{\mathrm{ind}}_r$\\
\midrule
$K_{5}$ & \textsf{A--E} & 0.848 & 1.004 & $-$0.156 & 0.402 & 3.023 & 1.004 & 0.251 & 2.500 & $-$1.496 \\
\addlinespace
$S^F_{5}$ & \textsf{A, B, D, E} & 0.563 & 0.393 & 0.170 & 0.904 & 1.050 & 0.081 & 0.027 & 0.000 & 0.081 \\
 & \textsf{C} & 0.000 & 0.000 & 0.000 & -- & 0.000 & 1.248 & 0.312 & 1.739 & $-$0.491 \\
\addlinespace
$S^{M}_{5}$ & \textsf{A, B, D, E} & 0.000 & 0.000 & 0.000 & -- & 0.000 & 0.075 & 0.075 & 0.500 & $-$0.425 \\
 & \textsf{C} & 1.200 & 0.300 & 0.900 & 0.150 & 1.400 & 0.000 & 0.000 & 0.000 & 0.000 \\
\addlinespace
$CP_{5}$ & \textsf{A, B} & 0.864 & 1.172 & $-$0.308 & 1.040 & 1.588 & 1.735 & 1.163 & 2.183 & $-$0.448 \\
 & \textsf{C--E} & 0.739 & 0.395 & 0.344 & 0.561 & 1.394 & 0.020 & 0.007 & 0.000 & 0.020 \\
\addlinespace
$L_{5}$ & \textsf{A} & 0.000 & 0.000 & 0.000 & -- & 0.000 & 1.164 & 0.946 & 1.158 & 0.006 \\
 & \textsf{B} & 1.036 & 0.986 & 0.050 & 0.852 & 0.811 & 1.300 & 1.063 & 1.368 & $-$0.069 \\
 & \textsf{C} & 1.182 & 1.276 & $-$0.094 & 0.933 & 0.958 & 1.268 & 1.045 & 1.368 & $-$0.100 \\
 & \textsf{D} & 1.206 & 1.300 & $-$0.094 & 0.950 & 0.958 & 0.793 & 0.757 & 1.158 & $-$0.365 \\
 & \textsf{E} & 1.039 & 0.989 & 0.050 & 0.854 & 0.811 & 0.027 & 0.022 & 0.000 & 0.027 \\
\addlinespace
$C_{5}$ & \textsf{A--E} & 1.217 & 1.421 & $-$0.204 & 0.995 & 1.000 & 1.421 & 1.116 & 1.429 & $-$0.007 \\
\bottomrule
\end{tabular}

\medskip
\begin{minipage}{\textwidth}\footnotesize
\textit{Notes:} Countries in equivalent positions have identical values and share a row. Non-importing countries have a zero row in $M$, so their $m_{kk}$,
dangerousness, world-welfare effect and footprint are $0$; ``--'' marks
the harm ratio, which is undefined for them. $m_{kk}$ is the marginal effect on
the imposing country's own welfare; $\Pd_k$ the net marginal loss imposed on all
other countries (negative if they gain on aggregate); $\mathcal W_k=dW^*/d\varepsilon_k$ the marginal effect on world welfare;
$\Pd_k/I_k$ the harm per unit of import volume (equivalently, per unit of
tariff revenue); $\Fp_k$
the propagation footprint. $\Vd_r$ is the net marginal loss of country $r$ when
all other countries raise their tariffs (negative if $r$ gains), $\Vd^{\max}_r$ the (signed) loss caused
by the most harmful partner with a tariff instrument, and
$\Vd^{\mathrm{dir}}_r=X_r$ and $\Vd^{\mathrm{ind}}_r$ the direct and indirect
components. In $S^F_5$ the hub firm is firm 3 (country $\ctry{C}$); in $S^M_5$ the hub
market is $\ctry{C}$; in $CP_5$ the core countries are $\ctry{A}$ and $\ctry{B}$.
\end{minipage}
\end{table}

\begin{table}[htbp]
\centering
\small
\caption{Welfare spillover matrices $M=[m_{kr}]$ at free trade, $n=5$ ($\alpha=10$, $\beta=c=1$)}
\label{tab:spill}
\begin{tabular}{lrrrrrr}
\toprule
Imposer $k$ $\backslash$ affected $r$ & $\ctry{A}$ & $\ctry{B}$ & $\ctry{C}$ & $\ctry{D}$ & $\ctry{E}$ & World\\
\midrule
\multicolumn{7}{l}{\emph{Firm-centred star $S^F_5$ (hub $\ctry{C}$)}}\\
\textsf{A} & 0.563 & $-$0.027 & $-$0.312 & $-$0.027 & $-$0.027 & 0.170 \\
\textsf{B} & $-$0.027 & 0.563 & $-$0.312 & $-$0.027 & $-$0.027 & 0.170 \\
\textsf{D} & $-$0.027 & $-$0.027 & $-$0.312 & 0.563 & $-$0.027 & 0.170 \\
\textsf{E} & $-$0.027 & $-$0.027 & $-$0.312 & $-$0.027 & 0.563 & 0.170 \\
\midrule
\multicolumn{7}{l}{\emph{Core--periphery $CP_5$ (core $\ctry{A}$, $\ctry{B}$)}}\\
\textsf{A} & 0.864 & $-$1.163 & $-$0.003 & $-$0.003 & $-$0.003 & $-$0.308 \\
\textsf{B} & $-$1.163 & 0.864 & $-$0.003 & $-$0.003 & $-$0.003 & $-$0.308 \\
\textsf{C} & $-$0.190 & $-$0.190 & 0.739 & $-$0.007 & $-$0.007 & 0.344 \\
\textsf{D} & $-$0.190 & $-$0.190 & $-$0.007 & 0.739 & $-$0.007 & 0.344 \\
\textsf{E} & $-$0.190 & $-$0.190 & $-$0.007 & $-$0.007 & 0.739 & 0.344 \\
\midrule
\multicolumn{7}{l}{\emph{Line $L_5$}}\\
\textsf{B} & $-$0.946 & 1.036 & $-$0.034 & $-$0.006 & $-$0.001 & 0.050 \\
\textsf{C} & $-$0.178 & $-$1.063 & 1.182 & $-$0.031 & $-$0.004 & $-$0.094 \\
\textsf{D} & $-$0.033 & $-$0.200 & $-$1.045 & 1.206 & $-$0.022 & $-$0.094 \\
\textsf{E} & $-$0.006 & $-$0.036 & $-$0.190 & $-$0.757 & 1.039 & 0.050 \\
\midrule
\multicolumn{7}{l}{\emph{Circle $C_5$}}\\
\textsf{A} & 1.217 & $-$0.047 & $-$0.047 & $-$0.211 & $-$1.116 & $-$0.204 \\
\textsf{B} & $-$1.116 & 1.217 & $-$0.047 & $-$0.047 & $-$0.211 & $-$0.204 \\
\textsf{C} & $-$0.211 & $-$1.116 & 1.217 & $-$0.047 & $-$0.047 & $-$0.204 \\
\textsf{D} & $-$0.047 & $-$0.211 & $-$1.116 & 1.217 & $-$0.047 & $-$0.204 \\
\textsf{E} & $-$0.047 & $-$0.047 & $-$0.211 & $-$1.116 & 1.217 & $-$0.204 \\
\bottomrule
\end{tabular}

\medskip
\begin{minipage}{0.9\textwidth}\footnotesize
\textit{Notes:} Rows: country raising a common marginal tariff on all its
imports. Zero rows of non-importing countries ($\ctry{C}$ in $S^F_5$, $\ctry{A}$ in $L_5$) are
omitted. In $K_5$ every diagonal entry is $0.848$ and every off-diagonal entry
$-0.251$; in $S^M_5$ the only non-zero row is that of $\ctry{C}$, with $m_{\ctry{C}\ctry{C}}=1.200$
and $m_{\ctry{C}r}=-0.075$ for $r\neq \ctry{C}$.
\end{minipage}
\end{table}

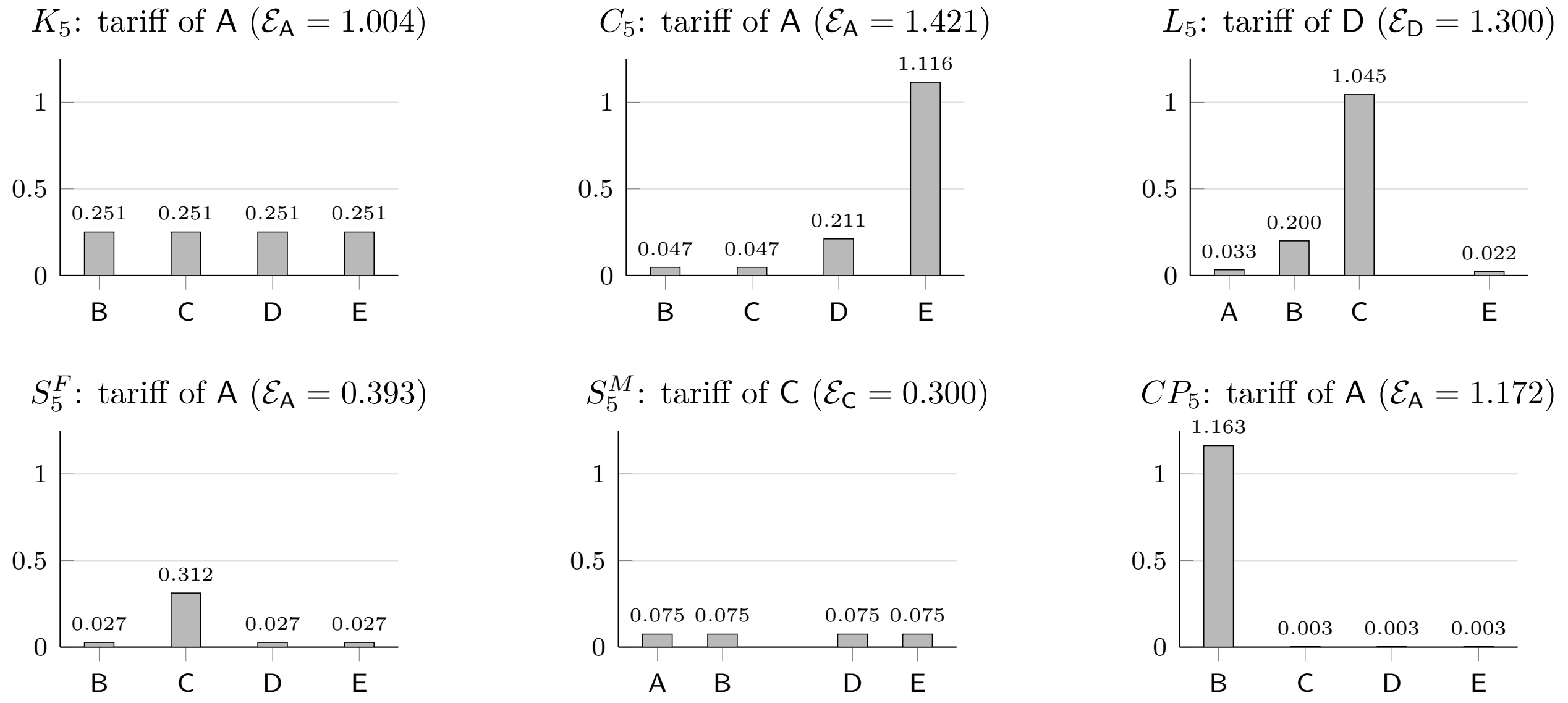
\begin{figure}[htbp]
\centering
\pgfplotsset{harmbar/.style={ybar,width=5.2cm,height=3.9cm,ymin=0,ymax=1.25,
  bar width=9pt,symbolic x coords={A,B,C,D,E},xtick=data,xticklabel style={font=\scriptsize\sffamily},
  ytick={0,0.5,1},tick label style={font=\scriptsize},
  title style={font=\small,yshift=-4pt},enlarge x limits=0.15,
  axis lines*=left,ymajorgrids,grid style={gray!25},
  nodes near coords,nodes near coords style={font=\tiny,text=black,/pgf/number format/fixed,/pgf/number format/fixed zerofill,/pgf/number format/precision=3}}}
\begin{tikzpicture}
\begin{axis}[harmbar,title={$K_5$: tariff of $\ctry{A}$ ($\Pd_{\ctry{A}}=1.004$)}]
\addplot[fill=gray!55,draw=black,line width=0.3pt] coordinates {(B,0.251) (C,0.251) (D,0.251) (E,0.251)};
\end{axis}
\end{tikzpicture}\hfill
\begin{tikzpicture}
\begin{axis}[harmbar,title={$C_5$: tariff of $\ctry{A}$ ($\Pd_{\ctry{A}}=1.421$)}]
\addplot[fill=gray!55,draw=black,line width=0.3pt] coordinates {(B,0.047) (C,0.047) (D,0.211) (E,1.116)};
\end{axis}
\end{tikzpicture}\hfill
\begin{tikzpicture}
\begin{axis}[harmbar,title={$L_5$: tariff of $\ctry{D}$ ($\Pd_{\ctry{D}}=1.300$)}]
\addplot[fill=gray!55,draw=black,line width=0.3pt] coordinates {(A,0.033) (B,0.200) (C,1.045) (E,0.022)};
\end{axis}
\end{tikzpicture}

\vspace{3mm}
\begin{tikzpicture}
\begin{axis}[harmbar,title={$S^F_5$: tariff of $\ctry{A}$ ($\Pd_{\ctry{A}}=0.393$)}]
\addplot[fill=gray!55,draw=black,line width=0.3pt] coordinates {(B,0.027) (C,0.312) (D,0.027) (E,0.027)};
\end{axis}
\end{tikzpicture}\hfill
\begin{tikzpicture}
\begin{axis}[harmbar,title={$S^M_5$: tariff of $\ctry{C}$ ($\Pd_{\ctry{C}}=0.300$)}]
\addplot[fill=gray!55,draw=black,line width=0.3pt] coordinates {(A,0.075) (B,0.075) (D,0.075) (E,0.075)};
\end{axis}
\end{tikzpicture}\hfill
\begin{tikzpicture}
\begin{axis}[harmbar,title={$CP_5$: tariff of $\ctry{A}$ ($\Pd_{\ctry{A}}=1.172$)}]
\addplot[fill=gray!55,draw=black,line width=0.3pt] coordinates {(B,1.163) (C,0.003) (D,0.003) (E,0.003)};
\end{axis}
\end{tikzpicture}
\caption{Who bears the harm of a marginal tariff, $n=5$ ($\alpha=10$,
$\beta=c=1$). Each panel shows the welfare loss $-m_{kr}$ that a marginal
common tariff of the imposing country $k$ causes in every other country $r$;
the bars add up to the imposer's dangerousness $\Pd_k$. The imposer is the
country named in the panel title: country $\ctry{A}$, except in $L_5$, where it is
the most dangerous country, $\ctry{D}$, and in $S^M_5$, where it is the hub $\ctry{C}$, the
only country with a tariff instrument. In $S^F_5$ the hub is $\ctry{C}$; in $CP_5$
the core countries are $\ctry{A}$ and $\ctry{B}$.}
\label{fig:harm}
\end{figure}

We begin with the two country-transitive networks. In $K_n$ and $C_n$ all countries share the same scores and $\Pd_k=\Vd_k$
(Proposition~\ref{prop:coincide}), but the two networks distribute the harm
of a tariff differently. In $K_5$ the loss caused by a tariff in country $\ctry{A}$ is
spread evenly over the four partners ($0.251$ each; Table~\ref{tab:spill} and
Figure~\ref{fig:harm}); in
$C_5$ the exporter that supplies $\ctry{A}$ bears $78.5\%$ of the total, the country
that exports into that exporter's home market bears most of the rest, and the
two remaining countries are barely affected. Harm travels upstream: the taxed
exporter redirects sales to its home market and displaces the exports of its
own upstream neighbour, which in turn redirects sales to its home market, and
so on. Countries in the circle
are more dangerous than in the complete network ($\Pd=1.421$ against $1.004$),
although they import less and their footprint is a third as large: the harm
ratio is $0.402$ in $K_5$ and $0.995$ in $C_5$. This concentration
suggests that network structure may matter for retaliation incentives in a
dynamic tariff game, which lies beyond the scope of this paper.

The asymmetric networks differentiate countries much more. In $S^F_5$ the hub $\ctry{C}$ is by far the most vulnerable country ($\Vd_{\ctry{C}}=1.248$,
against $0.081$), and $79\%$ of the harm each peripheral country causes is
borne by the hub. In $S^M_5$ the hub's tariff causes little harm ($\Pd_{\ctry{C}}=0.300$, a harm
ratio of $0.15$), although the hub imports from all four other countries. In $CP_5$ the two core countries are both the most dangerous
($\Pd=1.172$) and the most vulnerable ($\Vd=1.735$), and almost all of the harm
each causes is borne by the other ($m_{\ctry{A}\ctry{B}}=-1.163$).
They are the most dangerous even though each taxes a single foreign supplier,
against two for each peripheral country, so the number of direct trade
relationships does not explain dangerousness. Peripheral countries cause
moderate harm ($\Pd=0.395$), mostly to the core, and are almost immune
($\Vd=0.020$), because their firms do not export.

The line is the richest case, because every position is different. With $n=5$,
the most dangerous countries are the interior ones, $\ctry{D}$ and then $\ctry{C}$, and the
two ends of the set of importers, $\ctry{B}$ and $\ctry{E}$, are the least dangerous. The
most vulnerable countries are $\ctry{B}$, $\ctry{C}$ and $\ctry{A}$, and the downstream end $\ctry{E}$,
whose firm does not export, is almost immune ($\Vd_{\ctry{E}}=0.027$). The upstream end
$\ctry{A}$ has no instrument and loses $0.946$ from $\ctry{B}$'s tariff alone. The pattern of
harm in Table~\ref{tab:spill} again follows the direction of diversion: in
each row, the upstream neighbour whose exports are taxed suffers the largest
loss, losses diminish farther upstream, and the countries downstream of the
imposer lose little.

The country that harms others most need not be the one whose own welfare
rises most. The columns $m_{kk}$ and
$\mathcal W_k$ of Table~\ref{tab:local5} show the wedge of
Corollary~\ref{cor:harmgain} at work. In $CP_5$ a core country gains $0.864$
at the margin and imposes a loss of $1.172$ on the others, as its tariff
lowers world welfare; a peripheral country gains $0.739$ but imposes a loss of
only $0.395$, because $0.344$ of its gain is an increase in world welfare
($\mathcal W_k=0.344$) rather than welfare taken from the others. At
$n=3$ the core is more than twice as dangerous as the periphery although their
marginal gains are almost equal ($0.915$ and $0.921$), and in $CP_3$ at
$\chat=0.25$ the peripheral country gains more than the core, both at the margin and with
their best responses. The gap can be small and still change the ranking: in
$L_6$ at $\chat=1$ country $\ctry{D}$ is the most dangerous ($\Pd=1.367$), but $\ctry{E}$,
one position downstream, has the largest marginal and best-response gain,
because its tariff destroys less world welfare.

Vulnerability can also be divided according to who bears it.
Table~\ref{tab:decomp} in Appendix~\ref{app:further} separates each country's
vulnerability into the loss of
its firm's profit, $\Vd^\pi_r$, and the loss of its consumers' surplus,
$\Vd^{CS}_r$ (country $r$ collects no tariff revenue, as only the other
countries raise their tariffs). The profit loss
is the larger component almost everywhere, and consumers almost always gain
from foreign tariffs ($\Vd^{CS}_r<0$), because diverted output lands in their
market. Low vulnerability can therefore come from two different sources. In
$S^M_5$ the peripheral countries' firms lose $0.300$ in profit, but their
consumers gain $0.225$ as the firms redirect output home. In $CP_5$ the
peripheral countries' consumers gain almost exactly what their firms lose.
The downstream end of $L_5$ is the exception: its firm gains from the other
countries' tariffs ($\Vd^\pi_{\ctry{E}}=-0.192$), because it faces less import
competition at home, and its consumers lose.

\subsection{Strategic measures}

Table~\ref{tab:strat5} reports the strategic measures for $n=5$
(Table~\ref{tab:strat3} in Appendix~\ref{app:tables} for $n=3$). Three observations
stand out.

First, at the baseline parameterization and within each network, the rankings
of countries by $\Pd$, $\Pd^{BR}$ and $\Pd^N$ coincide for $n=3$ and $n=5$,
with a single exception: in $L_5$, $\ctry{E}$ is
marginally more dangerous than $\ctry{B}$ locally and unilaterally, but less so at the
Nash equilibrium. Likewise, the ranking by $\Vd^N$ coincides with that by $\Vd$
in every network.

Second, the net outcome of the tariff war, $\Delta W^N_r$, combines both sides
of a country's position. Countries that export a lot but have no tariff instrument
(the hub of $S^F_n$ and the upstream end of $L_n$) are the largest losers in
their networks; countries that
import but do not export (the downstream end of $L_n$, the hub of $S^M_n$, and
the peripheral countries of $S^F_n$ and $CP_n$) gain, because they collect
tariff revenue and their firms are not exposed to the other countries'
tariffs. At the baseline parameterization,
the country-transitive networks exhibit a prisoner's-dilemma-like outcome: each
country has an incentive to impose tariffs unilaterally, yet all countries are
worse off at the Nash equilibrium than under free trade ($\Delta W^N=-0.223$
in $K_5$ and $-0.417$ in $C_5$). In the asymmetric networks, by contrast, the
tariff war has winners as well as losers.

Third, finite tariffs can change the size of a spillover substantially. In
$S^M_5$ at the baseline, the hub's best-response tariff ($1.111$) reduces the
welfare of each peripheral country by only $0.003$, whereas extrapolating the
marginal effect of Proposition~\ref{prop:marketstar} ($0.075$ per unit of
tariff) would suggest a loss of about $0.083$: the second-order effects of the
tariff almost cancel the first-order loss.

\begin{table}[htbp]
\centering
\small
\caption{Strategic measures, $n=5$ ($\alpha=10$, $\beta=c=1$)}
\label{tab:strat5}
\begin{tabular}{llrrrrrrr}
\toprule
& & \multicolumn{3}{c}{Unilateral best response} & \multicolumn{4}{c}{Nash equilibrium}\\
\cmidrule(lr){3-5}\cmidrule(lr){6-9}
Net & Country & $\tau^{BR}_k$ & $\Delta W^{BR}_k$ & $\Pd^{BR}_k$ & $\tau^N_k$ & $\Pd^N_k$ & $\Vd^N_r$ & $\Delta W^N_r$\\
\midrule
$K_{5}$ & \textsf{A--E} & 0.712 & 0.302 & 0.516 & 0.919 & 0.633 & 0.725 & $-$0.223 \\
\addlinespace
$S^F_{5}$ & \textsf{A, B, D, E} & 0.738 & 0.208 & 0.136 & 0.972 & 0.208 & 0.045 & 0.316 \\
 & \textsf{C} & -- & -- & 0.000 & -- & 0.000 & 0.813 & $-$0.813 \\
\addlinespace
$S^{M}_{5}$ & \textsf{A, B, D, E} & -- & -- & 0.000 & -- & 0.000 & 0.003 & $-$0.003 \\
 & \textsf{C} & 1.111 & 0.667 & 0.012 & 1.111 & 0.012 & 0.000 & 0.667 \\
\addlinespace
$CP_{5}$ & \textsf{A, B} & 1.018 & 0.440 & 0.808 & 1.264 & 1.003 & 1.438 & $-$0.760 \\
 & \textsf{C--E} & 0.762 & 0.282 & 0.131 & 0.951 & 0.109 & $-$0.044 & 0.483 \\
\addlinespace
$L_{5}$ & \textsf{A} & -- & -- & 0.000 & -- & 0.000 & 0.969 & $-$0.969 \\
 & \textsf{B} & 1.615 & 0.837 & 0.987 & 1.565 & 0.820 & 1.170 & $-$0.385 \\
 & \textsf{C} & 1.790 & 1.058 & 1.487 & 1.627 & 1.080 & 1.142 & $-$0.268 \\
 & \textsf{D} & 1.826 & 1.101 & 1.543 & 1.637 & 1.096 & 0.655 & 0.230 \\
 & \textsf{E} & 1.629 & 0.846 & 0.999 & 1.475 & 0.714 & 0.037 & 0.657 \\
\addlinespace
$C_{5}$ & \textsf{A--E} & 1.841 & 1.121 & 1.768 & 1.639 & 1.171 & 1.304 & $-$0.417 \\
\bottomrule
\end{tabular}

\medskip
\begin{minipage}{0.92\textwidth}\footnotesize
\textit{Notes:} Countries in equivalent positions have identical values and share a row. $\tau^{BR}_k$ and $\tau^N_k$ are the tariffs (equal across
$k$'s foreign suppliers, Proposition~\ref{prop:uniform}) in the unilateral best
response from free trade and in the Nash equilibrium; $\Delta W^{BR}_k$
is the imposing country's gain from its best response; ``--'' marks countries
without a tariff instrument. The reported strategic profiles have positive
quantities, and their global optimality against unilateral deviations is
verified in Appendix~\ref{app:numerics}.
\end{minipage}
\end{table}

As a guide to magnitudes, free-trade prices in the importing markets at the
baseline with $n=5$ lie between $6.0$ and $7.8$. A unit tariff, the unit in which the local measures
are expressed, is therefore between 13\% and 17\% of the free-trade price in
the imposing country's market, and the best-response and Nash tariffs of
Table~\ref{tab:strat5}, between $0.71$ and $1.84$, correspond to between 10\%
and 26\% of that price, a range comparable to the tariff rates set by law in
2025 that are cited in the Introduction.

\subsection{A typology of positions}
\label{sec:typology}

The results suggest classifying positions by two characteristics of a country:
whether its market receives foreign firms, which gives it a tariff instrument,
and whether its firm exports, which gives it direct exposure to foreign
protection. Table~\ref{tab:typology} summarizes. We call countries whose firm
exports but whose market does not import \emph{sources}, as trade flows only
out of them, and countries whose market imports but whose firm does not export
\emph{sinks}, as trade flows only into them; countries that both import and
export face \emph{two-sided exposure}. The typology concerns
instruments and direct exposure only: how dangerous or vulnerable a country is
depends on the reallocation that follows a tariff, so an importer need not be
dangerous, an exporter need not be highly vulnerable, and a country that does
not export is still affected through its consumers and its firm's domestic
competition.

\begin{table}[htbp]
\centering
\small
\caption{A typology of network positions}
\label{tab:typology}
\hyphenpenalty=10000\exhyphenpenalty=10000
\begin{tabular}{>{\raggedright\arraybackslash}p{3.0cm}>{\raggedright\arraybackslash}p{5.6cm}>{\raggedright\arraybackslash}p{5.6cm}}
\toprule
 & Firm exports (direct exposure) & Firm does not export (no direct exposure)\\
\midrule
Market imports (tariff instrument) &
\emph{Two-sided exposure}: all countries of $K_n$ and $C_n$; core countries of
$CP_n$ (almost all of the harm each causes is borne by the other); interior countries of $L_n$.
They lose from the tariff war in the country-transitive networks and in the
core of $CP_n$, but interior countries of $L_n$ close to the downstream end can
gain. &
\emph{Sinks}: downstream end of $L_n$; hub of $S^M_n$; peripheral countries of
$S^F_n$ and of $CP_n$. Low vulnerability; they gain from the tariff war in every
case we compute.\\
\addlinespace
Market does not import (no instrument) &
\emph{Sources}: upstream end of $L_n$; hub of $S^F_n$; peripheral countries of
$S^M_n$. Unable to retaliate; at the baseline parameterization they lose from the
tariff war.$^{\dagger}$ &
\emph{Isolated} countries, which neither import nor export; none appears in our networks.\\
\bottomrule
\end{tabular}

\medskip
\begin{minipage}{0.92\textwidth}\footnotesize
$^{\dagger}$The upstream end of $L_n$ and the hub of $S^F_n$ lose for every
$\chat$ we consider. The peripheral countries of $S^M_n$ gain slightly when
costs are convex enough ($\chat\ge2$ for $n=5$, $\chat=4$ for $n=3$), because
the hub's tariffs push their firms back towards their uncontested home markets
(see Proposition~\ref{prop:marketstar}).
\end{minipage}
\end{table}

\section{Line Networks}
\label{sec:line}

Table~\ref{tab:line} reports, for $n=3,\dots,8$ and at the baseline
parameterization, the ranking of the countries of $L_n$ by each measure, from
highest to lowest. The
following regularities are numerical; they are not established analytically.

\begin{table}[htbp]
\centering
\footnotesize
\setlength{\tabcolsep}{4pt}
\caption{Rankings in line networks $L_n$ ($\alpha=10$, $\beta=c=1$), from highest to lowest}
\label{tab:line}
\begin{tabular}{rllllll}
\toprule
$n$ & $\Pd$ & $\Pd^{BR}$ & $\Pd^N$ & $\Vd$ & $\Vd^N$ & $\Delta W^N$ \\
\midrule
3 & \textsf{B\,C} & \textsf{B\,C} & \textsf{B\,C} & \textsf{A\,B\,C} & \textsf{A\,B\,C} & \textsf{C\,B\,A} \\
4 & \textsf{C\,B\,D} & \textsf{C\,D\,B} & \textsf{C\,B\,D} & \textsf{B\,A\,C\,D} & \textsf{B\,A\,C\,D} & \textsf{D\,C\,B\,A} \\
5 & \textsf{D\,C\,E\,B} & \textsf{D\,C\,E\,B} & \textsf{D\,C\,B\,E} & \textsf{B\,C\,A\,D\,E} & \textsf{B\,C\,A\,D\,E} & \textsf{E\,D\,C\,B\,A} \\
6 & \textsf{D\,E\,C\,F\,B} & \textsf{D\,E\,C\,F\,B} & \textsf{D\,E\,C\,B\,F} & \textsf{C\,B\,D\,A\,E\,F} & \textsf{C\,B\,D\,A\,E\,F} & \textsf{F\,E\,D\,C\,B\,A} \\
7 & \textsf{E\,D\,F\,C\,G\,B} & \textsf{E\,D\,F\,C\,G\,B} & \textsf{E\,D\,F\,C\,B\,G} & \textsf{C\,D\,B\,E\,A\,F\,G} & \textsf{C\,D\,B\,E\,A\,F\,G} & \textsf{G\,F\,E\,D\,C\,B\,A} \\
8 & \textsf{E\,F\,D\,G\,C\,H\,B} & \textsf{E\,F\,D\,G\,C\,H\,B} & \textsf{E\,F\,D\,G\,C\,B\,H} & \textsf{D\,C\,E\,B\,F\,A\,G\,H} & \textsf{D\,C\,E\,B\,F\,A\,G\,H} & \textsf{H\,G\,F\,E\,C\,D\,B\,A} \\
\bottomrule
\end{tabular}

\medskip
\begin{minipage}{0.95\textwidth}\footnotesize
\textit{Notes:} Country $\ctry{A}$ has no imports and is omitted from the dangerousness
columns (its value is $0$). $\Delta W^N$ is ordered from the largest gain to the
largest loss.
\end{minipage}
\end{table}

\begin{enumerate}[label=(\roman*),leftmargin=*]
\item \emph{The upstream end is the largest loser of the tariff war.} Country
$\ctry{A}$ has no instrument; its firm exports to $\ctry{B}$. It is the most vulnerable
country for $n=3$; as $n$ grows, interior countries overtake it in marginal
vulnerability, but its net loss at the Nash equilibrium (between $0.86$ and
$0.97$) is the largest for every $n=3,\dots,8$.
\item \emph{The downstream end is a sink.} Its firm does not export, so its
vulnerability is close to zero, and it is the largest winner of the tariff war
for every $n=3,\dots,8$.
\item \emph{Dangerousness peaks just downstream of the centre.} Numbering
countries from $1$ (upstream) to $n$, the most dangerous country is the one at
position $\lceil n/2\rceil+1$ for every $n$ from 4 to 8 at the baseline.
For $n=3$ the most dangerous country is $\ctry{B}$ at $\chat\in\{1,2,4\}$
and $\ctry{C}$ at $\chat\in\{0.25,0.5\}$. For $n\ge5$ the two least dangerous countries are the
first importer $\ctry{B}$, whose tariff taxes a firm that can retreat to its
uncontested home market $\ctry{A}$, and the downstream end. Under Nash tariffs the
downstream end becomes less dangerous than $\ctry{B}$ (column $\Pd^N$ of Table~\ref{tab:line}), because its
Nash tariff is the lowest in the chain.
\item \emph{Vulnerability peaks just upstream of the centre.} The most
vulnerable country is the one at position $\lfloor n/2\rfloor$. Interior countries' firms face
import competition at home, so a larger share of their profit comes from
exports; the upstream end's firm is a domestic monopolist and relies less on
its export market.
\end{enumerate}
Dangerousness and vulnerability thus peak at different positions, one on each
side of the centre. The locations depend on $\chat$, but not much. At
$\chat\in\{0.5,1,2\}$, (iii) holds for $4\le n\le14$ and (iv) for
$3\le n\le14$. On a grid of $121$ values of $\chat$ between $10^{-3}$ and
$10^{3}$, equally spaced on a logarithmic scale, both hold for every
$\chat\ge0.5$ when $5\le n\le14$ (670 configurations). For smaller $\chat$
they can fail by one position: for odd $n\ge7$, and for some even $n$ when
$\chat$ is very small. As $\chat\to0$ all interior countries take the same value
(Proposition~\ref{prop:c0}), so the maxima are determined by small
differences. For $n=4$ the most vulnerable country becomes the upstream end for
$\chat\gtrsim7$.

Part of the structure is analytical. The sign of the quantity responses can be
established exactly: a tariff on one link raises the quantity on the next link
of the chain, lowers it on the one after, and so on. Ordering the links of $L_n$ as in the
circle, each link interacts only with its two neighbours in the chain, with
positive interaction terms. Multiplying by $-1$ the row and the column of every
second link in the chain turns $D$ into a positive definite matrix whose off-diagonal entries are non-positive,
and the inverse of such a matrix has only positive entries when, as here, the
links form a connected chain. Hence the entry of $D^{-1}$ in positions $s$ and
$t$ of the chain has sign $(-1)^{s+t}$, and quantity responses to a tariff
alternate in sign along the chain (the same holds in $C_n$, whose cycle of
links has even length). The alternating pattern does not by itself sign the
welfare spillovers, which also depend on the welfare gradients $B$, so we state
the location of the maxima as a conjecture: for $n\ge5$ and $\chat$ not too
small, dangerousness is maximal at position $\lceil n/2\rceil+1$ and
vulnerability at position $\lfloor n/2\rfloor$. In the 670 configurations
above, the gap between the first and the second country is at least
$2.3\times10^{-7}$ for dangerousness and $1.6\times10^{-8}$ for vulnerability;
the smallest gaps, attained at $n=13$ and $\chat\approx0.5$, were confirmed in
exact rational arithmetic.

\section{Random Networks}
\label{sec:random}

The benchmark networks are stylized, and in several of them trade volumes fail
as a guide for structural reasons, such as a country's lack of a tariff
instrument or of direct exposure. To assess how informative trade volumes are
in less structured networks, we draw random participation networks. For each
$n\in\{6,8,10\}$ and $p\in\{0.2,0.4,0.6\}$, every foreign link is present
independently with probability $p$, and every firm sells at home. We keep 200
networks for each pair $(n,p)$, discarding draws in which fewer than three
countries import or fewer than three export, or in which Assumption~\ref{ass:interior} fails at some
$\chat\in\{0.25,1,4\}$; 1,800 networks
remain. In each network we compare the ranking of the importing countries by
dangerousness with their ranking by import volume $I_k$, and the ranking of all
countries by vulnerability with their ranking by export volume $X_r$. We report
two statistics: the share of networks in which the country with the largest
volume also has the largest measure, and the share of discordant pairs, that
is, of pairs of countries with different volumes in which the country with the
larger volume has the smaller measure. To separate the structure of each market
from the rest of the network, we also compare dangerousness with its value at
$c=0$ in the same network, which by Proposition~\ref{prop:c0} depends only on
the number of firms selling in the country's market.

\begin{table}[!htbp]
\centering
\small
\caption{Trade volumes as predictors of dangerousness and vulnerability in
1,800 random networks}
\label{tab:random}
\begin{tabular}{ccc@{\hskip 10pt}cccc@{\hskip 10pt}cc}
\toprule
& & & \multicolumn{4}{c}{Dangerousness} & \multicolumn{2}{c}{Vulnerability}\\
\cmidrule(lr){4-7}\cmidrule(lr){8-9}
& & Random & \multicolumn{2}{c}{Import volume} & \multicolumn{2}{c}{Benchmark $c=0$} & \multicolumn{2}{c}{Export volume}\\
\cmidrule(lr){4-5}\cmidrule(lr){6-7}\cmidrule(lr){8-9}
$\chat$ & $p$ & guess & Top & Discordant & Top & Discordant & Top & Discordant\\
\midrule
0.25 & 0.2 & 17 & 37 & 30 & 48 & 36 & 75 & 7\\
 & 0.4 & 14 & 12 & 55 & 55 & 24 & 67 & 12\\
 & 0.6 & 13 & 3 & 71 & 72 & 13 & 66 & 12\\
\addlinespace
1 & 0.2 & 17 & 35 & 32 & 39 & 47 & 66 & 10\\
 & 0.4 & 14 & 14 & 53 & 52 & 29 & 59 & 16\\
 & 0.6 & 13 & 3 & 69 & 68 & 15 & 56 & 18\\
\addlinespace
4 & 0.2 & 17 & 32 & 33 & 36 & 51 & 65 & 12\\
 & 0.4 & 14 & 13 & 54 & 51 & 30 & 54 & 19\\
 & 0.6 & 13 & 3 & 69 & 69 & 15 & 47 & 25\\
\bottomrule
\end{tabular}

\medskip
\begin{minipage}{\textwidth}\footnotesize
\textit{Notes:} All entries are percentages. 200 networks for each $n\in\{6,8,10\}$ and each link
probability $p$; each row pools the 600 networks with the same $p$ (200 for
each $n$); $\alpha=10$, $\beta=1$. ``Top'': percentage of networks in which
the country with the largest value of the predictor is the most dangerous
(among importing countries) or the most vulnerable (among all countries); ties
in the predictor count as matches. ``Discordant'': percentage of pairs of
countries with different values of the predictor in which the country with the
larger value has the smaller measure. ``Benchmark $c=0$'': dangerousness of the
same network without cost linkages (Proposition~\ref{prop:c0}). ``Random
guess'': expected percentage of networks in which a country drawn at random
among the importing countries is the most dangerous; for vulnerability, a
random guess among all countries succeeds in about 13\% of networks.
\end{minipage}
\end{table}

Table~\ref{tab:random} reports the results. Import volume is a poor guide to
dangerousness, and an increasingly misleading one as networks become denser.
In sparse networks ($p=0.2$) the largest importer is the most dangerous
country in about a third of the networks, twice as often as a random guess
among the importing countries. In dense networks ($p=0.6$) it is the most
dangerous country in about 3\% of them, far less often than a random guess,
and in about 70\% of pairs the larger importer is the less dangerous country.
A market with many suppliers imports more, but in a dense network each
supplier that it taxes has many alternative outlets, so reallocation offsets
much of the direct burden, as in the complete network
(Proposition~\ref{prop:complete}); without cost linkages,
Proposition~\ref{prop:c0} shows that dangerousness falls once a market has
more than two foreign suppliers. Market structure accounts for much of this pattern in
dense networks: the benchmark with $c=0$ identifies the most dangerous country
in about 70\% of them. It accounts for much less in sparse networks, where it
identifies the most dangerous country in 36--48\% of them and misorders
36--51\% of pairs. When firms reach few markets, the harm that a tariff causes
depends on where the taxed firms can redirect their sales, not only on how many
firms serve the taxing market.

Export volume is a much better guide to vulnerability. The largest exporter is
the most vulnerable country in 47--75\% of the networks, and only 7--25\% of
pairs are discordant. Its predictive power declines as costs become more
convex, because stronger reallocation makes indirect effects more important. Vulnerability is thus largely a matter
of direct exposure, adjusted by the network, whereas dangerousness depends
mainly on what happens after the tariff: on the outlets of the taxed firms and
on whom they displace.

\section{Robustness}
\label{sec:robustness}

By Proposition~\ref{prop:scale}, $\alpha$ and $\beta$ only rescale all
measures and leave every ranking unchanged, so it suffices to vary $\chat$,
which we take in $\{0.25,0.5,1,2,4\}$; Tables~\ref{tab:robL} and~\ref{tab:robS} in
Appendix~\ref{app:further} report the results. The qualitative findings are
robust. In $K_n$ and $C_n$ all countries keep identical values
(Proposition~\ref{prop:symmetry}) and everyone loses from the tariff war. In
$L_5$ the vulnerability ranking ($\ctry{B}>\ctry{C}>\ctry{A}>\ctry{D}>\ctry{E}$), the most dangerous country
($\ctry{D}$) and the largest loser of the tariff war ($\ctry{A}$) do not change; only the two
least dangerous countries, $\ctry{B}$ and $\ctry{E}$, swap places for $\chat\ge2$, and at
$\chat=4$ country $\ctry{D}$ overtakes $\ctry{E}$ as the largest winner.

In the stars the signs of the spillovers follow
Propositions~\ref{prop:firmstar} and~\ref{prop:marketstar}, and the
dangerousness of the hub of $S^M_5$ decreases with $\chat$: it is zero at
$\chat=2$ and negative at $\chat=4$, as Proposition~\ref{prop:marketstar}(ii)
establishes, whereas in $S^M_3$ it remains positive. In $CP_5$ the core countries are always both more dangerous and
more vulnerable than the peripheral ones and lose from the tariff war, whereas
the peripheral countries gain. Peripheral vulnerability is always small and
can change sign: in $CP_5$ it is positive only for $0.25<\chat<1.5$ and
slightly negative for larger values, and in $CP_3$ it is slightly negative at
every cost level, as the core's tariffs push core firms towards the periphery,
whose consumers gain. The same happens in $S^F_n$: the peripheral countries'
vulnerability turns slightly negative for $\chat\ge2$ when $n=3$ and at
$\chat=4$ when $n=5$, in line with Proposition~\ref{prop:firmstar}(iii).
Robustness to the number of countries is examined for line networks in
Section~\ref{sec:line}, and to less structured networks in
Section~\ref{sec:random}.

\section{Discussion}
\label{sec:discussion}

Dangerousness and vulnerability coincide in country-transitive and regular
networks (Propositions~\ref{prop:symmetry} and~\ref{prop:coincide}). Where
they differ, what makes a country dangerous or vulnerable? The typology of
Section~\ref{sec:typology} tells which countries have a tariff instrument and
which are directly exposed; the decomposition \eqref{eq:decomp} tells how
much. Dangerousness is import volume minus the offsetting gains that
reallocation generates in the other countries. The offset is small when the
taxed exporters have few alternative outlets, or outlets in which they
displace other countries' exporters, and large when they have many outlets or
can retreat to a home market without foreign rivals. Vulnerability is export volume net of the domestic welfare effects of
reallocated output; these effects accrue largely to consumers, who gain when
foreign tariffs divert output into their market.

These findings have four implications for trade policy, subject to the limitations
of a stylized model. First, assessments of exposure to a trade dispute based on bilateral trade volumes can be
misleading: countries with the same volumes can differ in the losses they
suffer (as in the example of the Introduction), and an importing hub can even
benefit the countries it taxes (Proposition~\ref{prop:marketstar}). Import
volumes are a particularly poor guide to the harm that a country's tariffs
cause abroad, whereas export volumes are a better, though imperfect, guide to
exposure (Section~\ref{sec:random}). The
spillover matrix, which needs only the participation network and the cost
ratio $\chat$, ranks countries by the losses that tariffs transmit through the
network and shows where they concentrate.

Second, retaliation requires imports to tax, and the
most exposed country may have none: the home country of the only exporter in
the firm-centred star is the most vulnerable country and cannot respond with
tariffs, so its protection rests on trade rules and agreements rather than on
the threat of retaliation. Conversely, when harm is concentrated, as in the
core--periphery network, where in all the cases we compute almost all of the
harm caused by each core country is borne by the other, the dispute is in effect
bilateral, which suggests that it could also be negotiated bilaterally.

Third, for the design of trade agreements, the countries most able to harm
others need not be those with the strongest incentive to protect, because
dangerousness equals the effect of a tariff on the imposing country's own
welfare minus its effect on world welfare (Corollary~\ref{cor:harmgain}). The likely initiators of escalation
and the countries whose restraint matters most to the rest of the world can
therefore differ, and so can the natural targets of coordination. Section~\ref{sec:rankings}
gives examples in the line and the core--periphery network.

Fourth, the presumption that
protection is globally inefficient in imperfectly competitive markets depends
on the network: it holds, at the margin, whenever all firm--market sales are
equal at free trade, but fails in hub-and-spoke structures with sufficiently
convex costs (Propositions~\ref{prop:firmstar} and~\ref{prop:marketstar}).

These implications, and our results more generally, rest on several
simplifying assumptions. We assume one firm per country, homogeneous demand
and cost parameters, a fixed participation network, and an interior free-trade
equilibrium, which entails no loss of generality for the local measures
(Section~\ref{sec:cournot}). The strategic analysis is static: it does not model sequential
retaliation, the credibility of threats, or bargaining, so our results on
concentrated bilateral spillovers are only suggestive about retaliation
incentives. Heterogeneous market sizes would break the symmetry results and
introduce size effects that our analysis deliberately abstracts from. Extending
the measures to empirical trade networks, with several firms per country and
heterogeneous parameters, is a natural next step: the definitions and
Proposition~\ref{prop:matrix} carry over once each country's welfare includes
the profits of all its firms, although
Proposition~\ref{prop:scale} then no longer reduces the parameters to a single
ratio. Two inputs would then be needed. The participation network can be read
from firm-level customs data, which record the destinations that each exporter
serves, or approximated at the industry level by the presence of bilateral
trade flows. The cost ratio $\chat$ governs how strongly a firm's sales in one
market respond to shocks in another, and could be calibrated to firm-level
estimates of that response, such as those of \citet{almunia2021venting}.

\section{Conclusion}
\label{sec:conclusion}

This paper asks which countries are the most dangerous and which the most
vulnerable when tariffs propagate through a network of multimarket firms. The
welfare spillover matrix answers both questions: a country's row gives the harm
its tariffs cause abroad, and its column gives its vulnerability to foreign
tariffs. Countries with the same trade volumes, the same number of distinct
partners and the same effect on world welfare can differ in both measures,
because what matters is where the sales
displaced by a tariff go and whom they displace there. Assessments of exposure to a tariff dispute
should therefore look beyond bilateral trade volumes to the structure of the
network. Two characteristics of a position, whether a country imports and
whether its firm exports, determine which countries can harm others and which
are directly exposed; the network determines how much.

Some results hold analytically. Dangerousness and vulnerability balance in
aggregate and
coincide country by country if and only if each country's tariff affects world
welfare as much as all tariffs together affect that country, a condition met
in every regular network. Without cost linkages they
depend only on local market structure, and no country benefits from another's
tariff. With strictly convex costs, the circle is more dangerous than the
complete network once it has five or more countries, because a tariff taxes
a supplier whose only alternative outlet is its home market. In a
firm-centred star, the home country of the only exporter is the most
vulnerable country and cannot retaliate. In a market-centred star, the
importing hub is not exposed and, with enough countries and convex enough
costs, benefits the countries it taxes. Starting from free trade, a marginal tariff lowers world
welfare whenever all firm--market sales are equal, but raises it in both stars
once costs are convex enough, because the tariff shifts output from small export
links towards large domestic ones.

Other results are numerical. For every cost level we consider, the two core
countries of a core--periphery
network are both the most dangerous and the most vulnerable, and almost all of
the harm that each causes is borne by the other. In line networks of five to
fourteen countries, the most dangerous country lies just past the middle of the
line, in the direction in which goods flow, and the most vulnerable just before
it, whenever cost convexity is not too low; we state
this pattern as a conjecture. In random networks, the largest importer is
the most dangerous country in at most 37\% of networks, and in only
3\% of dense ones, whereas the largest exporter is the most vulnerable in about
half to three quarters of cases. Exposure to foreign tariffs thus follows
direct trade more closely than the harm a tariff causes abroad, which depends
above all on the alternatives open to the taxed firms. In the configurations studied, the main rankings
largely persist at Nash equilibria verified against all unilateral tariff
deviations, although whether these equilibria are unique remains open.

Natural next steps are an analytical proof of the location of the maxima in
line networks, an explanation of the common world-welfare threshold of the two
stars, a dynamic model of retaliation, and the application of the spillover
matrix to empirical trade networks with several firms per country.

\subsection*{Declaration of Generative AI and AI-Assisted Technologies in the Manuscript Preparation Process}

During the preparation of this work the author used Claude (Anthropic) and
ChatGPT (OpenAI) in order to assist with drafting and editing the text,
checking analytical derivations and writing the code for the numerical computations. After using these tools,
the author reviewed and edited the content as needed and takes full
responsibility for the content of the published article.

{\setstretch{1.0}

}

\appendix
\section{Proofs}
\label{app:proofs}

\paragraph{Proof of Lemma~\ref{lem:pd}.}
Let $\mathbf a_k\in\{0,1\}^g$ be the vector with a one in the position of each
link $(j,k)\in\G$ that serves market $k$ and zeros elsewhere, and let
$\mathbf f_i\in\{0,1\}^g$ be the vector with a one in the position of each link
$(i,\ell)\in\G$ of firm $i$ and zeros elsewhere. Then
$D=\beta\sum_k\mathbf a_k\mathbf a_k^\top+2c\sum_i\mathbf f_i\mathbf f_i^\top+\beta I$:
the first term contributes $\beta$ to every pair of links in the same market
(including the diagonal), the second $2c$ to every pair of links of the same
firm, and the third the remaining $\beta$ on the diagonal. The first two terms
are positive semidefinite and the third positive definite, so $D$ is symmetric,
as a sum of symmetric matrices, and positive definite (also when $c=0$). The
derivative of the objective of the maximization problem in the lemma with respect to $q_{ik}$ is
$\alpha-\tau_{ik}-(D\qv)_{(i,k)}=\alpha-\beta Q_{Mk}-\beta q_{ik}-\tau_{ik}-2cQ_{Fi}$,
which is firm $i$'s marginal profit on link $(i,k)$. Each firm's profit is
strictly concave in its own quantities, as its Hessian with respect to them is
$-2\beta I-2c\mathbf 1\mathbf 1^\top$, so a profile is an equilibrium if and
only if every firm's Kuhn--Tucker conditions hold. Hence, taken together, the
firms' Kuhn--Tucker conditions coincide with the optimality conditions of the
program, whose objective is a strictly concave quadratic function that
tends to $-\infty$ as $\lVert\qv\rVert\to\infty$, because $D$ is positive
definite; it therefore attains its maximum over the closed set $\{\qv\ge\mathbf 0\}$ at
exactly one point, which is the unique equilibrium. On the active set
$\mathcal A=\mathcal A(\tv)$ these conditions hold with equality and
quantities outside $\mathcal A$ are zero, so $(D\qv)_{\mathcal A}=D_{\mathcal
A}\qv_{\mathcal A}$ and $D_{\mathcal A}\qv_{\mathcal A}=(\bm\alpha-\tv)_{\mathcal A}$; as a principal
submatrix of a positive definite matrix, $D_{\mathcal A}$ is positive definite,
hence invertible. When every quantity is positive, $\mathcal A=\G$ and
$D\qv=\bm\alpha-\tv$. \qedb

\paragraph{Proof of Lemma~\ref{lem:concave}.}
Let $U_k$ be the $g\times|\GFin{k}|$ selection matrix of $k$'s foreign links,
$\Gamma=D^{-1}U_k$ and $\qv^0=D^{-1}(\bm\alpha-\sum_{\ell\neq k}U_\ell\tv_\ell)$.
If $\qv^0-\Gamma\tv_k\gg\mathbf 0$, this vector satisfies the Kuhn--Tucker
conditions with equality and is therefore the equilibrium
(Lemma~\ref{lem:pd}); conversely, if all equilibrium quantities are positive,
they equal $\qv^0-\Gamma\tv_k$. The set in the lemma is therefore the set of
$\tv_k$ that satisfy $\qv^0-\Gamma\tv_k\gg\mathbf 0$, that is, finitely many
strict linear inequalities, one for each link; such a set is open and convex.
On this set, $\qv^*=\qv^0-\Gamma\tv_k$. By \eqref{eq:Wr}, with
$P_\ell=\alpha-\beta Q_{M\ell}$,
$W_k(\qv,\tv)=\bm\eta^\top\qv-\tfrac12\qv^\top \Omega_k\qv+\tv_k^\top U_k^\top\qv$, where
$\bm\eta$ has entry $\alpha-\tau_{k\ell}$ on each link $(k,\ell)$ of firm $k$
and zero elsewhere, so that it depends only on the tariffs that other
countries levy on firm $k$, and $\Omega_k$ is the symmetric matrix defined by
$\qv^\top \Omega_k\qv=-\beta Q_{Mk}^2+2\beta\sum_\ell Q_{M\ell} z_\ell+2cQ_{Fk}^2$, with
$Q_{M\ell}$ total sales in market $\ell$, $z_\ell$ the sales of firm $k$ in market
$\ell$ (zero if it does not sell there), and $Q_{Fi}$ firm $i$'s total output; we
use the same symbols for a generic vector $\mathbf x$ in place of $\qv$. Substituting $\qv^*$, the quadratic part of
$W_k^*$ in $\tv_k$ is $-\tfrac12\tv_k^\top \Gamma^\top(\Omega_k+2D)\Gamma\,\tv_k$, because the
revenue term contributes $-\tv_k^\top U_k^\top D^{-1}U_k\tv_k=-\tv_k^\top \Gamma^\top D\Gamma\tv_k$.
The columns of $U_k$ are distinct unit vectors and $D$ is invertible, so $\Gamma$
has linearly independent columns. Hence, if $\Omega_k+2D$ is positive
definite, so is $\Gamma^\top(\Omega_k+2D)\Gamma$, and $W_k^*$ is strictly
concave. We now show that $\Omega_k+2D$ is positive definite. Take any
$\mathbf x\neq\mathbf 0$; with the notation above,
\begin{align*}
\mathbf x^\top(\Omega_k+2D)\mathbf x
&=-\beta Q_{Mk}^2+2\beta\sum_\ell Q_{M\ell} z_\ell+2cQ_{Fk}^2
+2\beta\sum_\ell Q_{M\ell}^2+2\beta\lVert\mathbf x\rVert^2+4c\sum_iQ_{Fi}^2\\
&=\beta(Q_{Mk}+z_k)^2+2\beta\sum_{\ell\neq k}\bigl(Q_{M\ell}+\tfrac12 z_\ell\bigr)^2\\
&\quad+\beta\Bigl(2\lVert\mathbf x\rVert^2-z_k^2-\tfrac12\sum_{\ell\neq k}z_\ell^2\Bigr)
+2cQ_{Fk}^2+4c\sum_iQ_{Fi}^2,
\end{align*}
using $\mathbf x^\top D\mathbf x=\beta\sum_\ell Q_{M\ell}^2+\beta\lVert\mathbf x\rVert^2+2c\sum_iQ_{Fi}^2$.
As the $z_\ell$ are entries of $\mathbf x$,
$\sum_\ell z_\ell^2\le\lVert\mathbf x\rVert^2$, so the third term is at least
$\beta\lVert\mathbf x\rVert^2>0$ and all other terms are non-negative, because
$\beta>0$ and $c\ge0$.
\qedb

\paragraph{Proof of Proposition~\ref{prop:matrix}.}
Under Assumption~\ref{ass:interior}, all quantities are positive at
$\tv=\mathbf 0$ and, by continuity, in a neighbourhood of it, where
$\qv^*=D^{-1}(\bm\alpha-\tv)$ (Lemma~\ref{lem:pd}); hence \eqref{eq:dW}
holds at free trade. In \eqref{eq:dW}, the direct term is the derivative of
$W_r$ with respect to $\tau_{ik}$ at fixed quantities: a unit increase in
$\tau_{ik}$ raises the tariff revenue of the importing country $k$ by $q_{ik}$
and lowers the profit of the exporting firm $i$, and hence the welfare of
country $i$, by the same amount. By \eqref{eq:m}, $m_{kr}=\sum_{(i,k)\in\GFin{k}}dW^*_r/d\tau_{ik}$. Summing the direct
terms of \eqref{eq:dW} over $(i,k)\in\GFin{k}$ gives $I_k$ for $r=k$, $-q^*_{rk}$
for the exporter $r$ (if $(r,k)\in\GF$) and $0$ otherwise, that is, $T_{kr}$.
Summing the indirect terms gives $-(\nabla_{\qv}W_r)^\top D^{-1}\mathbf h_k
=-\mathbf h_k^\top D^{-1}\nabla_{\qv}W_r=-[H^\top D^{-1}B]_{kr}$, as $D$ is
symmetric. \qedb

\paragraph{Proof of Corollary~\ref{cor:decomp}.}
Each foreign link $(i,k)$ contributes $q^*_{ik}(\mathbf 0)$ to $T_{kk}$ and
$-q^*_{ik}(\mathbf 0)$ to $T_{ki}$. Hence each row of $T$ sums to zero, so
$\operatorname{diag}(T)-T\mathbf 1$ is the vector of import volumes, and
column $r$ of $T$ sums to $I_r-X_r$, so $\operatorname{diag}(T)-T^\top\mathbf 1$
is the vector of export volumes. Both measures in Definition~\ref{def:measures}
are linear in $M$, and $M=T-R$, so
$\bm\Pd=[\operatorname{diag}(T)-T\mathbf 1]-[\operatorname{diag}(R)-R\mathbf 1]$.
The $k$th entry of $\operatorname{diag}(R)-R\mathbf 1$ is $-\sum_{r\neq k}R_{kr}$,
which gives the first expression in \eqref{eq:decomp}; the second follows in
the same way from the columns of $R$. \qedb

\paragraph{Proof of Corollary~\ref{cor:balance}.}
By Definition~\ref{def:measures}, $\sum_k\Pd_k=-\sum_k\sum_{r\neq k}m_{kr}$ and
$\sum_r\Vd_r=-\sum_r\sum_{k\neq r}m_{kr}$. Both double sums run over all
ordered pairs of distinct countries, so each equals minus the sum of the
off-diagonal entries of $M$. As total imports equal total exports,
$\sum_kI_k=\sum_rX_r$, the balance also holds for the direct and indirect
components of \eqref{eq:decomp} separately.
\qedb

\paragraph{Proof of Proposition~\ref{prop:world}.}
Adding \eqref{eq:Wr} over countries, each tariff payment appears once as a
cost to a firm and once as revenue for a government, so world welfare is
$W=\sum_k(\alpha Q_{Mk}-\tfrac\beta2Q_{Mk}^2)-c\sum_iQ_{Fi}^2$, with
$\partial W/\partial q_{ik}=\alpha-\beta Q_{Mk}-2cQ_{Fi}$. Under
Assumption~\ref{ass:interior}, the first-order condition
$\alpha-\beta Q_{Mk}-\beta q_{ik}-2cQ_{Fi}=0$ gives $\nabla_{\qv}W=\beta\qv^0$
at free trade. As tariffs cancel in $W$,
$dW^*/d\varepsilon_k=(\nabla_{\qv}W)^\top d\qv^*/d\varepsilon_k$, and
$d\qv^*/d\varepsilon_k=-D^{-1}\mathbf h_k$ (proof of
Proposition~\ref{prop:matrix}). As $\qv^0=D^{-1}\bm\alpha$ and $D$ is
symmetric, $(\qv^0)^\top=\alpha\mathbf 1^\top D^{-1}$, so
$dW^*/d\varepsilon_k=-\beta(\qv^0)^\top D^{-1}\mathbf h_k=-\alpha\beta\mathbf
1^\top D^{-2}\mathbf h_k$. If $\qv^0=q^0\mathbf 1$, then
$D\mathbf 1=(\alpha/q^0)\mathbf 1$, so $D^{-1}\mathbf 1=(q^0/\alpha)\mathbf 1$ and
$dW^*/d\varepsilon_k=-\alpha\beta(q^0/\alpha)^2\mathbf 1^\top\mathbf h_k
=-\beta(q^0)^2\lvert\GFin{k}\rvert/\alpha$. Finally, for the remark after the
proposition: if every market has $d_M$
suppliers and every firm sells in $d_F$ markets, each row of $D$ sums to
$\lambda=2(\beta+c)+(d_M-1)\beta+2c(d_F-1)=\beta(d_M+1)+2cd_F$, so
$\qv^0=D^{-1}\bm\alpha=(\alpha/\lambda)\mathbf 1$. \qedb

\paragraph{Proof of Corollary~\ref{cor:harmgain}.}
By Definition~\ref{def:measures},
$\Pd_k=-\sum_{r\neq k}m_{kr}=m_{kk}-\sum_rm_{kr}=m_{kk}-\mathcal W_k$.
Subtracting the same identity for another country $\ell$ gives
$\Pd_k-\Pd_\ell=(m_{kk}-m_{\ell\ell})-(\mathcal W_k-\mathcal W_\ell)$. If
$\mathcal W_k=\mathcal W_\ell$, then $\Pd_k-\Pd_\ell=m_{kk}-m_{\ell\ell}$, so the
two rankings coincide among such countries.
\qedb

\paragraph{Proof of Proposition~\ref{prop:scale}.}
Write $D=\beta\hat D(\chat)$, where $\hat D$ is the matrix $D$ with $\beta=1$ and
$c=\chat$, so that its entries are $2(1+\chat)$, $2\chat$, $1$ and $0$, and set $\qv=(\alpha/\beta)\hat\qv$, $\tv=\alpha\hat\tv$. The
maximization problem of Lemma~\ref{lem:pd} becomes
$(\alpha^2/\beta)\max_{\hat\qv\ge0}\{(\mathbf 1-\hat\tv)^\top\hat\qv-\tfrac12\hat\qv^\top\hat D\hat\qv\}$,
so $\hat\qv^*$ depends only on $(\G,\chat,\hat\tv)$. In particular,
$\qv^*(\mathbf 0)=(\alpha/\beta)\hat\qv^*(\mathbf 0)$, so
Assumption~\ref{ass:interior} holds for some $(\alpha,\beta,c)$ if and only if
it holds for all parameter values with the same $\chat$. Substituting in
\eqref{eq:Wr}, consumer surplus, profit and revenue are each $\alpha^2/\beta$
times a function of $(\hat\qv,\hat\tv,\chat)$, so
$W_r^*(\tv)=(\alpha^2/\beta)\,\hat W_r(\tv/\alpha;\G,\chat)$ for a function
$\hat W_r$ that depends only on the normalized tariffs, the network and
$\chat$. As $\varepsilon_k=\alpha\hat\varepsilon_k$, differentiating with respect
to $\varepsilon_k$ divides by $\alpha$ and gives the factor $\alpha/\beta$ for
$m_{kr}$, and
$D^{-1}=\beta^{-1}\hat D^{-1}$ gives the factor for $\Fp_k$. As payoffs in the
tariff game are positive multiples of functions of $\tv/\alpha$, a profile
$\tv$ is a best response or a Nash equilibrium if and only if $\tv/\alpha$ is
one in the normalized game. \qedb

\paragraph{Proof of Proposition~\ref{prop:symmetry}.}
Let $P$ be the $g\times g$ permutation matrix with
$(P\qv)_{(\sigma(i),\sigma(k))}=q_{ik}$ for every link $(i,k)$. As $\sigma$
preserves $\G$, and all markets have the same demand and all firms the same
cost, $PDP^\top=D$, $P\mathbf 1=\mathbf 1$, $P$ maps foreign links to foreign
links, and $P\mathbf h_k=\mathbf h_{\sigma(k)}$. Hence $P\qv^*(\tv)$ satisfies
the Kuhn--Tucker conditions at $P\tv$, because $DP=PD$ and
$P\bm\alpha=\bm\alpha$, and by uniqueness (Lemma~\ref{lem:pd})
$\qv^*(P\tv)=P\qv^*(\tv)$. Therefore $W^*_{\sigma(r)}(P\tv)=W^*_r(\tv)$ for every
$\tv$, which gives $m_{\sigma(k)\sigma(r)}=m_{kr}$ and the invariance of all
measures built from $M$. Import and export volumes are preserved because
$\qv^*(\mathbf 0)=P\qv^*(\mathbf 0)$, and the footprint because
$D^{-1}\mathbf h_{\sigma(k)}=PD^{-1}\mathbf h_k$. In a country-transitive
network, for any $k$ and $r$ some symmetry maps $k$ to $r$, so all countries
have the same measures. For the strategic measures
(Section~\ref{sec:strategic}), the same identity shows that $P$ maps best
responses to best responses and Nash equilibria to Nash equilibria; when best
responses are unique and the Nash profile considered satisfies
$P\tv^N=\tv^N$, the strategic measures are invariant too. For the unique
solution of the interior first-order system, $P\tv^N$ solves the same system,
so $P\tv^N=\tv^N$. \qedb

\paragraph{Proof of Proposition~\ref{prop:coincide}.}
By Definition~\ref{def:measures},
$\bm\Pd-\bm\Vd=(\operatorname{diag}(M)-M\mathbf 1)-(\operatorname{diag}(M)-M^\top\mathbf 1)=(M^\top-M)\mathbf 1$.
(i) By Proposition~\ref{prop:symmetry} all countries have the same
dangerousness $\bar\Pd$ and the same vulnerability $\bar\Vd$, and
Corollary~\ref{cor:balance} gives $n\bar\Pd=n\bar\Vd$. (ii) The entry $r$ of $M^\top\mathbf 1$ is the derivative of $W_r^*$ when all
countries raise a common tariff $\varepsilon$ on all their imports, that is,
along $\tv=\varepsilon(\mathbf 1-\bm\delta)$, where $\bm\delta\in\{0,1\}^g$ is
the vector with a one in the position of each domestic link $(k,k)$ and zeros
elsewhere. Let $\lambda=\beta(d+1)+2cd$. Regularity gives
$D\mathbf 1=\lambda\mathbf 1$ and
$D\bm\delta=\beta\bm\delta+(\beta+2c)\mathbf 1$. Hence
$D^{-1}(\mathbf 1-\bm\delta)=a\mathbf 1-\bm\delta/\beta$ with
$a=2(\beta+c)/(\beta\lambda)$, as can be checked by multiplying by $D$; the
quantity response to a common marginal tariff in all countries is therefore
$-(a-1/\beta)$ on every domestic link and $-a$ on every foreign link. The
free-trade quantities are all equal to $q^0=\alpha/\lambda$. Every market has
one domestic and $d-1$ foreign suppliers, and every firm one domestic and $d-1$
foreign destinations, so the derivatives of consumer surplus,
$\beta Q_{Mr}\,dQ_{Mr}/d\varepsilon$, and of tariff revenue, $(d-1)q^0$, are the
same for every country. At any Cournot equilibrium with all links active, firm
$i$'s profit is $\beta\sum_{k:(i,k)\in\G}q_{ik}^2+cQ_{Fi}^2$, by the first-order
conditions; as free-trade quantities are equal and the quantity responses
computed above are the same on all domestic links and on all foreign links,
the profit derivative is also common to all countries. Thus
$M^\top\mathbf 1$ is constant. Proposition~\ref{prop:world} makes $M\mathbf 1$
constant, and both vectors have the same sum, so they are equal. (iii) In
disconnected country-transitive components, $M$ is block diagonal, and the
argument of (i) applies to each block, as Corollary~\ref{cor:balance} holds
block by block.
\qedb

\paragraph{Proof of Proposition~\ref{prop:uniform}.}
Let $\sigma\in\mathrm{Aut}_k$ and let $P$ be the induced permutation of links.
As $\sigma(k)=k$, $P$ maps $k$'s foreign links $(i,k)$ to $(\sigma(i),k)$,
and, as in the proof of Proposition~\ref{prop:symmetry},
$W^*_k(P\tv)=W^*_k(\tv)$. (i) Let $\tv_k$ be a best response to tariffs
$\tv_{-k}$ of the other countries with $P\tv_{-k}=\tv_{-k}$. For every
alternative $\mathbf t_k$, $W_k^*(P\mathbf t_k,\tv_{-k})=W_k^*(\mathbf t_k,\tv_{-k})$
because $P\tv_{-k}=\tv_{-k}$, so $P\tv_k$ is also a best response, and
$P\tv_k=\tv_k$ by uniqueness. Hence $\tau_{ik}=\tau_{\sigma(i)k}$ for every
$\sigma\in\mathrm{Aut}_k$, and transitivity gives uniformity. (ii) A symmetry
$\sigma\in\mathrm{Aut}_k$ permutes the equations of the stacked interior
first-order system, so $P\tv^N$ solves it whenever $\tv^N$ does; by
uniqueness $P\tv^N=\tv^N$, and the argument of (i) gives uniformity. Finally,
for the remark after the proposition: in $K_n$ every permutation fixing $k$
preserves $\G$; in $S^M_n$ every permutation of the peripheral countries does;
in $CP_n$ the exchange of the two core countries maps $(\ctry{A},\ell)$ to
$(\ctry{B},\sigma(\ell))$, which is in $\G$ for every $\ell$, and fixes every
peripheral market. \qedb

\paragraph{Proof of Proposition~\ref{prop:c0}.}
With $c=0$, $D$ is block diagonal, with one block per market, so the
first-order conditions in market $k$ do not involve other markets and a tariff
in $k$ leaves quantities elsewhere unchanged. With a common tariff
$t=\varepsilon_k$ on the $d_k-1$ foreign suppliers, the domestic firm sells
$q_D=[\alpha+(d_k-1)t]/[\beta(d_k+1)]$ and each foreign firm
$q_F=(\alpha-2t)/[\beta(d_k+1)]$; at $t=0$ every firm in market $k$ sells
$\alpha/[\beta(d_k+1)]>0$, so Assumption~\ref{ass:interior} holds. A foreign
country $r$ is therefore affected only through its firm's profit in market
$k$, $\pi_{rk}=(P_k-t)q_F=\beta q_F^2$ by the first-order condition. Hence
$m_{kr}=2\beta q_F\,\partial q_F/\partial t=-4\alpha/[\beta(d_k+1)^2]$ at $t=0$
if $r\neq k$ is a foreign supplier of $k$, and $0$ for every other $r\neq k$.
Summing over the $d_k-1$ foreign suppliers of $k$ gives $\Pd_k$, and summing
over the markets to which $r$ exports gives $\Vd_r$. Finally, for the remark
after the proposition, the derivative of $(d-1)/(d+1)^2$ is $(3-d)/(d+1)^3$,
which is positive for $d<3$ and negative for $d>3$. \qedb

\paragraph{Proof of Proposition~\ref{prop:complete}.}
Normalize $\beta=1$ (Proposition~\ref{prop:scale}). Let country $k$ raise a
common tariff $t=\varepsilon_k$ on all its imports. By symmetry the equilibrium is described by five
quantities: firm $k$'s home sales $a$ and exports $f$ to each other market,
each other firm's sales $b$ in $k$, $d$ at home and $e$ in each third market.
With $Q_{Fk}=a+(n-1)f$, $Q_{F\ell}=b+d+(n-2)e$, $Q_{Mk}=a+(n-1)b$ and
$Q_{M\ell}=d+f+(n-2)e$ for every $\ell\neq k$, the
first-order conditions are
\begin{gather*}
\alpha-Q_{Mk}-a-2\chat Q_{Fk}=0,\quad \alpha-Q_{M\ell}-f-2\chat Q_{Fk}=0,\quad
\alpha-Q_{Mk}-b-t-2\chat Q_{F\ell}=0,\\
\alpha-Q_{M\ell}-d-2\chat Q_{F\ell}=0,\quad \alpha-Q_{M\ell}-e-2\chat Q_{F\ell}=0.
\end{gather*}
At $t=0$ all quantities equal $\alpha/(n+1+2\chat n)>0$, so
Assumption~\ref{ass:interior} holds. The welfare of a third country
$\ell\neq k$ is
$W_\ell=\tfrac12Q_{M\ell}^2+(P_k-t)b+P_\ell d+(n-2)P_\ell e-\chat Q_{F\ell}^2$,
with $P_k=\alpha-Q_{Mk}$ and $P_\ell=\alpha-Q_{M\ell}$. Differentiating the
first-order conditions with respect to $t$ and solving the resulting linear
system gives, at $t=0$ and with $\Delta=(n+1)(2\chat n+1)(2\chat n+n+1)$,
\begin{gather*}
\frac{da}{dt}=\frac{(n-1)\bigl(4\chat^2n^2-4\chat^2n+2\chat n^2+2\chat n-4\chat+n+1\bigr)}{\Delta},\\
\frac{db}{dt}=-\frac{2\bigl(4\chat^2n^2-4\chat^2n+2\chat n^2+3\chat n-3\chat+n+1\bigr)}{\Delta},\\
\frac{dd}{dt}=\frac{de}{dt}=\frac{2\chat(4\chat n+n+3)}{\Delta},\qquad
\frac{df}{dt}=-\frac{2\chat(n-1)(2\chat n+n+2)}{\Delta}.
\end{gather*}
Substituting these derivatives into the derivative of $W_\ell$ at $t=0$ gives
$m_{kr}$, and summing over all countries gives $\mathcal W_k$. For $n=2$ there is no third market: the variable $e$ and its
first-order condition drop out, $Q_{F\ell}=b+d$ and $Q_{M\ell}=d+f$, and solving the remaining
four conditions gives the same expressions evaluated at $n=2$, namely
$m_{kr}=-(\alpha/\beta)\,4(8\chat+3)(1+\chat)/[3(4\chat+1)(4\chat+3)^2]$ and
$dW^*/d\varepsilon_k=-\alpha/[\beta(4\chat+3)^2]$. We also checked all these
expressions with computer algebra software and against the values obtained by
inverting $D$ numerically. As
the numerator of $m_{kr}$ is positive, every partner loses. By symmetry, all
spillovers $m_{kr}$, $r\neq k$, are equal, so $\Pd_k=-(n-1)m_{kr}$, and
$\Pd_k=\Vd_k$ by Proposition~\ref{prop:coincide}. Finally, $(n-1)\lvert
m_{kr}\rvert$ tends to zero at rate $1/n$: for $\chat>0$ the numerator of
$m_{kr}$ has degree 2 in $n$ and its denominator degree 4, and for $\chat=0$,
$(n-1)\lvert m_{kr}\rvert=4\alpha(n-1)/[\beta(n+1)^2]$. \qedb

\paragraph{Proof of Proposition~\ref{prop:circle}.}
Normalize $\alpha=\beta=1$ and write $\gamma=2\chat$, $a=2+\gamma$. Let $x_j=(j-1,j)$
and $d_j=(j,j)$, and group the links by country, $(x_j,d_j)$. As every
rotation of the circle is a symmetry, the $2\times2$ block of $D$ that links
country $j$ with country $l$ depends only on $l-j$ (modulo $n$). Such a matrix
can be inverted in closed form using the $n$ complex numbers $z$ with $z^n=1$:
with
\[
\Psi(z)=\begin{pmatrix}a&1+\gamma/z\\1+\gamma z&a\end{pmatrix},
\]
the entries of $D^{-1}$ are
$(D^{-1})_{(j,s),(l,t)}=\frac1n\sum_{z^n=1}z^{j-l}[\Psi(z)^{-1}]_{st}$, where
$s,t\in\{x,d\}$ indicate which of the two links of a country is meant. The
determinant of $\Psi(z)$ is $\det\Psi(z)=-\gamma(z-\rho)(z-1/\rho)/z$, where
$\rho\in(0,2-\sqrt3)$ is the smaller root of
$\rho+1/\rho=(a^2-1-\gamma^2)/\gamma=4+3/(2\chat)$.
Define $J_j=\frac1n\sum_{z^n=1}z^j/\det\Psi(z)$. Expanding
$(1-\rho z)^{-1}(1-\rho/z)^{-1}$ and using
$\frac1n\sum_{z^n=1}z^m=\mathbb 1[n\mid m]$ gives
$J_j=\rho(\rho^j+\rho^{n-j})/[\gamma(1-\rho^2)(1-\rho^n)]$ for $0\le j\le n$.
Only three entries of $D^{-1}$ enter $m_{kk}$, namely the responses to a
tariff on $x=x_k$ of the quantities on $x_k$, $d=d_k$ and $d'=d_{k+1}$:
$G_{xx}=aJ_0$, $G_{dx}=-J_0-\gamma J_1$ and $G_{d'x}=-J_1-\gamma J_2$.
At free trade all quantities equal $q^0=1/(3+4\chat)>0$, so
Assumption~\ref{ass:interior} holds, and, using the
first-order conditions, the gradient of $W_k$ has entries $2q^0$ on $d_k$,
$q^0$ on $x_k$ and $-q^0$ on $d_{k+1}$ (the price effect on firm $k$'s exports),
and zero elsewhere; the tariff raises revenue at rate $q^0$. Therefore
$m_{kk}=q^0\bigl[1-(2G_{dx}+G_{xx}-G_{d'x})\bigr]$, which simplifies to
\[
m_{kk}=\frac{(1-4\rho+\rho^2)\bigl[\rho(3-4\rho+7\rho^2-4\rho^3)-\rho^n(4-7\rho+4\rho^2-3\rho^3)\bigr]}{9\rho(1-\rho^n)(1-\rho)^3(1+\rho)}.
\]
As all quantities equal $q^0$ and $\lvert\GFin{k}\rvert=1$,
Proposition~\ref{prop:world} gives
$\mathcal W_k=-1/(3+4\chat)^2=-(1-4\rho+\rho^2)^2/[9(1-\rho)^4]$, using
$3+4\chat=3(1-\rho)^2/(1-4\rho+\rho^2)$. The circle is country-transitive, so
Proposition~\ref{prop:coincide}(i) and Corollary~\ref{cor:harmgain} give
$\Pd_k=\Vd_k=m_{kk}-\mathcal W_k$ for every $k$; for general $\alpha$ and
$\beta$, all these values are multiplied by $\alpha/\beta$
(Proposition~\ref{prop:scale}). Differentiating $m_{kk}$ with respect
to $\omega=\rho^n$ gives
$\partial m_{kk}/\partial\omega=-2(2-\rho)(1-2\rho)(1+\rho^2)(1-4\rho+\rho^2)/[9\rho(1-\omega)^2(1-\rho)^3(1+\rho)]<0$
on $(0,2-\sqrt3)$, so $m_{kk}$ and $\Pd_k$ increase with $n$; setting $\omega=0$
gives the limit,
$\Pd^{C_\infty}=2(2-\rho)(1-2\rho)(1+\rho^2)(1-4\rho+\rho^2)/[9(1-\rho)^4(1+\rho)]$,
and $\rho\to0$ as $\chat\to0$ gives $m_{kk}\to1/3$ and
$\Pd_k\to4/9$. We checked all these expressions against the values obtained by
inverting $D$ numerically for $3\le n\le13$ and six values of $\chat$ between $0.05$ and $40$;
the two never differ by more than $10^{-11}$, which is rounding error. \qedb

\paragraph{Proof of Proposition~\ref{prop:kc}.}
Normalize $\beta=1$. To show that $\Pd^{K_n}$ decreases with $n$, we
differentiate the expression of Proposition~\ref{prop:complete} with respect to
$n$, as if $n$ could take any real value; a negative derivative for all
$n\ge4$ implies that $\Pd^{K_n}$ falls from each integer $n\ge4$ to the next.
The numerator of $-\partial\Pd^{K_n}/\partial n$ is twice
$16\chat^4n^3(n^2-2n-1)+4\chat^3n^2(5n^3-2n^2-23n-8)+2\chat^2n(3n^4+9n^3-24n^2-47n-13)
+\chat(8n^4+n^3-41n^2-41n-7)+2n^3-2n^2-10n-6$,
and its denominator is positive. Substituting $n=4+t$ and expanding, this
polynomial becomes a sum of terms $t^i\chat^j$ with non-negative coefficients,
not all zero, so it is positive for every $t\ge0$ and $\chat>0$, that is, for
every $n\ge4$. By Proposition~\ref{prop:circle}, $\Pd^{C_n}$ is strictly increasing
in $n$. Hence, for $n\ge5$,
$\Pd^{C_n}-\Pd^{K_n}\ge\Pd^{C_5}-\Pd^{K_5}$. Substituting
$\chat=3\rho/[2(1-4\rho+\rho^2)]$, which maps $\chat>0$ one to one, and
increasingly, onto $\rho\in(0,2-\sqrt3)$, the difference at $n=5$ equals
$2\rho(1-4\rho+\rho^2)\,p_5(\rho)$ divided by
$9(1-\rho)^4(\rho^2+11\rho+1)(2\rho^2-3\rho+2)^2(1+\rho+\rho^2+\rho^3+\rho^4)>0$,
where
$p_5(\rho)=32-168\rho+579\rho^2-1545\rho^3+2697\rho^4-3242\rho^5+2697\rho^6-1545\rho^7+579\rho^8-168\rho^9+32\rho^{10}$.
An exact algebraic procedure that counts the real roots of a polynomial in
an interval (Sturm's theorem), applied on $[0,2679/10^4]$ and on $[2679/10^4,2680/10^4]$
(an interval that contains $2-\sqrt3\approx0.26795$), finds no root of $p_5$ in either interval, so $p_5$ has no root in $[0,2-\sqrt3]$; as $p_5(0)=32>0$, $p_5>0$
there, which proves (i). For $n=3,4$ the same
substitution yields a ratio of two polynomials in $\rho$ whose denominator has no root in
$[0,2-\sqrt3]$ (by the same procedure). For each $n$, the numerator is the
product of $\rho^2-4\rho+1$ and a polynomial of degree ten. The procedure finds
exactly one root of the latter in $[0,2679/10^4]$ and none in
$[2679/10^4,2680/10^4]$, where the only root of the numerator is $2-\sqrt3$
itself, a root of $\rho^2-4\rho+1$, which corresponds to $\chat=\infty$ and is
excluded. The root in $[0,2679/10^4]$ is therefore the unique admissible root,
at which the numerator changes sign.
The sign is negative near $\rho=0$, in agreement with the case $c=0$, and
positive near $2-\sqrt3$, which proves (ii). Solving numerically gives
$\chat^*_3\approx0.1496$ and $\chat^*_4\approx0.0496$. All
these polynomial computations were carried out in exact arithmetic, without
rounding, with the symbolic computation package SymPy, and the code that
performs them is included in the replication files
(Appendix~\ref{app:numerics}). \qedb

\paragraph{Proof of Proposition~\ref{prop:firmstar}.}
Normalize $\beta=1$. Let peripheral country $k$ raise a common tariff
$t=\varepsilon_k$ on its only foreign supplier, the hub firm. By
symmetry, the equilibrium is described by five quantities: the hub firm's home
sales $u$, its sales $e_k$ in $k$ and $e$ in each other peripheral market, and
the home sales $f_k$ and $f$ of the peripheral firm of $k$ and of the other
peripheral firms. With $Q_{Fh}=u+e_k+(n-2)e$ the output of the hub firm $h$, the first-order
conditions are
\begin{gather*}
\alpha-2u-2\chat Q_{Fh}=0,\qquad
\alpha-f_k-2e_k-t-2\chat Q_{Fh}=0,\qquad
\alpha-f-2e-2\chat Q_{Fh}=0,\\
\alpha-2f_k-e_k-2\chat f_k=0,\qquad
\alpha-2f-e-2\chat f=0 .
\end{gather*}
At $t=0$ the solution is $e_k=e=\alpha/N$, $f_k=f=\alpha(2\chat n+1)/[(1+\chat)N]$
and $u=\alpha(2\chat n+2\chat+3)/[2(1+\chat)N]$, with $N=4\chat n+3$; all are
positive, so Assumption~\ref{ass:interior} holds. The welfare of the hub
country is
$W_h=\tfrac12u^2+(\alpha-u)u+(P_k-t)e_k+(n-2)Pe-\chat Q_{Fh}^2$, that of
country $k$ is $W_k=\tfrac12(f_k+e_k)^2+P_kf_k-\chat f_k^2+te_k$, and that of
another peripheral country is $W_r=\tfrac12(f+e)^2+Pf-\chat f^2$, with
$P_k=\alpha-f_k-e_k$ and $P=\alpha-f-e$. Differentiating the first-order
conditions with respect to $t$ and solving the resulting linear system gives,
at $t=0$,
\begin{gather*}
\frac{du}{dt}=\frac{2\chat}{N},\qquad
\frac{de_k}{dt}=-\frac{2(1+\chat)(4\chat n-4\chat+3)}{(3+4\chat)N},\qquad
\frac{de}{dt}=\frac{8\chat(1+\chat)}{(3+4\chat)N},\\
\frac{df_k}{dt}=\frac{4\chat n-4\chat+3}{(3+4\chat)N},\qquad
\frac{df}{dt}=-\frac{4\chat}{(3+4\chat)N}.
\end{gather*}
Substituting these derivatives into the derivatives of the welfare functions at $t=0$ yields, for the imposing country $k$, the hub $h$ and any
other peripheral country $r$,
\begin{gather*}
m_{kk}=\frac{\alpha\bigl[8\chat^3(n+1)+8\chat^2(n^2+n)+18\chat^2+18\chat n+12\chat+9\bigr]}{(1+\chat)(3+4\chat)N^2},\\
m_{kh}=-\frac{\alpha\bigl[2\chat^2(n-1)+4\chat n+\chat+4\bigr]}{(1+\chat)N^2},\qquad
m_{kr}=-\frac{4\alpha\chat^2(2n-3-2\chat)}{(1+\chat)(3+4\chat)N^2},\\
\mathcal W_k=\frac{dW^*}{d\varepsilon_k}=\frac{\alpha(2\chat n-1)}{N^2}.
\end{gather*}
Part (i): $\Vd_h=-(n-1)m_{kh}$ and $\Vd_r=-(n-2)m_{kr}$ for a peripheral
country $r$, and
\[
\Vd_h-\Vd_r=\frac{\alpha\bigl[(8n^2-8n-8)\chat^3+(14n^2+4n-22)\chat^2+(12n^2+7n-19)\chat+12(n-1)\bigr]}{(1+\chat)(3+4\chat)N^2},
\]
whose coefficients are all positive for $n\ge3$. Part (ii): the numerator of
$\Pd_k=-m_{kh}-(n-2)m_{kr}$ is
$8\chat^3+\chat^2(8n^2-6n+22)+\chat(12n+19)+12>0$, and that of
$-m_{kh}+m_{kr}$, the excess of the hub's loss over that of any other
peripheral country, is $8n\chat^3+(14n+10)\chat^2+(12n+19)\chat+12>0$. Part
(iii) follows from the factor $2n-3-2\chat$ of $m_{kr}$, and part (iv) from the
factor $2\chat n-1$ of $\mathcal W_k$. \qedb

\paragraph{Proof of Proposition~\ref{prop:marketstar}.}
Normalize $\beta=1$. Let the hub country $h$ raise a common tariff
$t=\varepsilon_h$ on all its imports, that is, on each of the $n-1$
peripheral firms. By symmetry, each peripheral firm sells $x$ at home and $y$
in the hub, and the hub firm sells $z$ at home. With $P_h=\alpha-z-(n-1)y$ the
price in the hub, the first-order conditions of a peripheral firm at home, of
a peripheral firm in the hub and of the hub firm are
\[
\alpha-2x-2\chat(x+y)=0,\qquad
\alpha-z-ny-t-2\chat(x+y)=0,\qquad
\alpha-2z-(n-1)y-2\chat z=0 .
\]
At $t=0$ their solution is
$x=\alpha(1+2\chat)(n+1)/[2(1+\chat)N']$, $y=\alpha/N'$ and
$z=\alpha(\chat n+2\chat+1)/[(1+\chat)N']$, with $N'=2\chat n+4\chat+n+1$; all are
positive, so Assumption~\ref{ass:interior} holds. The welfare of the hub
country is $W_h=\tfrac12\bigl(z+(n-1)y\bigr)^2+P_hz-\chat z^2+(n-1)ty$, and that
of a peripheral country $r$ is $W_r=\tfrac12x^2+(\alpha-x)x+(P_h-t)y-\chat(x+y)^2$.
Differentiating the first-order conditions with respect to $t$ and solving the
resulting linear system gives, at $t=0$, $dx/dt=2\chat/N'$,
$dy/dt=-2(1+\chat)/N'$ and $dz/dt=(n-1)/N'$. Substituting these derivatives
into the derivatives of the welfare functions at $t=0$ gives
\begin{gather*}
m_{hh}=\frac{\alpha(n-1)(6\chat^2+\chat n+10\chat+3)}{(1+\chat)N'^2},\qquad
m_{hr}=\frac{\alpha(1+2\chat)\bigl(\chat(n-3)-4\bigr)}{(1+\chat)N'^2},\\
\mathcal W_h=\frac{dW^*}{d\varepsilon_h}=m_{hh}+(n-1)m_{hr}=\frac{\alpha(n-1)(2\chat n-1)}{N'^2}.
\end{gather*}
Part (i): peripheral markets import nothing, so peripheral countries have no
tariff instrument and $m_{kh}=0$ for every $k\neq h$; hence $\Vd_h=0$. Parts
(ii) and (iii): as $1+\chat>0$ and $1+2\chat>0$, the sign of $m_{hr}$ is that of
$\chat(n-3)-4$, which equals $-4<0$ when $n=3$, and the sign of $\mathcal W_h$
is that of $2\chat n-1$. \qedb

\section{Numerical Procedures}
\label{app:numerics}

All computations use the exact model of Section~\ref{sec:model}. Marginal
effects are computed from the interior solution $\qv^*=D^{-1}(\bm\alpha-\tv)$;
because $W^*_r$ is quadratic in the tariffs in the interior region, its
derivative at free trade equals exactly
$[W^*_r(\varepsilon)-W^*_r(-\varepsilon)]/(2\varepsilon)$, where $\varepsilon$
is a small common tariff of the importing country, up to rounding error in
the computer arithmetic; the matrix representation of
Proposition~\ref{prop:matrix} gives the same values up to rounding error. Best responses and interior Nash candidates
(Section~\ref{sec:strategic}), that is, tariffs that solve the first-order
conditions with all links active, are obtained by solving these first-order conditions, which are linear
because $W^*_k$ is quadratic (Lemma~\ref{lem:concave}). Finite welfare changes, for which some links may become inactive, are
computed by maximizing the quadratic function of Lemma~\ref{lem:pd} directly,
subject to non-negative quantities, using a standard numerical
optimization routine.

\subsection*{Exact verification of unilateral optimality}

Fix an importing country $k$ and the other countries' tariffs. Let $\mathcal C$ be
the links taxed by $k$ (the links $k$ controls) and $\mathcal U=\G\setminus\mathcal C$ the
remaining (uncontrolled) links. Set
$b_j=\alpha-\tau_j$ for $j\in\mathcal U$ and write
$\mathbf s_{\mathcal U}=(D\qv)_{\mathcal U}-\mathbf b_{\mathcal U}$. A vector $\qv$ is \emph{implementable}, that is, it is the equilibrium
quantity vector for some choice of $k$'s tariffs, if and only if $\qv\ge0$, $\mathbf s_{\mathcal U}\ge0$ and
$q_js_j=0$ for every $j\in\mathcal U$. Indeed, the uncontrolled links must satisfy
their Kuhn--Tucker conditions (Section~\ref{sec:model}), and setting
$\tau_i=\alpha-(D\qv)_i$ for $i\in\mathcal C$ satisfies those conditions on the
controlled links as well. If a controlled link is inactive, a higher tariff
also implements the same quantity.

Express the welfare of country $k$ as in the proof of Lemma~\ref{lem:concave}.
On implementable quantities, tariff revenue can be expressed as
$\sum_{i\in\mathcal C}\tau_iq_i=\alpha\sum_{i\in\mathcal C}q_i-\qv^\top D\qv+\sum_{j\in\mathcal U}b_jq_j$.
Consequently $W_k$ agrees there with the strictly concave quadratic
$\Phi(\qv)=\bm\kappa^\top\qv-\tfrac12\qv^\top\Theta\qv$, where
$\Theta=\Omega_k+2D$ is positive definite, $\kappa_i=\eta_i+\alpha$ on $\mathcal C$, and
$\kappa_j=\eta_j+b_j$ on $\mathcal U$.

Let $\bar{\qv}\gg0$ be the quantity vector at the candidate, at which all
links are active, and set
$\bm\lambda=D^{-1}(\bm\kappa-\Theta\bar{\qv})$. Near the candidate all links
stay active, so $\qv=D^{-1}(\bm\alpha-\tv)$ and, for $i\in\mathcal C$,
$\partial\qv/\partial\tau_i=-D^{-1}\mathbf e_i$, where $\mathbf e_i$ is the unit
vector of link $i$. As $D$ is symmetric,
$\partial W_k/\partial\tau_i=-\mathbf e_i^\top D^{-1}(\bm\kappa-\Theta\bar{\qv})=-\lambda_i$,
so the interior first-order conditions give $\lambda_i=0$ for $i\in\mathcal C$.
As the candidate is interior, $(D\bar{\qv})_{\mathcal U}=\mathbf b_{\mathcal U}$,
so, with $\mathbf x=\qv-\bar{\qv}$, $(D\mathbf x)_{\mathcal U}=\mathbf s_{\mathcal U}$.
For every implementable $\qv$ we therefore have
$\Phi(\qv)-\Phi(\bar{\qv})=(\bm\kappa-\Theta\bar{\qv})^\top\mathbf x-\tfrac12\mathbf x^\top\Theta\mathbf x
=\bm\lambda^\top D\mathbf x-\tfrac12\mathbf x^\top\Theta\mathbf x
=\bm\lambda_{\mathcal U}^\top\mathbf s_{\mathcal U}-\tfrac12\mathbf x^\top\Theta\mathbf x$.
Thus $\bm\lambda_{\mathcal U}\le0$ implies global optimality, with strict inequality
in the welfare comparison whenever $\qv\ne\bar{\qv}$. We call this sign
condition a \emph{certificate}: when it holds, the candidate is a global
maximizer. As all candidate
quantities are positive, the tariffs on $\mathcal C$ that produce them are
unique, $\tau_i=\alpha-(D\bar{\qv})_i$ for $i\in\mathcal C$, so the best
response is unique.

We computed the interior candidates and checked the certificate in
exact rational arithmetic, that is, with every number stored as an exact
fraction, so that no rounding error arises, for the 64 strategic configurations of
Section~\ref{sec:measures}: the six networks at $n=3,5$ and
$\chat\in\{0.25,0.5,1,2,4\}$ (60 configurations), and $L_n$ at $n=4,6,7,8$ and
$\chat=1$ (4 configurations). Each importing country of each configuration
gives two unilateral problems, one against free trade and one against the
interior Nash candidate. The 64 configurations contain 211 importing countries,
so there are 422 problems. At $\alpha=10$, $\beta=1$, all of them have
strictly positive candidate quantities and strictly negative components
of $\bm\lambda_{\mathcal U}$. For each problem, the certificate files record the network, the
cost ratio, the deviating country, the profile against which it deviates,
the exact minimum candidate quantity, the exact largest component of
$\bm\lambda_{\mathcal U}$ and whether the certificate holds. This establishes that
the reported interior Nash candidates are Nash equilibria of the unrestricted tariff game
and that the reported unilateral tariffs are best responses to free trade.

As a numerical cross-check, not a second proof, we also maximized each
deviating country's welfare region by region. The space of the country's
tariffs splits into regions in which the set of active links is fixed; in
each region quantities are linear functions of its tariffs (plus a
constant) and its welfare is a concave quadratic function, so the maximum over
the region is obtained by maximizing a quadratic function subject to
non-negative quantities. We solved these problems numerically with a
general-purpose optimization routine; unlike the certificates above, these
computations are subject to rounding error. For each of the 64
configurations and each reference profile (free trade and the interior
Nash candidate), the regions were explored by a search over adjacent regions,
starting from the region of the candidate; for the baseline configurations
with $n=3$ and $n=5$ other than $K_5$, all regions were also enumerated
exhaustively. The
largest welfare gain found over all regions examined was
$9.9\times10^{-14}$, that is, zero up to rounding error.

\subsection*{Analytical checks and replication}

The closed-form expressions of Section~\ref{sec:analytical} were derived with
computer algebra software (SymPy), which manipulates algebraic expressions exactly rather
than numbers, and they agree with the values computed numerically up to
rounding error; so do the thresholds of Propositions~\ref{prop:firmstar}
and~\ref{prop:marketstar} for $n=3,\dots,11$. For several networks and values
of $\chat$, we also checked numerically that the identities of
Corollaries~\ref{cor:decomp} and~\ref{cor:balance} and of
Proposition~\ref{prop:world} hold up to rounding error.

The replication package contains the computer code behind every numerical
result in the paper, with a README file that indicates which script produces
each result. The code computes the tables and the values plotted in the
figures, checks the closed-form expressions and the identities above,
generates the random networks of Section~\ref{sec:random} and verifies, in
exact arithmetic, the certificates of the Nash equilibria described in this
appendix. It is submitted with the manuscript as supplementary material and
will be deposited in a public repository upon acceptance.

\section{Additional Tables}
\label{app:tables}\label{app:further}

Tables~\ref{tab:local3} and~\ref{tab:strat3} report, for $n=3$, the local and
strategic measures shown for $n=5$ in Tables~\ref{tab:local5}
and~\ref{tab:strat5}. Tables~\ref{tab:robL} and~\ref{tab:robS} report the
robustness checks of Section~\ref{sec:robustness}, and Table~\ref{tab:decomp}
the decomposition of vulnerability discussed in Section~\ref{sec:rankings}.
Table~\ref{tab:supp} reports the harm per taxed supplier and the relative
vulnerability referred to in Section~\ref{sec:rankings}.

\begin{table}[!htbp]
\centering
\footnotesize\renewcommand{\arraystretch}{0.88}
\setlength{\tabcolsep}{4.5pt}
\caption{Local measures at free trade, $n=3$ ($\alpha=10$, $\beta=c=1$)}
\label{tab:local3}
\begin{tabular}{llrrrrr@{\hskip 12pt}rrrr}
\toprule
& & \multicolumn{5}{c}{Dangerousness} & \multicolumn{4}{c}{Vulnerability}\\
\cmidrule(lr){3-7}\cmidrule(lr){8-11}
Net & Country & $m_{kk}$ & $\Pd_k$ & $\mathcal W_k$ & $\Pd_k/I_k$ & $\Fp_k$ & $\Vd_r$ & $\Vd^{\max}_r$ & $\Vd^{\mathrm{dir}}_r$ & $\Vd^{\mathrm{ind}}_r$\\
\midrule
$K_{3}$ & \textsf{A--C} & 1.029 & 1.229 & $-$0.200 & 0.614 & 1.914 & 1.229 & 0.614 & 2.000 & $-$0.771 \\
\addlinespace
$S^F_{3}$ & \textsf{A, C} & 0.702 & 0.479 & 0.222 & 0.719 & 0.848 & 0.013 & 0.013 & 0.000 & 0.013 \\
 & \textsf{B} & 0.000 & 0.000 & 0.000 & -- & 0.000 & 0.933 & 0.467 & 1.333 & $-$0.400 \\
\addlinespace
$S^{M}_{3}$ & \textsf{A, C} & 0.000 & 0.000 & 0.000 & -- & 0.000 & 0.306 & 0.306 & 0.714 & $-$0.408 \\
 & \textsf{B} & 1.122 & 0.612 & 0.510 & 0.429 & 1.000 & 0.000 & 0.000 & 0.000 & 0.000 \\
\addlinespace
$CP_{3}$ & \textsf{A, B} & 0.915 & 1.162 & $-$0.247 & 0.910 & 1.307 & 1.418 & 1.182 & 1.809 & $-$0.391 \\
 & \textsf{C} & 0.921 & 0.471 & 0.450 & 0.443 & 1.085 & $-$0.041 & $-$0.020 & 0.000 & $-$0.041 \\
\addlinespace
$L_{3}$ & \textsf{A} & 0.000 & 0.000 & 0.000 & -- & 0.000 & 1.049 & 0.888 & 1.111 & $-$0.062 \\
 & \textsf{B} & 1.030 & 0.907 & 0.123 & 0.816 & 0.778 & 0.722 & 0.722 & 1.111 & $-$0.389 \\
 & \textsf{C} & 1.007 & 0.883 & 0.123 & 0.795 & 0.778 & 0.019 & 0.019 & 0.000 & 0.019 \\
\addlinespace
$C_{3}$ & \textsf{A--C} & 1.177 & 1.381 & $-$0.204 & 0.967 & 1.000 & 1.381 & 1.130 & 1.429 & $-$0.047 \\
\bottomrule
\end{tabular}

\medskip
\begin{minipage}{0.95\textwidth}\footnotesize
\textit{Notes:} Countries in equivalent positions have identical values and share a row. Non-importing countries have a zero row in $M$, so their $m_{kk}$,
dangerousness, world-welfare effect and footprint are $0$; ``--'' marks
the harm ratio, which is undefined for them. $m_{kk}$ is the marginal effect on
the imposing country's own welfare; $\Pd_k$ the net marginal loss imposed on all
other countries (negative if they gain on aggregate); $\mathcal W_k=dW^*/d\varepsilon_k$ the marginal effect on world welfare;
$\Pd_k/I_k$ the harm per unit of import volume (equivalently, per unit of
tariff revenue); $\Fp_k$
the propagation footprint. $\Vd_r$ is the net marginal loss of country $r$ when
all other countries raise their tariffs (negative if $r$ gains), $\Vd^{\max}_r$ the (signed) loss caused
by the most harmful partner with a tariff instrument, and
$\Vd^{\mathrm{dir}}_r=X_r$ and $\Vd^{\mathrm{ind}}_r$ the direct and indirect
components. In $S^F_3$ the hub firm is firm 2 (country $\ctry{B}$); in $S^M_3$ the hub
market is $\ctry{B}$; in $CP_3$ the core countries are $\ctry{A}$ and $\ctry{B}$. In $CP_3$ the peripheral country
$\ctry{C}$ gains from the core countries' tariffs, so its net vulnerability and its
worst-partner vulnerability are negative and its gross vulnerability
$\Vd^+_{\ctry{C}}$ is zero.
\end{minipage}
\end{table}

\begin{table}[!htbp]
\centering
\footnotesize\renewcommand{\arraystretch}{0.95}
\caption{Strategic measures, $n=3$ ($\alpha=10$, $\beta=c=1$)}
\label{tab:strat3}
\begin{tabular}{llrrrrrrr}
\toprule
& & \multicolumn{3}{c}{Unilateral best response} & \multicolumn{4}{c}{Nash equilibrium}\\
\cmidrule(lr){3-5}\cmidrule(lr){6-9}
Net & Country & $\tau^{BR}_k$ & $\Delta W^{BR}_k$ & $\Pd^{BR}_k$ & $\tau^N_k$ & $\Pd^N_k$ & $\Vd^N_r$ & $\Delta W^N_r$\\
\midrule
$K_{3}$ & \textsf{A--C} & 1.039 & 0.534 & 0.868 & 1.268 & 1.054 & 1.145 & $-$0.350 \\
\addlinespace
$S^F_{3}$ & \textsf{A, C} & 1.009 & 0.354 & 0.226 & 1.179 & 0.306 & 0.002 & 0.482 \\
 & \textsf{B} & -- & -- & 0.000 & -- & 0.000 & 0.656 & $-$0.656 \\
\addlinespace
$S^{M}_{3}$ & \textsf{A, C} & -- & -- & 0.000 & -- & 0.000 & 0.175 & $-$0.175 \\
 & \textsf{B} & 1.279 & 0.718 & 0.349 & 1.279 & 0.349 & 0.000 & 0.718 \\
\addlinespace
$CP_{3}$ & \textsf{A, B} & 1.201 & 0.550 & 0.926 & 1.410 & 1.067 & 1.313 & $-$0.556 \\
 & \textsf{C} & 1.020 & 0.470 & 0.201 & 1.157 & 0.198 & $-$0.081 & 0.685 \\
\addlinespace
$L_{3}$ & \textsf{A} & -- & -- & 0.000 & -- & 0.000 & 0.855 & $-$0.855 \\
 & \textsf{B} & 1.607 & 0.828 & 0.859 & 1.564 & 0.769 & 0.581 & 0.204 \\
 & \textsf{C} & 1.580 & 0.795 & 0.822 & 1.463 & 0.652 & 0.025 & 0.657 \\
\addlinespace
$C_{3}$ & \textsf{A--C} & 1.770 & 1.042 & 1.640 & 1.627 & 1.175 & 1.293 & $-$0.413 \\
\bottomrule
\end{tabular}

\medskip
\begin{minipage}{0.92\textwidth}\footnotesize
\textit{Notes:} Countries in equivalent positions have identical values and share a row. $\tau^{BR}_k$ and $\tau^N_k$ are the tariffs (equal across
$k$'s foreign suppliers, Proposition~\ref{prop:uniform}) in the unilateral best
response from free trade and in the Nash equilibrium; $\Delta W^{BR}_k$
is the imposing country's gain from its best response; ``--'' marks countries
without a tariff instrument. The reported strategic profiles have positive
quantities, and their global optimality against unilateral deviations is
verified in Appendix~\ref{app:numerics}.
\end{minipage}
\end{table}

\begin{table}[!htbp]
\centering
\footnotesize
\setlength{\tabcolsep}{4pt}
\caption{Robustness of the rankings in $L_5$ to $\chat=c/\beta$}
\label{tab:robL}
\begin{tabular}{rllllll}
\toprule
$\chat$ & $\Pd$ & $\Pd^{BR}$ & $\Pd^N$ & $\Vd$ & $\Vd^N$ & $\Delta W^N$ \\
\midrule
0.25 & \textsf{D\,C\,E\,B} & \textsf{D\,C\,E\,B} & \textsf{D\,C\,E\,B} & \textsf{B\,C\,A\,D\,E} & \textsf{B\,C\,A\,D\,E} & \textsf{E\,D\,C\,B\,A} \\
0.5 & \textsf{D\,C\,E\,B} & \textsf{D\,C\,E\,B} & \textsf{D\,C\,B\,E} & \textsf{B\,C\,A\,D\,E} & \textsf{B\,C\,A\,D\,E} & \textsf{E\,D\,C\,B\,A} \\
1 & \textsf{D\,C\,E\,B} & \textsf{D\,C\,E\,B} & \textsf{D\,C\,B\,E} & \textsf{B\,C\,A\,D\,E} & \textsf{B\,C\,A\,D\,E} & \textsf{E\,D\,C\,B\,A} \\
2 & \textsf{D\,C\,B\,E} & \textsf{D\,C\,B\,E} & \textsf{D\,C\,B\,E} & \textsf{B\,C\,A\,D\,E} & \textsf{B\,C\,A\,D\,E} & \textsf{E\,D\,C\,B\,A} \\
4 & \textsf{D\,C\,B\,E} & \textsf{D\,C\,B\,E} & \textsf{D\,C\,B\,E} & \textsf{B\,C\,A\,D\,E} & \textsf{B\,C\,A\,D\,E} & \textsf{D\,E\,C\,B\,A} \\
\bottomrule
\end{tabular}

\medskip
\begin{minipage}{0.8\textwidth}\footnotesize
\textit{Notes:} Countries are ordered from highest to lowest. Country $\ctry{A}$ has
no imports and is omitted from the dangerousness columns. $\Delta W^N$ is
ordered from the largest gain to the largest loss. By
Proposition~\ref{prop:scale}, the rankings depend on the parameters only
through $\chat$.
\end{minipage}
\end{table}

\begin{table}[!htbp]
\centering
\footnotesize
\setlength{\tabcolsep}{4.5pt}
\caption{Robustness of the star results to $\chat$}
\label{tab:robS}
\begin{tabular}{r rrrr rrrr}
\toprule
& \multicolumn{4}{c}{$n=3$} & \multicolumn{4}{c}{$n=5$}\\
\cmidrule(lr){2-5}\cmidrule(lr){6-9}
$\chat$ & $\Vd$ hub $S^F$ & $\Vd$ per.\ $S^F$ & $\Pd$ per.\ $S^F$ & $\Pd$ hub $S^M$ & $\Vd$ hub $S^F$ & $\Vd$ per.\ $S^F$ & $\Pd$ per.\ $S^F$ & $\Pd$ hub $S^M$\\
\midrule
0.25 & 3.333 & 0.035 & 1.701 & 2.272 & 4.875 & 0.152 & 1.371 & 1.861 \\
0.5 & 1.893 & 0.033 & 0.979 & 1.317 & 2.604 & 0.142 & 0.793 & 0.947 \\
1 & 0.933 & 0.013 & 0.479 & 0.612 & 1.248 & 0.081 & 0.393 & 0.300 \\
2 & 0.421 & $-$0.007 & 0.204 & 0.231 & 0.562 & 0.024 & 0.164 & 0.000 \\
4 & 0.185 & $-$0.013 & 0.079 & 0.074 & 0.251 & $-$0.003 & 0.060 & $-$0.075 \\
\bottomrule
\end{tabular}

\medskip
\begin{minipage}{0.92\textwidth}\footnotesize
\textit{Notes:} $\alpha=10$, $\beta=1$. ``per.'' denotes a peripheral country.
By Proposition~\ref{prop:scale}, values for other $(\alpha,\beta)$ with the same $\chat$ are obtained
by multiplying by $(\alpha/10)/\beta$.
\end{minipage}
\end{table}

\begin{table}[!htbp]
\centering
\footnotesize
\caption{Decomposition of vulnerability, $n=5$ ($\alpha=10$, $\beta=c=1$)}
\label{tab:decomp}
\begin{tabular}{llrrrrr}
\toprule
Net & Country & $\Vd_r$ & $\Vd^{\mathrm{dir}}_r$ & $\Vd^{\mathrm{ind}}_r$ & $\Vd^{\pi}_r$ & $\Vd^{CS}_r$\\
\midrule
$K_{5}$ & \textsf{A--E} & 1.004 & 2.500 & $-$1.496 & 2.045 & $-$1.042 \\
\addlinespace
$S^F_{5}$ & \textsf{A, B, D, E} & 0.081 & 0.000 & 0.081 & 0.713 & $-$0.632 \\
 & \textsf{C} & 1.248 & 1.739 & $-$0.491 & 1.815 & $-$0.567 \\
\addlinespace
$S^{M}_{5}$ & \textsf{A, B, D, E} & 0.075 & 0.500 & $-$0.425 & 0.300 & $-$0.225 \\
 & \textsf{C} & 0.000 & 0.000 & 0.000 & 0.000 & 0.000 \\
\addlinespace
$CP_{5}$ & \textsf{A, B} & 1.735 & 2.183 & $-$0.448 & 2.602 & $-$0.868 \\
 & \textsf{C--E} & 0.020 & 0.000 & 0.020 & 0.890 & $-$0.870 \\
\addlinespace
$L_{5}$ & \textsf{A} & 1.164 & 1.158 & 0.006 & 1.609 & $-$0.445 \\
 & \textsf{B} & 1.300 & 1.368 & $-$0.069 & 1.765 & $-$0.465 \\
 & \textsf{C} & 1.268 & 1.368 & $-$0.100 & 1.606 & $-$0.338 \\
 & \textsf{D} & 0.793 & 1.158 & $-$0.365 & 1.023 & $-$0.230 \\
 & \textsf{E} & 0.027 & 0.000 & 0.027 & $-$0.192 & 0.219 \\
\addlinespace
$C_{5}$ & \textsf{A--E} & 1.421 & 1.429 & $-$0.007 & 1.744 & $-$0.323 \\
\bottomrule
\end{tabular}

\medskip
\begin{minipage}{\textwidth}\footnotesize
\textit{Notes:} Countries in equivalent positions have identical values and share a row. $\Vd_r=\Vd^{\mathrm{dir}}_r+\Vd^{\mathrm{ind}}_r=\Vd^{\pi}_r+\Vd^{CS}_r$,
where $\Vd^{\pi}_r$ and $\Vd^{CS}_r$ are the marginal losses of the country's
firm's profit and of its consumer surplus when all other countries raise their
common tariffs, and $\Vd^{\mathrm{dir}}_r$ and $\Vd^{\mathrm{ind}}_r$ are the
direct (export) and indirect components of Corollary~\ref{cor:decomp}.
\end{minipage}
\end{table}

\begin{table}[!htbp]
\centering
\footnotesize
\caption{Harm per taxed supplier and relative vulnerability ($\alpha=10$, $\beta=c=1$)}
\label{tab:supp}
\setlength{\tabcolsep}{4pt}
\vspace*{-7.5pt}
\begin{tabular}{@{}c@{\hspace{1em}}c@{}}
\begin{tabular}[t]{llrr}
\toprule
\multicolumn{4}{c}{$n=5$}\\
\midrule
Net & Country & $\Pd_k/|\GFin{k}|$ & $100\,\Vd_r/W^*_r(\mathbf 0)$\\
\midrule
$K_{5}$ & \textsf{A--E} & 0.251 & 6.0 \\
\addlinespace
$S^F_{5}$ & \textsf{A, B, D, E} & 0.393 & 0.5 \\
 & \textsf{C} & -- & 7.8 \\
\addlinespace
$S^{M}_{5}$ & \textsf{A, B, D, E} & -- & 0.5 \\
 & \textsf{C} & 0.075 & 0.0 \\
\addlinespace
$CP_{5}$ & \textsf{A, B} & 1.172 & 10.6 \\
 & \textsf{C--E} & 0.198 & 0.1 \\
\addlinespace
$L_{5}$ & \textsf{A} & -- & 7.1 \\
 & \textsf{B} & 0.986 & 8.0 \\
 & \textsf{C} & 1.276 & 7.8 \\
 & \textsf{D} & 1.300 & 5.1 \\
 & \textsf{E} & 0.989 & 0.2 \\
\addlinespace
$C_{5}$ & \textsf{A--E} & 1.421 & 8.7 \\
\bottomrule
\end{tabular}
&
\begin{tabular}[t]{llrr}
\toprule
\multicolumn{4}{c}{$n=3$}\\
\midrule
Net & Country & $\Pd_k/|\GFin{k}|$ & $100\,\Vd_r/W^*_r(\mathbf 0)$\\
\midrule
$K_{3}$ & \textsf{A--C} & 0.614 & 7.4 \\
\addlinespace
$S^F_{3}$ & \textsf{A, C} & 0.479 & 0.1 \\
 & \textsf{B} & -- & 5.8 \\
\addlinespace
$S^{M}_{3}$ & \textsf{A, C} & -- & 2.0 \\
 & \textsf{B} & 0.306 & 0.0 \\
\addlinespace
$CP_{3}$ & \textsf{A, B} & 1.162 & 8.7 \\
 & \textsf{C} & 0.235 & $-$0.3 \\
\addlinespace
$L_{3}$ & \textsf{A} & -- & 6.5 \\
 & \textsf{B} & 0.907 & 4.6 \\
 & \textsf{C} & 0.883 & 0.1 \\
\addlinespace
$C_{3}$ & \textsf{A--C} & 1.381 & 8.5 \\
\bottomrule
\end{tabular}
\end{tabular}

\medskip
\begin{minipage}{0.9\textwidth}\footnotesize
\textit{Notes:} Countries in equivalent positions have identical values and share a row. $\Pd_k/|\GFin{k}|$ is the dangerousness of $k$ divided by its
number of foreign suppliers (``--'' for non-importing countries).
$100\,\Vd_r/W^*_r(\mathbf 0)$ is the marginal welfare loss of country $r$ from
a unit increase in the common tariffs of all other countries, as a percentage
of its free-trade welfare $W^*_r(\mathbf 0)$; it is a slope, not the
percentage loss caused by a finite tariff.
\end{minipage}
\end{table}


\begin{thebibliography}{}
\setlength{\itemsep}{1pt}

\bibitem[Acemoglu et al.(2012)]{acemoglu2012network}
Acemoglu, D., Carvalho, V. M., Ozdaglar, A. and Tahbaz-Salehi, A.,
2012, `The network origins of aggregate fluctuations',
\emph{Econometrica}, 80, 1977--2016.

\bibitem[Ahn and McQuoid(2017)]{ahn2017capacity}
Ahn, J. and McQuoid, A. F.,
2017, `Capacity constrained exporters: Identifying increasing marginal cost',
\emph{Economic Inquiry}, 55, 1175--1191.

\bibitem[Almunia et al.(2021)]{almunia2021venting}
Almunia, M., Antr\`as, P., Lopez-Rodriguez, D. and Morales, E.,
2021, `Venting out: Exports during a domestic slump',
\emph{American Economic Review}, 111, 3611--3662.

\bibitem[Amiti et al.(2019)]{amiti2019impact}
Amiti, M., Redding, S. J. and Weinstein, D. E.,
2019, `The impact of the 2018 tariffs on prices and welfare',
\emph{Journal of Economic Perspectives}, 33, 187--210.

\bibitem[Audzei and Br\r{u}ha(2022)]{audzei2022model}
Audzei, V. and Br\r{u}ha, J.,
2022, `A model of the euro area, China and the United States: Trade links and
trade wars', \emph{Economic Modelling}, 111, 105831.

\bibitem[Bagwell and Staiger(1999)]{bagwell1999economic}
Bagwell, K. and Staiger, R. W.,
1999, `An economic theory of GATT',
\emph{American Economic Review}, 89, 215--248.

\bibitem[Ballester et al.(2006)]{ballester2006key}
Ballester, C., Calvó-Armengol, A. and Zenou, Y.,
2006, `Who's who in networks. Wanted: The key player',
\emph{Econometrica}, 74, 1403--1417.

\bibitem[Bernheim and Whinston(1990)]{bernheim1990multimarket}
Bernheim, B. D. and Whinston, M. D.,
1990, `Multimarket contact and collusive behavior',
\emph{RAND Journal of Economics}, 21, 1--26.

\bibitem[Bimpikis et al.(2019)]{bimpikis2019network}
Bimpikis, K., Ehsani, S. and Ilk{\i}l{\i}\c{c}, R.,
2019, `Cournot competition in networked markets',
\emph{Management Science}, 65, 2467--2481.

\bibitem[Bown and Crowley(2007)]{bown2007trade}
Bown, C. P. and Crowley, M. A.,
2007, `Trade deflection and trade depression',
\emph{Journal of International Economics}, 72, 176--201.

\bibitem[Brander(1981)]{brander1981intra}
Brander, J. A.,
1981, `Intra-industry trade in identical commodities',
\emph{Journal of International Economics}, 11, 1--14.

\bibitem[Brander and Krugman(1983)]{brander1983reciprocal}
Brander, J. A. and Krugman, P. R.,
1983, `A ``reciprocal dumping'' model of international trade',
\emph{Journal of International Economics}, 15, 313--321.

\bibitem[Brander and Spencer(1984)]{brander1984trade}
Brander, J. A. and Spencer, B. J.,
1984, `Trade warfare: Tariffs and cartels',
\emph{Journal of International Economics}, 16, 227--242.

\bibitem[Brander and Spencer(1985)]{brander1985export}
Brander, J. A. and Spencer, B. J.,
1985, `Export subsidies and international market share rivalry',
\emph{Journal of International Economics}, 18, 83--100.

\bibitem[Bulow et al.(1985)]{bulow1985multimarket}
Bulow, J. I., Geanakoplos, J. D. and Klemperer, P. D.,
1985, `Multimarket oligopoly: Strategic substitutes and complements',
\emph{Journal of Political Economy}, 93, 488--511.

\bibitem[Ding et al.(2022)]{ding2022china}
Ding, G., Guo, G., Wu, C. and Yu, J.,
2022, `China--US trade friction and welfare: The role of regional trade
agreements', \emph{Economic Modelling}, 113, 105877.

\bibitem[Dixit(1984)]{dixit1984international}
Dixit, A. K.,
1984, `International trade policy for oligopolistic industries',
\emph{Economic Journal}, 94, 1--16.

\bibitem[Eaton and Grossman(1986)]{eaton1986optimal}
Eaton, J. and Grossman, G. M.,
1986, `Optimal trade and industrial policy under oligopoly',
\emph{Quarterly Journal of Economics}, 101, 383--406.

\bibitem[Fajgelbaum et al.(2020)]{fajgelbaum2020return}
Fajgelbaum, P. D., Goldberg, P. K., Kennedy, P. J. and Khandelwal, A. K.,
2020, `The return to protectionism',
\emph{Quarterly Journal of Economics}, 135, 1--55.

\bibitem[Fajgelbaum et al.(2024)]{fajgelbaum2024global}
Fajgelbaum, P. D., Goldberg, P. K., Kennedy, P. J., Khandelwal, A. K. and Taglioni, D.,
2024, `The US--China trade war and global reallocations',
\emph{American Economic Review: Insights}, 6, 295--312.

\bibitem[Flaaen et al.(2020)]{flaaen2020production}
Flaaen, A., Horta\c{c}su, A. and Tintelnot, F.,
2020, `The production relocation and price effects of US trade policy: The case of washing machines',
\emph{American Economic Review}, 110, 2103--2127.

\bibitem[Galeotti et al.(2020)]{galeotti2020targeting}
Galeotti, A., Golub, B. and Goyal, S.,
2020, `Targeting interventions in networks',
\emph{Econometrica}, 88, 2445--2471.

\bibitem[Gopinath and Neiman(2026)]{gopinath2026incidence}
Gopinath, G. and Neiman, B.,
2026, `The incidence of tariffs: Rates and reality', \emph{Journal of Economic
Perspectives}, 40, 123--144.

\bibitem[Jackson and Zenou(2015)]{jackson2015games}
Jackson, M. O. and Zenou, Y.,
2015, `Games on networks',
in Young, H. P. and Zamir, S. (eds.),
\emph{Handbook of Game Theory with Economic Applications},
Vol. 4, Amsterdam: Elsevier.

\bibitem[Kreuter and Riccaboni(2023)]{kreuter2023impact}
Kreuter, H. and Riccaboni, M.,
2023, `The impact of import tariffs on GDP and consumer welfare: A production
network approach', \emph{Economic Modelling}, 126, 106374.

\bibitem[Ochoa and Olaizola(2026)]{ochoa2026tariff}
Ochoa, A. and Olaizola, N.,
2026, `Tariff propagation and trade policy in multimarket networks',
Working paper, University of the Basque Country UPV/EHU.

\bibitem[Ossa(2014)]{ossa2014trade}
Ossa, R.,
2014, `Trade wars and trade talks with data',
\emph{American Economic Review}, 104, 4104--4146.

\bibitem[Pin(2025)]{pin2025network}
Pin, P.,
2025, `Network effects of tariffs',
\emph{arXiv preprint}, arXiv:2504.04816.

\bibitem[World Trade Organization(1994)]{wto1994scm}
World Trade Organization,
1994, `Agreement on Subsidies and Countervailing Measures', Marrakesh
Agreement Establishing the World Trade Organization, Annex~1A.

\end{thebibliography}
\end{document}